\documentclass[%
pra,
 reprint,
 onecolumn,
nofootinbib,
superscriptaddress,
 aps
]{revtex4-2}
\usepackage{silence}
\usepackage{graphicx}
\usepackage{dcolumn}
\usepackage{bm}
\usepackage{float}
\usepackage{amsmath,amssymb,amsfonts}
\usepackage{todonotes}
\usepackage{epstopdf}
\usepackage{diagbox}
\usepackage{tikz}

\usepackage{multirow}
\def\Xint#1{\mathchoice
	{\XXint\displaystyle\textstyle{#1}}%
	{\XXint\textstyle\scriptstyle{#1}}%
	{\XXint\scriptstyle\scriptscriptstyle{#1}}%
	{\XXint\scriptscriptstyle\scriptscriptstyle{#1}}%
	\!\int}

 \def\XXint#1#2#3{{\setbox0=\hbox{$#1{#2#3}{\int}$}
\vcenter{\hbox{$#2#3$}}\kern-.5\wd0}}

\def\XXiint#1#2#3{{\setbox0=\hbox{$#1{#2{\mathrm{#3\!\! #3}}}{\iint}$}
\vcenter{\hbox{$#2 {\mathrm{#3\!\! #3}}$}}\kern-.5\wd0}}

\usepackage{caption}
\usepackage{ragged2e}  
\usepackage{float}     

\DeclareCaptionJustification{justified}{\justifying}
\usepackage[position=bottom, font=small]{subcaption}
\usepackage{overpic}

\usepackage{color}  
\definecolor{darkGreen}{rgb}{0,0.45,0}
\definecolor{darkBlue}{rgb}{0,0,0.7}
\definecolor{darkRed}{rgb}{0.76, 0.13, 0.28}
\definecolor{darkPurple}{rgb}{.5, 0, 1}
\definecolor{darkOrange}{rgb}{0.8, 0.33, 0.0}
\usepackage{hyperref}
\hypersetup{
	colorlinks=true, 
	linktoc=all,    
	linkcolor=darkBlue, 
	citecolor=darkGreen,
	urlcolor = darkRed,
}
\usepackage{comment}

\renewcommand{\d}{{\mathrm{d}}}

\usepackage[margin=2.3cm]{geometry}
\usepackage{pifont}

\begin{document}

\title{Optimal tacking maneuvers of sail membranes}
\author{Silas Alben}
\email[Electronic address: ]{alben@umich.edu}
\affiliation{Department of Mathematics, University of Michigan, Ann Arbor, MI 48109, USA}

\author{Yu Jun Loo}%
\affiliation{Department of Mathematics, University of Michigan, Ann Arbor, MI 48109, USA}
\author{Christiana Mavroyiakoumou}%
\affiliation{Physique et M\'ecanique des Milieux H\'et\'erog\`enes (PMMH UMR 7636)\\
CNRS, ESPCI Paris, Universit\'e PSL, Sorbonne Universit\'e, Universit\'e Paris Cit\'e, Paris, 75005, France}
\affiliation{Mathematical Institute, University of Oxford, Woodstock Road, Oxford, OX2 6GG, UK}

\date{\today}

\begin{abstract}
We study an optimal control problem for the tacking maneuver in sailing. In this problem, the angle of attack control is used to minimize the ``flip time," a measure of the time required for the sail to reach its mirror-image shape. First, we describe the steady equilibria and their monostable/bistable regimes in the space of three parameters: the angle of attack, chord length, and stretching stiffness. Then we develop a small-amplitude aerodynamic model that speeds up the computations by multiple orders of magnitude, allowing for detailed studies of kinematic parameter spaces and gradient-based optimization. We first compute the dynamics across a three-parameter space of cubic-spline angle of attack functions. There, the flip time varies sharply for bistable problems and more smoothly for monostable ones. The optimal angle of attack profiles are typically nonmonotonic, usually moving away from the final state in the middle of the tacking motion, but sometimes at the beginning or end instead. We then study angle of attack functions with more degrees of freedom, corresponding to Chebyshev polynomials. Using gradient-based optimization, we find optima with more oscillations and up to a 38\% reduction in flip time. The longest flip times usually occur at chord lengths where the flat state is almost neutrally stable, but sometimes at the shortest chord length, where the membrane is bistable.

\end{abstract}

\maketitle

\section{Introduction}

A cloth sail is essentially a thin flexible airfoil with a very small bending stiffness. Conventional cloth sails are lightweight, inexpensive, and allow changes of shape to suit varying wind conditions. However, this adaptability can also require careful control in order to achieve effective propulsion  \cite{marchaj2003sail,whidden1990art}. As an alternative, rigid or wing sails can achieve higher lift-to-drag ratios, but are generally heavier, costlier, and more difficult to manage in severe weather \cite{fujiwara1998estimation,ouchi2013wind}. Thus, cloth sails remain attractive when simplicity, adaptability, and low mass are priorities \cite{marchaj2003sail,ouchi2013wind}.

A wide range of techniques have been used to study flow-sail interactions, including wind-tunnel measurements and Reynolds-averaged Navier–Stokes and large-eddy simulations  \cite{richards2001wind,viola2011pressure,viola2014pressure,collie2006challenging}. Experiments have provided pressure distributions and integrated aerodynamic forces for validating numerical models, while also showing that sail interactions, sail trim, and atmospheric turbulence strongly influence the flow \cite{richards2001wind,viola2011pressure,viola2014pressure}. Reynolds-averaged Navier–Stokes computations are relatively economical and are widely used for design studies, but their predictions can depend strongly on turbulence and transition modeling when the flow separates or reattaches \cite{collie2006challenging,viola2013upwind}. Higher-fidelity unsteady simulations resolve more of the separated vortical flow and its coupling to flexible sails and membranes, but remain computationally expensive at realistic Reynolds numbers \cite{gordnier2009high}.

Inviscid approaches idealize sails as zero-thickness impermeable membranes in potential flow. Vortex sheets can then be used to compute the fluid flow, shed vorticity, and pressure loading along with the resulting structural deformation, without resolving thin viscous boundary layers \cite{thwaites1961inextensible,newman1987aerodynamic,jackson2001improved,mavroyiakoumou2025sail,loo2026extensible}. An elastic membrane equation couples the potential-flow pressure to the membrane shape. In steady flows the solutions were used to explain equilibrium shapes, loss of uniqueness, and instabilities of flexible sails \cite{thwaites1961inextensible,newman1987aerodynamic,sygulski2007stability,newman1991stability,tiomkin2017stability,tiomkin2021review}. Three-dimensional panel and vortex-lattice methods extended these ideas to finite-span sails, giving rapid estimates of aerodynamic loads for sail design studies \cite{jackson2001improved,mavroyiakoumou2022membrane,mavroyiakoumou2024spanwise}. These models are efficient and often clarify the governing fluid–structure mechanisms. They are particularly suitable for detailed studies of parameter spaces and optimization \cite{alben2008optimal,alben2022dynamics,mavroyiakoumou2022membrane,wang2016stability}. Recently, we have found good agreement between inviscid and viscous models in terms of the forces and vortex wakes for rigid plates undergoing a wide range of translational and rotational motions \cite{loo2026comparison}, and between inviscid models and experiments for falling rigid plates \cite{loo2025falling}.
Previous work has also shown good agreement between 2D inviscid and viscous models and experiments on the large-amplitude flapping motions and stability behavior of flexible flags \cite{yu2019review,glezer2016enhanced}. 

In \cite{mavroyiakoumou2025sail}, 
we introduced a simplified model of the tacking maneuver of a sail moving upwind. Here the sail passes from a curved state to its mirror image as the sail angle of attack is inverted by moving the trailing edge in a steady oncoming flow.
We coupled the sail membrane (with zero bending rigidity) to an inviscid 2D flow in which a vortex sheet separates from the sail trailing edge. We examined how basic sail material and kinematic parameters affect the sail’s transient responses. These were classified based on whether the sail flipped to its mirror image or got stuck in a metastable S-shaped state. We also introduced a ``flip distance" that measures how far the sail is from its inverted state and a ``flip time," a measure of how long the sail takes to invert (and whether it inverts at all). 
We found that the vortex wake and the sail’s structural inertia and elasticity can give rise to substantial transient forces and strongly oscillatory dynamics. 
These oscillations could result in unsuccessful or delayed flipping.
The work identified nondimensional parameters governing successful sail inversion and provided a simplified framework for understanding and controlling sail behavior during a tack~\cite{mavroyiakoumou2025sail}.

In this study, we will also consider the 2D inviscid model of \cite{mavroyiakoumou2025sail}, with vortex shedding at the trailing edge of the sail membrane only. We will simplify the model further, so that we can use gradient-based optimization to study optimal sail kinematics.

This work is also connected to a more general set of studies that consider how elastic structures move between bistable states in fluid flows \cite{gomez2017passive,kim2021snap,chen2023snap,ma2024flow,cui2025snap}. Here we consider a particular transient motion while other studies have considered flow-driven instabilities \cite{deparday2018experimental,li2021flow,wu2026fluid} and membrane motions geared towards propulsion \cite{waldman2017camber,bleischwitz2017fluid,he2020fluid,tiomkin2022unsteady,bleischwitz2016aeromechanics,li2024aeroelastic,gehrke2022aeroelastic,zhang2026flapping}.

\section{Inviscid vortex sheet model \label{sec:VSmodel}}

\begin{figure}[h]
\captionsetup{justification=justified, singlelinecheck=false}
    \centering
\includegraphics[width=\textwidth]{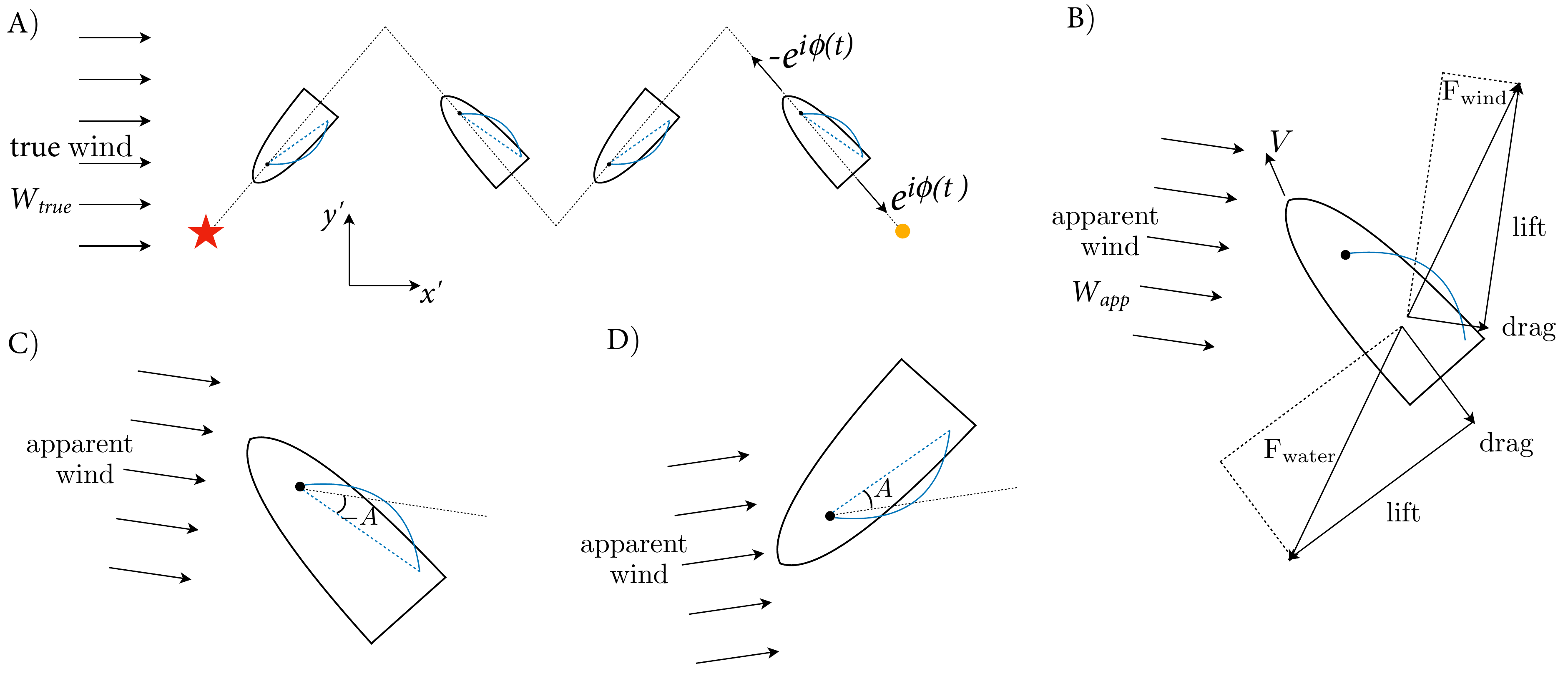}
   \caption{Schematic representations of the tacking maneuver. A) Diagram showing the sailboat between three   tacking maneuvers, from the starting point (orange circle) to the final destination (red star). The boat turns counterclockwise, then clockwise, then counterclockwise as it moves upwind along a zig-zag path. The sail membrane is shown as a blue solid curve and the chord connecting the membrane's leading and trailing edges is shown as a blue dashed line. The true wind is horizontal and  
   $-e^{i\phi(t)}$ is a unit vector giving the direction of the sailboat's velocity $V$. In all the panels of this figure, the boat is shown in the absolute frame, with the $x'$-$y'$ axes shown. B)~A force diagram illustrating the lift and drag components of the wind and water forces on a sailboat. When the sailboat is moving at a constant speed $|V|$, $\mathrm{F}_{\mathrm{wind}}$ is equal and opposite to $\mathrm{F}_{\mathrm{water}}$. The force diagram is an adapted version of~\cite[fig.~3.4]{kimball2009physics}. 
   C,D) The steady sailing states before and after the tacking maneuver, shown as two mirror-image configurations. The angles that the sail's chord makes with the apparent wind are denoted $-A$ and $A$, respectively. Figure modified from \cite{mavroyiakoumou2025sail}.
  }
    \label{fig:SchematicSailFigEdited}
\end{figure}

In figure \ref{fig:SchematicSailFigEdited} we give a schematic representation of the tacking maneuver used to sail upwind. Panel A approximates the sailboat's trajectory as a zigzag path, in which the sailboat moves with a direction of $-e^{i\phi(t)}$. The reason for the minus sign is that it will be convenient to have $\phi = 0$ correspond to moving directly upwind. Due to the finite time needed to change direction, the sharp corners of the zigzag path are actually curved. Panel B shows the net forces from the wind and water on the boat during two of the snapshots from panel A. The apparent wind velocity $W_{app}$ is the wind velocity in a frame that moves with the sailboat, i.e.~$W_{app} = W_{true} - V$, where $W_{true}$ is the wind velocity in the absolute frame of panel A. $\mathrm{F_{wind}}$, the force of the wind on the entire boat, is mainly due to forces on the curved sail (blue), and is a resultant of lift and drag forces, perpendicular and parallel to $W_{app}$, respectively. In steady motion, $\mathrm{F_{water}}$ provides an equal and opposite force due to forces of the water on the hull, including the keel. Since $\mathrm{F_{wind}}$ has a positive component in the direction of $V$, the boat's velocity, it propels the boat forward. As $V$ tilts closer to the upwind direction, the boat has a shorter path to move upwind, but the component of $\mathrm{F_{wind}}$
in the direction of $V$ decreases, eventually becoming negative in the ``no-go zone," a range of directions  centered on the upwind direction ($\phi$ = 0 in panel A). Hence the boat cannot sail directly upwind, and a zigzag path is needed to reach an upwind destination. As $V$ tilts farther from the upwind direction and becomes more perpendicular to it, the component of $\mathrm{F_{wind}}$
in the direction of $V$ increases, but less upwind progress is made on each segment of the zigzag. In general, there is an optimal heading (direction of $V$ relative to the wind) for efficient upwind propulsion \cite{kimball2009physics}.
The process of changing the boat's direction from one side of the wind to the other is called ``tacking." 

During tacking, the sail is moved from one side of the boat (and wind) to the other, as shown in panel A, and in a close-up view in panels C and D. From C to D, the boat has been turned (using the rudder) and the sail's trailing edge has been moved from one side of the boat to the other. 
We define the sail's angle of attack as the angle between the chord (the line connecting the sail endpoints) and the apparent wind velocity direction. We assume the angle of attack starts at $-A$ and ends at $A$, as shown in panels C and D. 
During tacking, the propulsive force from $\mathrm{F_{wind}}$ is lost when the boat heading enters the no-go zone, and regained when it exits, once the sail adopts the mirror-image shape. Thus the boat decelerates during tacking, so in sailboat racing it is desirable to minimize the time spent in the tacking maneuver \cite{colgate1996fundamentals,marchaj2003sail,kimball2009physics,northsails}.

\begin{figure}[h]
    \centering
\includegraphics[width=.6\linewidth]{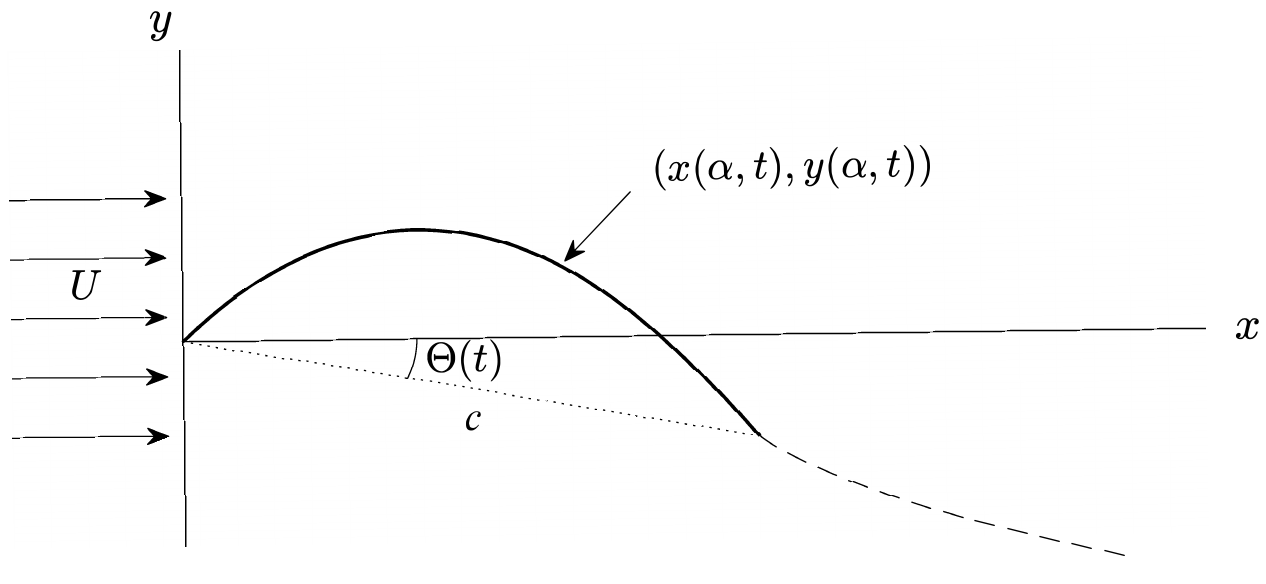}
    \caption{
   Schematic diagram of a flexible sail membrane (solid curved line) at an instant in time, in a rotating reference frame in which the apparent wind $W_{app}$ is horizontal. We approximate $|W_{app}|$ as a constant $U$.  Here $(x(\alpha,t),y(\alpha,t))$ is the membrane position, $c$ is the chord length (the distance between the endpoints), $\Theta(t)$ is the instantaneous angle of attack (i.e.\ the angle between the sail chord and the apparent wind), and the dashed line is the free vortex sheet wake. Figure adapted from \cite{mavroyiakoumou2025sail}.}
\label{fig:schematicMembrane}
\end{figure}

It is reasonable to approximate $W_{true}$ as constant during the tack, and define the absolute frame horizontal ($x'$) axis as its direction. The boat velocity $V(t)$ depends on properties of the boat beyond those of the sail, such as the total boat mass, the hull shape, and the fluid flow (air and water) around the entire boat. To keep the problem manageable, we focus only on the sail-air interaction and do not calculate $V(t)$. We approximate its magnitude $|V(t)|$ as constant during the tack, i.e.~the boat does not lose much speed. 

The apparent wind is 
\begin{align}
    W_{app} = W_{true}-V = W_{true} + |V|e^{i\phi(t)} \approx Ue^{i\lambda(\phi(t))} \,\;;\;  \lambda\equiv \arg(W_{app}).\label{WAppBoat}
\end{align}

At the end of (\ref{WAppBoat}), we approximate the magnitude of $W_{app}$ as a constant $U$, approximately its average during the tack. The error in this approximation is small even for relatively large variations in boat heading, i.e.~large values of $\phi(t)$ during the tack. In upwind sailing the boat speed is typically between 0.5 and 1 times the wind speed, so 
$0.5 \leq |V|/W_{true} \leq 1$ \cite{kimball2009physics}. For typical sailboat tacking, $\phi(t)$ varies from $-\pi/4$ to $\pi/4$ \cite{kimball2009physics}. In appendix~\ref{app:UError} we show that the maximum relative error in (\ref{WAppBoat}) over $-\pi/4 \leq \phi \leq \pi/4$ can be made as small as 0.0396 when $U$ is chosen optimally. I.e.
\begin{align}  
\min_U \max_{-\pi/4 \leq \phi \leq \pi/4}\left|\frac{W_{true} + |V|e^{i\phi} - Ue^{i\lambda(\phi)}}{W_{true} + |V|e^{i\phi}}\right| = 0.0396
\end{align}
if $0.5 \leq |V|/W_{true} \leq 1$. If we increase the range of $\phi$ to $[-\pi/3,\pi/3]$, a different constant $U$ minimizes the maximum relative error, giving 0.0718 in this case.

We will solve the problem in the moving (translating and rotating) frame shown in figure \ref{fig:schematicMembrane}, in which the front of the sail is fixed and the oncoming wind is horizontal, with a speed that is equal to $U$, approximated as constant. The origin of this frame moves at velocity $V$ in the absolute (non-moving) reference frame. The $x$ axis of this frame is aligned with the apparent wind which is $W_{app} = Ue^{i\lambda(\phi(t))}$, so the $x$ axis has an angle of $\lambda(\phi(t))$ with respect to the $x'$ axis.  We define the sail angle of attack $\Theta(t)$ as its chord angle in the moving frame of figure \ref{fig:schematicMembrane}. Therefore, the sail angle is $\Theta(t)+\lambda(\phi(t))$ with respect to the $x'$ axis in the absolute frame. In the absolute frame, the direction of the boat centerline from bow to stern is approximately opposite to that of the boat velocity, so it has an angle of $\phi(t)$ with respect to the $x'$ axis. Thus the sail angle with respect to the centerline is approximately $\Theta(t)+\lambda(\phi(t))-\phi(t)$. It depends on the boat orientation $\phi(t)$ and the boat speed relative to the true wind speed, $|V|/W_{true}$, implicitly through $\lambda(\phi(t))$. In the rest of this work we will focus on $\Theta(t)$ only and not discuss $\lambda(\phi(t))$ and $\phi(t)$.

We write the position of the sail membrane as $\zeta(\alpha,t) = x(\alpha,t)+iy(\alpha,t)$ in the moving reference frame of figure 
\ref{fig:schematicMembrane} and 
$\zeta'(\alpha,t) = x'(\alpha,t)+iy'(\alpha,t)$ in the absolute reference frame, and, in this section only, we also use the unprimed and primed notation for other quantities (e.g.~the tangent angle) in the moving and absolute reference frames, respectively. 
Here $\alpha$ is the material coordinate (the same in both frames), $-L\leq \alpha\leq L$, and $t$ is time. $\alpha$ is the membrane arc length coordinate in the unstretched state and $L$ is half the total length in this state.

In the absolute frame, the force balance for a small segment of membrane of length $\Delta\alpha$ is
\begin{equation}\label{eq:dimensionalMembrane}
    \rho_s hW \partial_{tt}\zeta'(\alpha,t)\Delta \alpha=T(\alpha+\Delta\alpha,t)\mathbf{\hat{s}}'-T(\alpha,t)\mathbf{\hat{s}}'-[p]_-^{+}(\alpha,t)\mathbf{\hat{n}}'W(s(\alpha+\Delta\alpha,t)-s(\alpha,t)).
\end{equation}
Here $\rho_s$ represents the mass per unit volume of the undeflected membrane, $h$ is the membrane's thickness, and~$W$ its spanwise width, all uniform along the length. Like the fluid flow, the motions of the sail membrane are assumed to be invariant in the spanwise direction (along~$W$), and the effect of gravity is neglected for simplicity.  
$T$ is the tension in the membrane,
given by linear elasticity~\cite{carrier1945non,narasimha1968non,nayfeh2008linear} as
\begin{equation}\label{eq:tensionForce}
    T(\alpha,t)=EhW(\partial_{\alpha} s(\alpha,t)-1).
\end{equation}
Here $E$ is the Young's modulus and $s(\alpha,t)$ is the arc length coordinate (the same in the absolute and moving frames).  
$[p]_-^+$ is the pressure jump across the membrane. The unit vectors tangent and normal to the membrane are $\mathbf{\hat{s}}'=\partial_\alpha\zeta'(\alpha,t)/\partial_\alpha s(\alpha,t)=e^{i\theta'(\alpha,t)}$ and $\mathbf{\hat{n}}'=i\mathbf{\hat{s}}'=ie^{i\theta'(\alpha,t)}$, respectively, with $\theta'(\alpha,t)$ the local tangent angle and $\partial_\alpha s$ the local stretching factor.
We use~$+$ to denote the side towards which the membrane normal~$\mathbf{\hat{n}}'$ is directed, and~$-$ for the other side. However, for the remainder of this paper, we usually drop the $+$ and $-$ for ease of notation. 

Dividing~\eqref{eq:dimensionalMembrane} by $\Delta\alpha$ and taking the limit $\Delta\alpha\to 0$, we obtain
\begin{equation}\label{eq:dimensionalMembraneEq}
    \rho_shW\partial_{tt}\zeta'(\alpha,t) = \partial_\alpha(T(\alpha,t)\mathbf{\hat{s}'})-[p](\alpha,t)W\partial_\alpha s\mathbf{\hat{n}'}.
\end{equation}

After nondimensionalizing length by $L$, time by $L/U$, and pressure by $\rho_f U^2$, where $\rho_f$ is the density of the fluid and $U = |W_{app}|$ is the oncoming flow speed, \eqref{eq:dimensionalMembraneEq} becomes the nonlinear, extensible membrane equation
\begin{equation}\label{eq:membrane}
R_1\partial_{tt}\zeta' -R_3\partial_\alpha ((\partial_\alpha s-1)\mathbf{\hat{s}'})=-[p]\partial_\alpha s\mathbf{\hat{n}'}.
\end{equation}
In \eqref{eq:membrane},  $R_1=\rho_sh/(\rho_f L)$ is the dimensionless membrane mass and  $R_3=Eh/(\rho_f U^2 L)$ is the dimensionless stretching rigidity, assumed to be spatially uniform. For sails, typically the mass density parameter $R_1 < 0.1$ \cite{mavroyiakoumou2025sail}, so for simplicity we approximate it as zero, yielding
\begin{equation}\label{eq:membrane0}
-R_3\partial_\alpha ((\partial_\alpha s-1)\mathbf{\hat{s}'})=-[p]\partial_\alpha s\mathbf{\hat{n}'}.
\end{equation}
By applying a rotation to both sides of this equation, $\{\mathbf{\hat{s}'},\mathbf{\hat{n}'}\}$ maps to $\{\mathbf{\hat{s}},\mathbf{\hat{n}}\}$, the tangent and normal vectors in the moving frame, so the membrane equation is written as
\begin{equation}\label{eq:membrane1}
-R_3\partial_\alpha ((\partial_\alpha s-1)\mathbf{\hat{s}})=-[p]\partial_\alpha s\mathbf{\hat{n}}.
\end{equation}
In order to solve (\ref{eq:membrane1}) using only quantities in the moving frame, we will now write $[p]$ in terms of the flow and membrane position and velocity in the moving frame. 

In the moving frame, the inviscid flow can be represented by a vortex sheet (a curve across which the tangential velocity component is discontinuous~\cite{saffman1992vortex}) whose position and strength evolve in time. The vortex sheet consists of a ``bound" part and a ``free" part. The bound vortex sheet coincides with the membrane for $-1\leq\alpha\leq 1$ and the free vortex sheet emanates from the trailing edge of the membrane at $\alpha=1$. They both have strength densities denoted by $\gamma$ and positions denoted by $\zeta$.
The complex conjugate of the fluid velocity at any point $z$ not on the vortex sheets is a sum of the horizontal background flow with speed unity and the flow induced by the bound and free vortex sheets,
\begin{equation}
u_x(z)-iu_y(z)= 1 +\frac{1}{2\pi i}\int_{-1}^1\frac{\gamma(\alpha,t)}{z-\zeta(\alpha,t)}\partial_\alpha s \,\d\alpha+\frac{1}{2\pi i}\int_1^{1+s_{\max}(t)} \frac{\gamma(s,t)}{z-\zeta(s,t)}\d s.
\end{equation}
To determine the bound vortex sheet strength $\gamma$ we require that the fluid does not penetrate the membrane, which is known as the kinematic boundary condition. Here $\gamma$ represents the jump in the component of the flow velocity tangent to the membrane from the $-$ to the $+$ side, i.e.\ $\gamma=-[(u_x,u_y)]^+_-\cdot\mathbf{\hat{s}}$. The normal components of the fluid and membrane velocities are equal along the membrane:
\begin{equation}\label{eq:kinematic}
   \nu(\alpha,t) =\mathrm{Re}\left\{ \mathbf{\hat{n}}\left( 1+\frac{1}{2\pi i} {\Xint-_{-1}^{1} }\frac{\gamma(a,t)\partial_\alpha s(a,t)}{{{\zeta(\alpha,t)}}-\zeta(a,t)}\,\text{d}a+\frac{1}{2\pi i }\int_{1}^{1+s_{\max}(t)}\frac{\gamma(s,t)}{\zeta(\alpha,t)-\zeta(s,t)} \text{d} s\right)\right\},
\end{equation}
where $\nu$ is the component of the membrane's velocity that is normal to the membrane in the moving frame and $\mathbf{\hat{n}}$ is written as a complex scalar. Solving~\eqref{eq:kinematic} for $\gamma$ requires an additional constraint that the total circulation is zero for a flow started from rest, by Kelvin's circulation theorem. At each instant the part of the circulation in the free sheet, or alternatively, the strength of $\gamma$ where the free sheet meets the trailing edge of the membrane, is set by the Kutta condition which makes the velocity finite at the trailing edge. At every other point on the free sheet, $\gamma$ is set by the criterion that circulation (the integral of $\gamma$) is conserved at fluid material points of the free sheet. We evolve the position of the free vortex sheet using the Birkhoff-Rott equation as described in~\cite{alben2009simulating, mavroyiakoumou2020large}.

In appendix \ref{app:pFrames} we show that the pressure jump in the moving frame is given by:
\begin{equation}\label{eq:pressure}
    \partial_\alpha s\partial_t\gamma+(\mu - \tau)\partial_\alpha\gamma +\gamma(\partial_\alpha\mu-\partial_\alpha s\nu \kappa)=\partial_\alpha[p],
\end{equation}
which is the same formula as for the absolute frame \cite{mavroyiakoumou2020large}, except that all quantities are now defined in terms of the flow and membrane positions and velocities in the moving frame.

In \eqref{eq:pressure}, $\mu$ is the tangential component of the average flow velocity at the membrane,
\begin{equation}\label{eq:mu}
\mu(\alpha,t)=\text{Re}\left\{\hat{\mathbf{s}}\left( 1+\frac{1}{2\pi i} \Xint-_{-1}^{1} \frac{\gamma(a,t)\partial_\alpha s(a,t)}{\zeta(\alpha,t)-\zeta(a,t)}\,\text{d}a+\frac{1}{2\pi i }\int_{1}^{1 + s_{\max}(t)}\frac{\gamma(s,t)}{\zeta(\alpha,t)-\zeta(s,t)} \text{d} s\right)\right\},
\end{equation}
and $\tau$ is the component of the membrane's velocity that is tangent to the membrane in the moving frame.
The pressure jump across the free sheet is zero, which yields
\begin{equation}\label{eq:pJumpTE}
[p](1,t)=0,
\end{equation}
the boundary condition we use to integrate \eqref{eq:pressure} and obtain
$[p](\alpha,t)$ on the membrane.

The time-dependent boundary conditions are:
\begin{align}
\text{leading edge:}\quad&
    x(-1,t) = 0; \quad y(-1,t) = 0,\label{eq:bc_LE}\\
\text{trailing edge:}\quad&  x(1,t) = c\cos \Theta(t); \quad y(1,t) =c\sin \Theta(t),\label{eq:bc_TE}
\end{align}
where $c$ is the chord length (sometimes just called the ``chord").
A common strategy for curving a sail, and therefore increasing lift, is to move the trailing edge towards the leading edge, i.e.~choose $c <$ 2 \cite{nielsen1963theory,newman1987aerodynamic,kimball2009physics}. If it were straight, the sail would then be under compression, so to decrease elastic energy it buckles into a curved shape. With zero bending modulus, there are infinitely many wrinkled shapes with zero elastic energy; the shape is determined by the coupled fluid-sail interaction in the membrane equation (\ref{eq:membrane}). If we instead take $c > 2$, the sail is under an initial stretch or pre-tension. The dimensionless tension is the dimensionless version of (\ref{eq:tensionForce}), i.e.
\begin{equation}\label{eq:tensionNondim}
    T(\alpha,t)=R_3(\partial_{\alpha} s(\alpha,t)-1),
\end{equation}
and is 
\begin{align}
T_0 = R_3 (c/2-1)    
\end{align}
in the flat state. We call $T_0$ the pre-tension (or, if $T_0 <0$, the pre-compression). In \cite{mavroyiakoumou2025sail}, $T_0$ is also the tension in the initial flat state, but in that work the initial flat state always has length 2, versus $c$ in the present work.

\section{Steady equilibrium solutions \label{sec:steady}}

In \cite{mavroyiakoumou2025sail} we solved the system of equations above using a time-stepping procedure with implicit and explicit substeps of each time step, as described in \cite{alben2009simulating}. In the implicit substep, equations (\ref{eq:membrane}), (\ref{eq:kinematic}), and (\ref{eq:pressure}) are solved as a coupled nonlinear system for $\zeta$, $\gamma$, and $[p]$, together with the auxiliary equations and boundary conditions (\ref{eq:mu})--(\ref{eq:bc_TE}). We used Broyden's method \cite{broyden1965class,ralston2001first}, a quasi-Newton method. In the explicit substep, points on the free vortex sheet are advected to their positions at the next time step using second-order Adams-Bashforth, except for the newly-created point at the trailing edge \cite{alben2009simulating}.

In this work, we will use a modified version of the time-stepping iterative method to compute steady solutions to the equations. These steady solutions will be used as the initial condition for the unsteady solutions. 
In section \ref{sec:SmallAmp}, we will develop a small-amplitude approximation that makes the unsteady solver much faster and therefore more amenable to optimization. 

To compute steady membrane solutions, 
we start with the iterative method of \cite{alben2009simulating,mavroyiakoumou2020large,mavroyiakoumou2025sail} but we use a collocation method to compute $\gamma$ instead of Chebyshev coefficients, so the
unknowns are reduced to the membrane position $\zeta$ on the grid (a Chebyshev-Lobatto grid with 41 grid points) and the total circulation in the free vortex sheet. 

We develop a special version of the time-stepping numerical method that converges to the steady equilibrium solutions. In the steady solution, the membrane is at a nonzero angle of attack $A_0$ with a curved shape, and a nonzero circulation that is set by the Kutta condition of finite flow velocity at the body's trailing edge. To obtain the steady solution, we start with the membrane at zero angle of attack and add a constant $T_c = 2+R_3(1-c/2)$ to the tension so that the flat state is stable with tension $T = T_c +R_3(c/2-1)$ = 2. We then smoothly evolve the chord angle of attack to its steady value $A_0$ by setting $\Theta(t) = A_0(1-e^{-t^3/\eta^3})$ in (\ref{eq:bc_TE}) with $\eta = 0.2$ and with time step $\Delta t = 0.01$. At $t = 10$, the membrane is approaching its steady shape, but only slowly because the velocity (and pressure jump) on the membrane induced by portions of the free vortex sheet at a downstream distance $R$ shed during the startup decay slowly, like $1/R$, or $1/t$ since they advect downstream at approximately the unit background flow speed. Therefore, starting at $t = 10$, we increase the time step $\Delta t$ by a factor of 1.4 every 10 time steps, 
so the time-stepping is now fictitious, and evolve the flow until $t = 10^{10}$, at which point the free vortex sheet is at a very large distance from the body ($\approx 10^{10}$), and the steady-state flow is attained to a very good approximation. We divide $T_c$ by a factor of 1.4 after every 10 fictitious time steps, so it is very small in the final steady solution. Since $T_c$ is an artificial initial stabilizing term in this procedure, and does not appear in the actual equations we are solving, we effectively eliminate its effect on the steady solution. 
Given a steady equilibrium at one value of $A_0$, we then continue the fictitious time-stepping, but now varying $A_0$ by a small amount with each time step, to obtain steady equilibria over a range of $A_0$.

\begin{figure}[h]
\captionsetup{justification=justified, singlelinecheck=false}
    \centering
\includegraphics[width=0.9\textwidth]{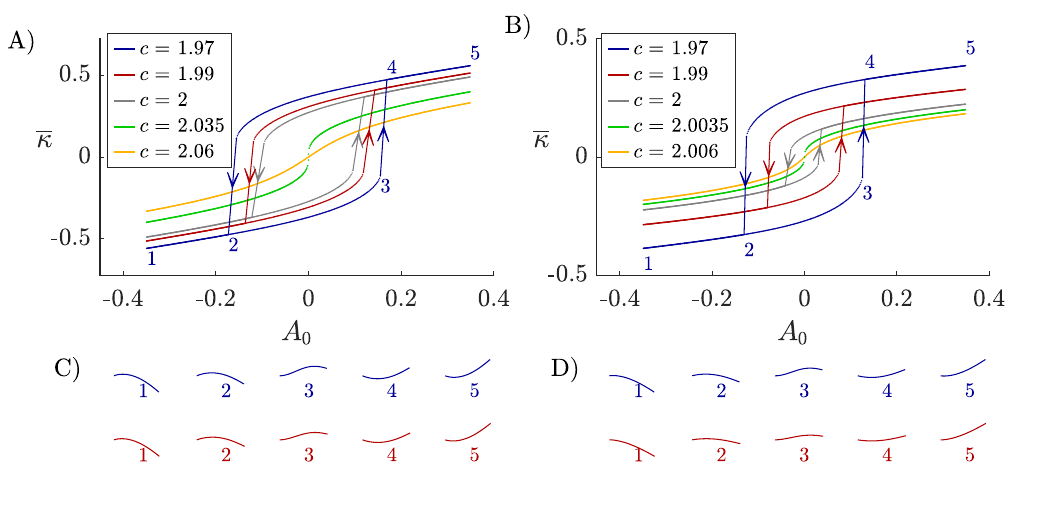}
   \caption{Hysteresis loops showing regions of bistability of the steady membrane shapes. The steady membranes' mean curvatures $\bar{\kappa}$ are plotted as the steady angle of attack $A_0$ is increased from $-0.35$ radians ($-20^\circ$) to 
0.35 radians and decreased back to $-0.35$ radians at $R_3$ = 10$^2$ (panel A) and 10$^3$ (panel B), for five different $c$, listed in the legend of each panel. Panels C and D show the equilibrium membrane shapes at locations labeled 1--5 in panels A and B.
  }
    \label{fig:HysteresisFig}
\end{figure}

Figure  \ref{fig:HysteresisFig} plots the equilibria as $A_0$ is increased from $-0.35$ radians ($-20^\circ$) to 
0.35 radians and decreased back to $-0.35$ radians at $R_3$ = 10$^2$ (panel A) and 10$^3$ (panel B), for five different $c$ in each panel. Writing the membrane curvature as $\kappa = \partial_s \theta$, we plot the membranes' mean curvatures
\begin{align}
\bar{\kappa} = \frac{1}{2}\int_{-1}^1 \kappa \, d\alpha    
\end{align} 
versus $A_0$. At the three smallest $c$ in each panel, we find hysteresis loops, showing bistability over a range of $A_0$ centered at 0. In panels C and D we show the equilibrium membrane shapes at locations labeled 1--5 along the two outermost hysteresis loops, in blue and red. The membranes are concave down along the lower branch and concave up along the upper branch, with shapes 4 and 5 mirror images of 2 and 1, respectively. Shapes labeled 3 have curvatures of both signs and occur at the $A_0$ values where the lower branch becomes unstable, so there is a jump to shape 4 when $A_0$ is increased slightly.

Previous studies have found that for $0 \leq T_0  = R_3(c/2-1) < 1.73$, the membrane is linearly unstable in the flat state and undergoes a static divergence instability \cite{tiomkin2017stability,newman1991stability,mavroyiakoumou2021eigenmode}. Sails may operate both above and below this threshold in order to achieve the optimal curvature for propulsive forces and stability \cite{kimball2009physics}. In lighter winds, one may choose $c/2 - 1 < 0$, i.e.~a negative pre-tension, to buckle the sail into a curved shape and obtain greater lift forces. In heavier winds, one may choose $c/2 - 1 > 0$, a positive pre-tension, flattening the sail to improve sailboat stability and decrease drag \cite{kimball2009physics}. The ``camber ratio'' is the maximum deflection of the sail above the chord (the line connecting the endpoints), divided by the chord length. Optimal camber ratios may range from 5\% in heavy winds to 15\% in light winds \cite{marchaj1980aero}.

The second largest $c$ (2.035 and 2.0035, green) are chosen so that $T_0 = R_3(c/2-1) = 1.75$ in panels A and B, which is slightly above the critical pre-tension $\approx 1.73$ for instability of the flat state at $A_0 = 0$ \cite{mavroyiakoumou2020large,tiomkin2017stability}, so here $\bar{\kappa} = 0$ when $A_0 = 0$ and there is no bistability. The largest  $c$ values (2.06 and 2.006, orange) correspond to a larger pre-tension ($T_0 = 3$), further above the stability boundary.

\section{Parameter space and objective function}

For the $c$ and $A_0$ with bistability, the preferred equilibrium shapes are those with single-signed curvature (e.g.~shape 4 is better than shape 3), because they have a larger lift force \cite{mavroyiakoumou2025sail} and are more stable. For the preferred shapes, $\bar{\kappa}$ has the same sign as $A_0$, i.e.~they lie on the lower branch for $A_0 < 0$ and the upper branch for $A_0 > 0$.
The goal of this work is to move the membrane from one of the preferred shapes on the lower branch ($A_0 = -A < 0$) to
its mirror image on the upper branch ($A_0 = A > 0$) as quickly as possible, by optimizing over a set of angle-of-attack control functions (or ``tacking functions") $\Theta(t)$ that change from $-A$ at $t = 0$ to $A$ at $t = t_f$, a given final time.
This means, for example, moving from state 1 to state 5, or state 2 to state 4, as quickly as possible. These states fall outside the range of $A_0$ with bistability, so any $\Theta(t)$ with the correct initial and final angle of attack will cause the transition, but our goal is to find the one that does it as quickly as possible. For states within the bistable range of $A_0$, the goal is the same, and here the membrane can get stuck in the metastable state (e.g.~state 3) and never reach the desired mirror-image state (for metastable state 3, this would be a state close to state 4 but with a slightly smaller $A_0$, equal to that of state 3).

For the unsteady optimal tacking solutions that follow, we will use the same two $R_3$ values (100 and 1000) and the same five $c$ values. We will use three $A$ values for the angle of attack: 2.5$^\circ$, 5$^\circ$, and 7.5$^\circ$ (0.044, 0.087, and 0.13 radians). In all cases, $R_3$ is relatively large, $c$ varies in a small range about 2,
and $A$ is relatively small (smaller than the angles of attack of states 1-5 in figure \ref{fig:HysteresisFig}), so the membrane deflection is small to moderate, and the assumption of attached flow up to the trailing edge is reasonable.

For comparison, in \cite{mavroyiakoumou2025sail} we used smaller $R_3$ (10 and 100) and larger $A$ (5$^\circ$, 10$^\circ$, and 20$^\circ$), resulting in larger deflections. In that work we varied $T_0$ instead of $c$, and used $T_0 = 10^{-2}, 10^{-1}$, and $10^0$, corresponding to $c$ between 2 and 2.035 at $R_3 = 100$. We briefly considered $c$ = 1.5 and 1.9 at the end of \cite{mavroyiakoumou2025sail}, in a few examples. In  \cite{mavroyiakoumou2025sail} we varied $R_1$ over $[10^{-2},10^{-1},10^{0},10^1,10^2]$ whereas here $R_1 = 0$. Although there is no solid inertia, there is still fluid inertia, which has a significant effect on the dynamics.

The main difference between the current paper and \cite{mavroyiakoumou2025sail} is the choice of $\Theta(t)$.
In \cite{mavroyiakoumou2025sail} we varied $\Theta(t)$ mainly using two parameters. The first was the tack time, the time at which $\Theta(t)$ reaches its final value $A$, and was set to 10 or 80. The second was called the offset, and corresponded approximately to the concavity of the $\Theta(t)$ profile. Three values were used, giving concave-up, straight, and concave-down profiles. A third parameter, the overshoot, was considered more briefly, and was used to increase $\Theta(t)$ above its final value $A$ to free the membrane from the metastable state. 

Here, we select $\Theta(t)$ in two different ways. In the first, we define 
$\Theta(t)$ by a set of three parameters---one for the tack time parameter and two for the $\Theta$ profile shape. We simulate the dynamics over 9 tack times and 17 values of each of the shape parameters, giving 9$\times$17$\times$17 choices of $\Theta(t)$, a much larger space than the 2$\times$3 choices of $\Theta(t)$ in \cite{mavroyiakoumou2025sail}. The second way that we define $\Theta(t)$ is by using a Chebyshev series in $t$ with either 4 or 6 coefficients. Adding 1 for the tack time and 1 for an amplitude parameter, this gives a 6- or 8-dimensional space of kinematics that is too large to study exhaustively. So here we instead use gradient-based optimization (BFGS) with 40--160 random initial states to find locally optimal $\Theta(t)$.

In \cite{mavroyiakoumou2025sail} we focused in general on simply whether the membrane reached the desired final (mirror-image) state rather than the metastable state, and for which choices of the different parameters. In selected cases we considered how long the membrane takes to reach the desired state. To do this, we defined a measure of the distance of the membrane from the desired state, that we will also use here, and refer to as the ``flip distance":

\begin{align}
\mbox{Flip distance} = \Upsilon(t)\equiv{\displaystyle\int_{-1}^1 (y(\alpha,t)-y_f(\alpha))^2 \d \alpha} \bigg/ { \displaystyle\int_{-1}^1 (y_i(\alpha) - y_f(\alpha))^2 \d \alpha}.
\label{eq:flipDist}
\end{align}
The membrane starts at a point on the more stable branch of equilibria, with deflection given by $y(\alpha,0) = y_i(\alpha)$, and the desired final state is the mirror image, with deflection $y_f(\alpha) = -y_i(\alpha)$. Thus
$\Upsilon(t)$ is 1 at $t = 0$ and decreases to 0 as the desired final state is approached. 

We now define the ``flip time" as a measure of the time needed to reach the final state:
\begin{align}
    t_{flip} \equiv \int_0^{t_f} \Upsilon(t) \d t.
\label{eq:flipTime}
\end{align}
Here $t_f$ is a prescribed final time of the simulation, set to 8 in the following results. This value is easily large enough to identify desirable states, which typically have
$t_{flip} \lesssim 1$, so $\Upsilon(t)$ is very 
small for $t \gtrsim 3$.
In general, $y(\alpha,t_f) \neq y_f(\alpha)$, but may be very close to it.
If $\Upsilon(t)$ is a step function, i.e.~uniformly 1 for $0 \leq t < t_A$ for some $t_A$ and then 0 for $t > t_A$, then $t_{flip} = t_A$.
If instead $\Upsilon(t)$ decreases linearly from 1 to 0 over $0 \leq t < t_A$, then $t_{flip} = t_A/2$, half that of the step function, which reflects the fact that the distance from the final state is half that of the step function during the transition, on average.

In \cite{mavroyiakoumou2025sail} we instead defined the flip time as the latest time at which $\Upsilon(t)$ exceeded a certain threshold value. 
In this work we will use the flip time (\ref{eq:flipTime}) as our objective function, and try to minimize it over the space of parameters defining $\Theta(t)$.
In summary, in this paper we define the initial and target final states of the membrane by using three parameters ($R_3$, $c$, and $A$) that are similar to but slightly different from those in \cite{mavroyiakoumou2025sail}, giving smaller membrane deflections. We then use much larger numbers of parameter values to describe the tacking kinematics function $\Theta(t)$ and thereby obtain a more detailed understanding of its effect on the membrane motion and the flip time.

We also considered the problem of minimizing the work needed to perform the maneuver. However, in a large number of cases the work done by the trailing edge support point on the membrane is negative. The velocity of the trailing-edge support point is always normal to the chord, and typically moves in the counterclockwise sense with respect to the fixed leading edge during the tacking motion. Meanwhile, the tension force exerted on the membrane by the trailing edge support point has a component normal to the chord that is clockwise about the leading edge, at least at early times, due to the downward slope of the membrane there in the initial state. So the dot product of force and velocity exerted on the membrane is negative, at least initially. We found that negative work is needed for successful tacking in many cases, so we only consider the flip time 
as the objective.

\section{Small-amplitude model \label{sec:SmallAmp}}

The model in section \ref{sec:VSmodel} is challenging to optimize because the equations have several complications, particularly on the fluid side. The fluid equations are coupled nonlinear integro-differential equations, including the Birkhoff-Rott equation for the free vortex sheet, which grows with time. 

In order to find the optimal tacking procedure, it is very useful to simplify the equations under the assumption of small-amplitude deflections, an approach that dates back to aerodynamics and aeroelasticity studies of the 1920s and 1930s \cite{wagner1925entstehung,Theodorsen1935,bisplinghoff2002pa,dowell1989modern,eldredge2019mathematical,dimitriadis2023unsteady}.

The tangential and normal components of the force-balance equation (\ref{eq:membrane1}) with $R_1 = 0$ are
\begin{align}
R_3\partial^2_\alpha s &= 0, \label{FBalTangent} \\
R_3(\partial_\alpha s-1)\kappa &= [p]. \label{FBalNormal}
\end{align}

Without any small-deflection approximation, the tangential equation (\ref{FBalTangent}) implies 
$\partial_\alpha s \equiv$ constant, so the membrane stretches or compresses uniformly when $R_1 = 0$. 

\begin{figure}[h]
    \centering
\includegraphics[width=.4\linewidth]{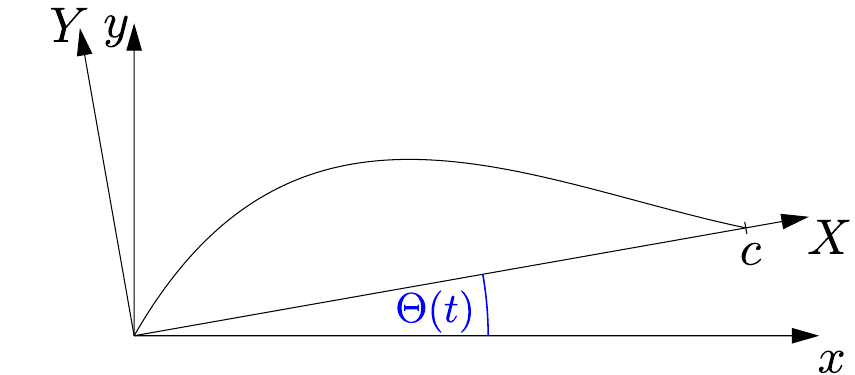}
    \caption{The moving frame $(x,y)$ and the body frame $(X,Y)$. The body frame is rotated from the moving frame by the angle of attack (or tacking angle) $\Theta(t)$.
   }
\label{fig:RotatedFrameFig}
\end{figure}

We have already defined the moving frame coordinates by $(x, y)$. We now write the membrane position in another (third) frame we call the ``body frame," that rotates with respect to the moving frame by the chord angle $\Theta(t)$ (see figure \ref{fig:RotatedFrameFig}), with coordinates $(X,Y)$. The coordinates of a given point in the two frames are related by:
\begin{align}
\left(\begin{array}{c}
     {x}  \\
     {y} 
\end{array} \right)  = \left(\begin{array}{cc}
    \cos{\Theta(t)} &  -\sin{\Theta(t)}\\
    \sin{\Theta(t)} & \cos{\Theta(t)}
\end{array} \right) 
\left(\begin{array}{c}
     X \\
      Y
\end{array} \right). \label{frames}
\end{align}
The elastic forces can be written in terms of the deflection in the body frame $Y = Y_{d}(X,t)$, $0 \leq X \leq c,$ and are independent of $\Theta(t)$, since a rigid-body rotation does not affect the strain. We will need to include geometrical nonlinearities in the elastic forces to model phenomena such as bistability. However, for the fluid forces we will use classical aerodynamic theory that is linearized in the body deflection $y(x,t)$. This implies $y \ll 1$ which by (\ref{frames}) requires $\Theta \ll 1$ and $Y_{d} \ll 1$. Then we can use a small-angle approximation to write
\begin{align}
 x = X + O\left(\Theta^2, \Theta Y\right), \label{xlin}\\
 y(x,t) = \Theta(t) X + Y_{d}(X,t) + O\left(\Theta^2Y, \Theta^3\right). \label{ylin}
\end{align}
Thus $y$ is approximately a sum of a linear function with slope $\Theta(t)$ and the deformation $Y_{d}(X,t)$, up to a relative error that is quadratic in deflection. Linear airfoil theory also requires small slopes, i.e.~$|\partial_x y| \ll 1$, so we naturally assume $Y_{d}(X,t)$ is a single-valued function of $X$. Thus we will write the elastic forces in terms of $Y_{d}(X,t)$, including nonlinear terms, and write the aerodynamic forces in terms of $\Theta(t)X + Y_{d}(X,t)$ by substituting the graph $\{X, \Theta(t)X + Y_{d}(X,t)\}$ for the usual moving-frame body position graph $\{x, y(x,t)\}$ in the linear airfoil theory.
 
The uniform stretching strain is
\begin{align}
\partial_\alpha s -1 = \frac{\mbox{Length}-2}{2} = \frac{1}{2}\int_0^{c} \sqrt{1+\partial_{X} {Y_d}^2} d{X} - 1 \approx \frac{c}{2} - 1 + O\left({Y_d}^2\right). \label{Stretch}
\end{align}

If $c/2 - 1 > 0$, equation (\ref{FBalNormal}) can be linearized as
\begin{align}
    R_3 (c/2 - 1) \partial_{XX}Y_{d} = T_0 \partial_{XX} Y_{d} = [p], \label{LinMembrane}
\end{align}
where $T_0$ is the pre-tension. 
If the membrane is linearly unstable, i.e.~$R_3 (c/2 - 1) < 1.73$, then nonlinear effects are needed for stable dynamics.
For small to moderate deflections, the pressure loading is generally destabilizing, and becomes more so as the deflection increases, even when nonlinear effects are included \cite{mavroyiakoumou2020large}.
By contrast, the tension in the fully nonlinear elastic term, $R_3 (\partial_\alpha s - 1)$, eventually becomes positive with sufficiently large deflections due to the increase of length, and becomes stabilizing.

In summary, with the membrane shape $Y_{d}(X,t)$ from (\ref{ylin}), we will derive $[p]$ up to linear order in $Y_{d}$ and $\Theta$, a common approach in airfoil theory \cite{katz2001low}. For the elastic term on the left-hand side of (\ref{FBalNormal}), we will need terms that are linear in $Y_d$ as well as higher-order (nonlinear) terms. 

\subsection{Small-amplitude constraints}

Now we discuss the constraints on $\Theta(t)$, $c$, and $R_3$ needed to ensure $|\Theta X+Y_d| \ll 1$. 
The chord angle $\Theta$ results in a membrane deflection $\sim \Theta$, so we assume $\max|\Theta(t)| \ll 1$.
Momentarily setting aside fluid forces and setting the chord angle $\Theta$ to zero, we consider the deflection due to compressing the ends, i.e.~$c < 2$. With $[p] = 0$ in (\ref{FBalNormal}), we have $\partial_\alpha s = 1$, so by (\ref{Stretch}) we have $Y_{d} \sim \sqrt{1-c/2}$. To have $|Y_{d}|\ll 1$, we therefore assume $\sqrt{1-c/2} \ll 1$.  

Now we include fluid forces again. By (\ref{FBalNormal}) and  (\ref{Stretch}),
$R_3((\frac{c}{2} - 1) + O(Y_{d}^2))\kappa \sim [p]$. With small deflections, $[p] \sim \max( |Y_{d}|,|\Theta|)$  \cite{batchelor1967introduction,bisplinghoff2002pa}. In the stable regime, i.e.~$R_3(\frac{c}{2} - 1) > 1.73$, we have 
$\kappa \sim [p]/(R_3(\frac{c}{2} - 1)) \sim \Theta/(R_3(\frac{c}{2} - 1)) \ll 1$.
In the unstable regime, i.e.~$R_3(\frac{c}{2} - 1) \leq 1.73$, initially
we have either compression or zero-to-moderately-small stretching. 
By the normal force balance (\ref{FBalNormal}),
$R_3((\frac{c}{2} - 1) + O(Y_{d}^2))\kappa \sim [p] \sim \max(|\kappa|, |\Theta|)$. We have already assumed $|\Theta| \ll 1$. If
$|\kappa| \lesssim |\Theta|$, then
$|\kappa| \sim |[p]/(R_3((\frac{c}{2} - 1) + O(Y_{d}^2)))| \sim |\Theta|/(R_3((\frac{c}{2} - 1) + O(Y_{d}^2))) \ll 1$ if $R_3((\frac{c}{2} - 1) + O(Y_{d}^2)) \gtrsim 1$.
If instead $|\Theta| \lesssim |\kappa|$, then 
$R_3((\frac{c}{2} - 1) + O(Y_{d}^2))|\kappa| \sim |[p]| \sim |\kappa|$, so for consistency, 
$R_3((\frac{c}{2} - 1) + O(Y_{d}^2)) \sim 1$. We can satisfy both criteria by assuming
$R_3((\frac{c}{2} - 1) + O(Y_{d}^2)) \sim 1$. Solving for $|Y_{d}|$ we have $|Y_{d}| \sim (R_3^{-1} + 1-c/2)^{1/2}$. For compression ($c/2 < 1$), we have already assumed $\sqrt{1-c/2} \ll 1$, so for compression,  
$|Y_{d}| \ll 1$ if $R_3^{-1/2} \ll 1$. For zero-to-moderate extension, i.e.~$0 \leq R_3(\frac{c}{2} - 1) < 1.73$,
$R_3((\frac{c}{2} - 1) + O(Y_{d}^2)) \sim 1$ is  satisfied by $|Y_{d}| \sim R_3^{-1/2}$, so again $R_3^{-1/2} \ll 1$ gives small deflections.
Consistent with this discussion, the scaling $|Y_{d}| \sim R_3^{-1/2}$ was found previously in the coupled fluid-membrane simulations of \cite{mavroyiakoumou2020large} when $R_3(\frac{c}{2} - 1) \ll 1.73$.

In summary, to have small deflections we need to assume $\max|\Theta(t)| \ll 1$ and $\sqrt{1-c/2} \ll 1$. And then we require a sufficiently large stretching modulus $R_3$: either $R_3(\frac{c}{2} - 1) > 1.73$ (in the stable regime) or $R_3^{-1/2} \ll 1$ (in the unstable regime). These conditions are satisfied by the $R_3$ values used in this work (100 and 1000), as well as the $c$ values ($\geq 1.97$). We consider $\Theta(t)$ values as large as 0.36, but for the optimal cases that are the focus of this work, $|\Theta(t)| \leq 0.2$.

\subsection{Modal expansion}

We expand $Y_{d}$ as a sum of modes
\begin{align}
 Y_{d} = \sum_{k = 2}^N {Y}_k(t) q_k({X}),\;\;    q_k = \begin{cases} 
    \cos{k\phi} - 1, & k\; \mbox{even} \\
\cos{k\phi} - \cos{\phi}, & k\; \mbox{odd} \\
\end{cases}\; ;\; X = \frac{c}{2}(1-\cos{\phi}), 
\label{modes}
\end{align}
where the $q_k$ are polynomials of degree $k$ (sums of Chebyshev polynomials) that are zero at the endpoints. To write the overall deflection (\ref{ylin}), needed to compute the aerodynamic forces, we add the linear term to (\ref{modes}):
\begin{align}
y = \Theta X + Y_{d} = \sum_{k = 1}^N {Y}_k(t) q_k({X})\; , \; Y_1(t) \equiv \Theta(t) \; ,  \; q_1(X) \equiv X.
\label{yModes}
\end{align}

We use Hamilton's principle \cite{dowell1989modern}, 
\begin{align}
 \int_{t_1}^{t_2} \delta \mathcal{T} - \delta \mathcal{U} +\delta W_e \,dt = 0, \label{Hamilton}
\end{align}
to write the system of ODEs for $Y_k(t)$ with $k \geq 2$, where the variations are taken with respect to $Y_k(t)$, the generalized coordinates. Here $\mathcal{T}$ is the membrane kinetic energy,
$\mathcal{U}$ is the elastic potential energy, and
$W_e$ is the work done by external forces (fluid pressure). Since $R_1 = 0$, we have
\begin{align}
    \mathcal{T} = \frac{R_1}{2}\int_0^c \partial_t y^2 dx = 0.
\end{align}
The elastic energy is
\begin{align}
    \mathcal{U} = \frac{R_3}{2}\int_{-1}^1 (\partial_\alpha s -1)^2 d\alpha = \frac{R_3}{2}2\left(\frac{\mbox{Length}}{2}-1\right)^2
\end{align}
since $\partial_\alpha s$ is constant in $\alpha$, as noted above. Thus
\begin{align}
   \delta \mathcal{U} =  R_3\left(\frac{\mbox{Length}}{2}-1\right)\delta\mbox{Length}
\end{align}
where \begin{align}\mbox{Length} =\int_0^c\sqrt{1+\partial_X Y_{d}^2} dX \quad ; \quad \delta\mbox{Length} =  \sum_{k = 2}^N \delta Y_k(t)\int_0^c \frac{-\partial_{XX}Y_{d}}{(1+\partial_X Y_{d}^2)^{3/2}} q_k(X) \,dX,
\end{align}
and integration by parts was used to simplify the last integral. In the simple case of $N = 2$, i.e.~just a single term in $Y_{d}$ giving a quadratic shape, 
\begin{align}
    \delta \mathcal{U} = R_3\left[\frac{32(c-2)}{3c}Y_2(t) + \frac{2048(9-2c)}{45c^3}Y_2(t)^3 + O(Y_2(t)^5) \right]\delta Y_2, \label{Smally2}
\end{align}
so with pre-tension ($c > 2$) the linear term in $\delta \mathcal{U}/\delta Y_2$ is a positive constant times $Y_2$, i.e.~it is stabilizing, and has the opposite sign with pre-compression ($c < 2$), where it is de-stabilizing. However, the cubic term is stabilizing for all cases with pre-compression. The aerodynamic forces are destabilizing at linear order, so we have a monostable system when the elastic pre-tension is large enough to overcome the aerodynamic forces ($T_0 \gtrapprox$ 1.73) and a bistable system otherwise ($T_0 \lessapprox$ 1.73), as in figure \ref{fig:HysteresisFig}.

For $W_e$, we have
\begin{align}
\delta W_e \approx \int_0^c -[p] \delta y dx  \approx \sum_{k = 2}^N \delta Y_k(t) \int_0^c -[p]q_k(X) dX, 
\end{align}
where we have used (\ref{ylin}) to approximate $y(x,t)$ as a function of $X$, i.e.~a sum of the prescribed mode $\Theta(t) X$ and the free modes $Y_k(t) q_k(X)$. We will derive $[p]$
up to linear order in $y$ by first obtaining $\gamma$, the vortex sheet strength, up to linear order in $y$ and then obtaining $[p]$ up to linear order in $\gamma$. We will derive $[p]$ using $x$ first and then switch to $X$ when we couple it to the elastic forces, since $x$ and $X$ are interchangeable at linear order by (\ref{xlin}).

The small-amplitude form of the kinematic condition (\ref{eq:kinematic}) is
\begin{align}
\partial_t y +\partial_x y = \frac{1}{2\pi}\Xint-_{0}^{c} \frac{\gamma(x',t)dx'}{x-x'} + v_{wake}(x,t) \quad ; \quad v_{wake}(x,t) \equiv \frac{1}{2\pi} \int_{c}^{c+t} \frac{\gamma(x',t)dx'}{x-x'}. \label{kinematic}
\end{align}
The $v_{wake}(x,t)$ term couples $\gamma$ (and $[p]$) to the entire history of the body motion, because the circulation (integrated vortex sheet strength) at points on the wake vortex sheet is conserved from earlier times. In the linearized model, this can be written simply as $\gamma(x,t) = \gamma(c, t-x+c)$ for $c < x < c + t$, because
$\gamma(x,t)$ in the wake integral of (\ref{kinematic}) is simply advected at the unit background flow speed from the trailing edge into the wake \cite{dowell1989modern,katz2001low,eldredge2019mathematical}. 

We can decompose $\gamma$, and therefore $[p]$, into terms that depend on the current motion and the past history of the motion, by using Theodorsen's decomposition into the non-circulatory and circulatory parts \cite{Theodorsen1935,bisplinghoff2002pa}. First, it is convenient to introduce the density function $\sigma \equiv \gamma\sin{\phi}$ and then solve (\ref{kinematic}) for $\gamma$ on the body by using $\sigma$ and the Chebyshev coordinate $\phi$ in (\ref{modes}):
\begin{align}
    \partial_t y(\phi, t) +\partial_x y(\phi, t) = \frac{1}{2\pi}\Xint-_{0}^{\pi} \frac{\sigma(\phi',t)d\phi'}{\cos(\phi')-\cos(\phi)} + v_{wake}(x(\phi),t), \label{kinphi}
\end{align}
together with the Kutta condition and Kelvin's circulation theorem, respectively:
\begin{align}
    \sigma(c,t) = 0 \; ; \; \int_0^c \gamma\, dx + \int_c^{c+t} \gamma\, dx = 0.\label{LinKuttaKelvin}
\end{align}

We will solve for the circulatory and noncirculatory parts of $\sigma$ with corresponding decompositions for $\gamma$ and $[p]$ by linearity:  
\begin{align}
   \sigma = \sigma_{nc} +\sigma_c  \; ; \; \gamma = \gamma_{nc} +\gamma_c \; ; \;  [p] = [p]_{nc} + [p]_c. 
\end{align}
The non-circulatory part $\sigma_{nc}$ solves (\ref{kinphi}) with no wake and the side condition of zero total circulation on the body:
\begin{align}
    \partial_t y(\phi, t) +\partial_x y(\phi, t) = \frac{1}{2\pi}\Xint-_{0}^{\pi} \frac{\sigma_{nc}(\phi',t)d\phi'}{\cos(\phi')-\cos(\phi)} \; ; \; \int_0^c \gamma_{nc} dx = \frac{c}{2}\int_0^{\pi} \sigma_{nc} d\phi = 0. \label{kinNC}
\end{align}
The circulatory part $\sigma_c$ solves (\ref{kinphi}) with the wake but with the left-hand side zero, and with a trailing-edge $\sigma_c$ that cancels $\sigma_{nc}$:
\begin{align}
    0 = \frac{1}{2\pi}\Xint-_{0}^{\pi} \frac{\sigma_{c}(\phi',t)\,d\phi'}{\cos(\phi')-\cos(\phi)} + v_{wake}(x(\phi),t)\; ; \; \sigma_c(c,t) = -\sigma_{nc}(c,t) \; ; \; \int_0^c \gamma_c \,dx = \frac{c}{2}\int_0^{\pi} \sigma_c \,d\phi = -\int_c^{c+t} \gamma \,dx. \label{kinC}
\end{align}
Thus (\ref{LinKuttaKelvin}) is satisfied. The non-circulatory part of the solution depends only on the current body shape and motion, while the circulatory part depends on the whole history of the body shape and motion \cite{bisplinghoff2002pa,eldredge2019mathematical,dimitriadis2023unsteady}.

We obtain $[p]$ from $\gamma$ by linearizing the pressure jump equation (\ref{eq:pressure}) for small deflections: $\partial_\alpha s \approx 1$, $\partial_\alpha \approx \partial_x$, $\mu \approx 1$, and $\tau \approx 0$:
\begin{align}
\partial_x[p] = \partial_t \gamma + \partial_x \gamma. \label{dalphapjump}
\end{align}
In the fully-nonlinear model we obtained $[p]$ by integrating (\ref{eq:pressure})
using the Kutta condition at the trailing edge, (\ref{eq:pJumpTE}). The circulatory part, $[p]_c$ is singular at both edges in general, so we use an alternative approach \cite{katz2001low,bisplinghoff2002pa,eldredge2019mathematical}: we use the unsteady Bernoulli equation to write $[p]$ in terms of the velocity potential $\varphi$, whose jump across the body $[\varphi]$ obeys $-\gamma = \partial_x[\varphi]$:
\begin{align}
[p](x,t) = -\partial_t[\varphi]-\partial_x[\varphi] = \int_0^x \partial_t \gamma(x',t) dx' + \gamma(x,t), \label{p1}
\end{align}
in the linearized approximation. To write the integral in (\ref{p1}) we used $[\varphi](0,t) = 0$: $\varphi$ is single-valued and continuous in the region of the fluid near the leading edge, and more generally, in the entire fluid domain excluding the vortex sheet, where it has a branch cut \cite{eldredge2019mathematical}.
With $[p]$, the equations for the membrane dynamics are
obtained by setting to zero the coefficients of each $\delta Y_k$ in (\ref{Hamilton}):
\begin{align}R_3\left(\frac{1}{2}\int_0^c\sqrt{1+\partial_X Y_{d}^2} dX - 1 \right)\int_0^c \frac{\partial_{XX}Y_{d}}{(1+\partial_X Y_{d}^2)^{3/2}} q_k(X) \,dX - \int_0^c [p]q_k(X) dX = 0\; , \quad k = 2, \ldots, N. \label{ykEqns}
\end{align}

We write
\begin{align}
\mathbf{p} &\equiv [p_1, \ldots, p_N]^T \; ; \; \mathbf{Y} \equiv [Y_1, \ldots, Y_N]^T \; ; \; p_k \equiv \int_0^c [p]q_k(X) dX = p_{nc,k} + p_{c,k}, \\
p_{nc,k} &= \int_0^c [p]_{nc} q_k(X) dX = \frac{c}{2}\int_0^\pi \left(\frac{c}{2}\sin(\phi)\int_0^\phi \partial_t \sigma_{nc} d\phi' + \sigma_{nc}(\phi)\right) q_k(\phi)d\phi, \label{Pnck}\\
p_{c,k} &= \int_0^c [p]_{c} q_k(X) dX = \frac{c}{2}\int_0^\pi \left(\frac{c}{2}\sin(\phi)\int_0^\phi \partial_t \sigma_{c} d\phi' + \sigma_{c}(\phi)\right) q_k(\phi)d\phi. \label{Pck}
\end{align}

Since $y$ in (\ref{modes})--(\ref{yModes}) is a sum of cosines, $\sigma_{nc}$ can be written as a cosine series using identities for the finite Hilbert transform in (\ref{kinNC}) \cite{katz2001low,eldredge2019mathematical}. Trigonometric identities can then be used to evaluate $p_{nc,k}$ in (\ref{Pnck}), and the result is a linear combination of $\mathbf{Y}(t)$ and its first and second derivatives with coefficients that are products of $\pi$, powers of $c$, and rational numbers:
\begin{align}
\mathbf{p}_{nc}(t)
&= \mathbf{M}_{nc2}\ddot{\mathbf{Y}}(t)+\mathbf{M}_{nc1}\dot{\mathbf{Y}}(t)+\mathbf{M}_{nc0}{\mathbf{Y}}(t)\quad ; \quad
\mathbf{M}_{nc2} \equiv
\frac{\pi c^2}{4}\mathbf{C} 
\left[\begin{array}{cccc}
    9/8 & -3/2 & 1/4 & \cdots \\
      -3/2 & 7/3 & 0 & \cdots\\
     1/4 & 0 & 9/16 & \cdots\\
      \vdots & \vdots & \vdots & \ddots
\end{array}\right]
\mathbf{C}; \\
\mathbf{M}_{nc1} &\equiv 
\frac{\pi c}{2}\mathbf{C} 
\left[\begin{array}{cccc}
    0 & 2 & 1 & \cdots \\
      -2 & 0 & -3 & \cdots\\
     -1 & 3 & 0 & \cdots\\
      \vdots & \vdots & \vdots & \ddots
\end{array}\right]
\mathbf{C} \; ; \;
\mathbf{M}_{nc0} \equiv
\pi\mathbf{C} 
\left[\begin{array}{cccc}
    -1 & 0 & 1 & \cdots \\
      0 & -2 & 0 & \cdots\\
     -1 & 0 & -4 & \cdots\\
      \vdots & \vdots & \vdots & \ddots
\end{array}\right]
\mathbf{C}
\; ; \; \mathbf{C} \equiv \mathrm{diag}(c/2,1,1, \ldots).
\end{align}

Note that the vector $\mathbf{Y}$ contains both the control function $\Theta(t) \equiv Y_1$ and the modal coordinates $Y_2, \ldots Y_N$ of the state function $Y_d$. By combining them in a single vector, the formulas are much less lengthy, but the control function is less apparent. We will write out the equation with the control function explicitly for the case $N = 2$ below, in equation (\ref{Smally2Eqn}).

We found the noncirculatory part of $[p]$ by superposition, using the fact that $[p]_{nc}$ depends linearly on $y$. Thus we computed the contribution of each $y$ mode to $\partial_t y$ and $\partial_x y$, and then to $\sigma_{nc}$, and finally to $p_{nc,k}$ and thus $\mathbf{p}_{nc}(t)$. At each step, the time dependence only appeared in the coefficients of the superposition, i.e.~the entries of $\mathbf{Y}$, 
$\dot{\mathbf{Y}}$, and $\ddot{\mathbf{Y}}$. 

We also use superposition to find the circulatory part of $[p]$, i.e.~$[p]_c$. Whereas the noncirculatory part at time $t$ only depended on the instantaneous motion at that time, i.e.~$\mathbf{Y}(t)$, 
$\dot{\mathbf{Y}}(t)$, and $\ddot{\mathbf{Y}}(t)$, the circulatory part depends on the whole history of the motion through the vortex sheet strength in the wake. At any instant, $\gamma$ in the wake is given by
the past history of $\gamma$ values at the trailing edge, and $\gamma$ in the wake determines $v_{wake}$ in (\ref{kinematic}) and (\ref{kinC}). 

In appendix \ref{app:pC} we describe our computation of $[p]_c$ using the indicial response method in aeroelasticity \cite{dowell1989modern,eldredge2019mathematical}. We obtain the vector of modes of $[p]_c$ as
\begin{align}
\mathbf{p}_c=  ~\mathbf{M}_{cts}\dot{\mathbf{Y}}(t)+\mathbf{M}_{ctu}\int_0^t\ddot{\mathbf{Y}}(t_0)(2-2\Phi(t-t_0))dt_0+\mathbf{M}_{cxs}{\mathbf{Y}}(t)+\mathbf{M}_{cxu}\int_0^t\dot{\mathbf{Y}}(t_0)(2-2\Phi(t-t_0))dt_0,\label{Mctx0}
\end{align}
where

\begin{align}
\mathbf{M}_{cts} &\equiv 
 \frac{\pi c}{2}\mathbf{C} 
\left[\begin{array}{cccccc}
    3 & -2 & 1 & -2 & 1 & \cdots \\
      -3 & 2 & -1 & 2 & -1 & \cdots\\
     0 & 0 & 0 & 0 & 0 & \cdots\\
     -3 & 2 & -1 & 2 & -1 & \cdots\\
     0 & 0 & 0 & 0 & 0 & \cdots\\
      \vdots & \vdots & \vdots & \vdots &\vdots & \ddots
\end{array}\right]
\mathbf{C} \; ; \; 
\mathbf{M}_{ctu} \equiv \frac{\pi c}{2}\mathbf{C} 
\left[\begin{array}{cccccc}
    -3/4 & 1/2 & -1/4 & 1/2 & -1/4 & \cdots \\
      3/2 & -1 & 1/2 & -1 & 1/2 & \cdots\\
     3/4 & -1/2 & 1/4 & -1/2 & 1/4 & \cdots \\
      3/2 & -1 & 1/2 & -1 & 1/2 & \cdots\\
     3/4 & -1/2 & 1/4 & -1/2 & 1/4 & \cdots \\
      \vdots & \vdots & \vdots & \vdots &\vdots & \ddots
\end{array}\right]
\mathbf{C}; \\
\mathbf{M}_{cxs}&\equiv\pi\mathbf{C} 
\left[\begin{array}{cccccc}
    2 & 4 & -4 & 8 & -8 & \cdots \\
      -2 & -4 & 4 & -8 & 8 & \cdots\\
     0 & 0 & 0 & 0 & 0 & \cdots\\
      -2 & -4 & 4 & -8 & 8 & \cdots\\
     0 & 0 & 0 & 0 & 0 & \cdots\\
      \vdots & \vdots & \vdots & \vdots &\vdots & \ddots
\end{array}\right]
\mathbf{C} \; ; \;
\mathbf{M}_{cxu}\equiv\pi\mathbf{C} 
\left[\begin{array}{cccccc}
    -1/2 & -1 & 1 & -2 & 2 & \cdots \\
      1 & 2 & -2 & 4 & -4 & \cdots\\
     1/2 & 1 & -1 & 2 & -2 & \cdots \\
       1 & 2 & -2 & 4 & -4 & \cdots\\
     1/2 & 1 & -1 & 2 & -2 & \cdots \\
      \vdots & \vdots & \vdots & \vdots &\vdots & \ddots
\end{array}\right]
\mathbf{C}
\; ; \; \mathbf{C} \equiv \mathrm{diag}(c/2,1,1, \ldots).
\end{align}

In the simplest case, there is just a single (quadratic) mode of deformation, i.e.~$N = 2$, so (\ref{ykEqns}) reduces to a single equation for $Y_2(t)$, which we write in the small-$Y_2$ limit using (\ref{Smally2}):
\begin{align}
\text{(elastic)} \qquad &R_3\left[\frac{32(c-2)}{3c}Y_2(t) + \frac{2048(9-2c)}{45c^3}Y_2(t)^3\right] \nonumber\\ (-\mathbf{p}_{nc})\qquad &+ \frac{\pi c^3}{8}\frac{-3}{2}\ddot{\Theta}(t)+\frac{\pi c^2}{4}\frac{7}{3}\ddot{Y}_2(t)-2\frac{\pi c^2}{4}\dot{\Theta}(t)-2\pi Y_2(t)\nonumber\\
(-\mathbf{p}_{cs}) \qquad &-3\frac{\pi c^2}{4}\dot{\Theta}(t)+2\frac{\pi c}{2}\dot{Y}_2(t)-2\frac{\pi c}{2}{\Theta}(t)-4\pi{Y_2}(t)  \nonumber \\
(-\mathbf{p}_{cu}) \qquad &+\int_0^t\left[\frac{3}{2}\frac{\pi c^2}{4}\ddot{\Theta}(t_0)-1\frac{\pi c}{2}\ddot{Y}_2(t_0)+1\frac{\pi c}{2}\dot{\Theta}(t_0)+2\pi\dot{Y}_2(t_0)\right](2-2\Phi(t-t_0))dt_0 = 0.
    \label{Smally2Eqn}
\end{align}

On each line we have collected the terms for a single type of force, labeled at left, one from elasticity and three from pressure.
Here we have decomposed the circulatory pressure $\mathbf{p}_c$ into a ``steady-response" part $\mathbf{p}_{cs}$ and an unsteady, transient-response part $\mathbf{p}_{cu}$, that is a convolution with the decay function $2 - 2\Phi(t)$. 

\section{Numerical method for unsteady solutions}

To compute unsteady membrane motions for a given $\Theta(t)$, we start from a steady equilibrium at a given angle of attack. These states are like those described in figure \ref{fig:HysteresisFig}, but with the small-amplitude aerodynamic model of the previous section. Where there is bistability, we use the more stable of the two equilibria, those with a single sign of curvature. We write the nonlinear system of $N-1$ second-order equations (\ref{ykEqns}) as a system of $2(N-1)$ first-order equations and solve it with a second-order Runge-Kutta method (Heun's method), stepping forward in time from $t = 0$ to 8. In appendix \ref{sec:TimeStepping} we give the details of the time-stepping method, including a two-term recursion that is used to speed up the calculation of the wake integral terms. This makes the method's cost $O(N_t)$ instead of $O(N_t^2)$, where $N_t$ is the number of time steps. Thus, for the smallest $N = 8$, a single simulation can be done in 0.6 seconds on its own, or 0.09 seconds as part of a larger batch of 289 done in parallel. For $N = 32$, a larger system with more time steps, the corresponding values were 90 and 15 seconds. For comparison, with $N = 8$, a fully nonlinear solver that uses Broyden's method and the time-stepping approach of \cite{alben2009simulating,mavroyiakoumou2020large} requires at least several minutes, so two to three orders of magnitude more time than this small-amplitude approach. An implicit method applied to our small-amplitude system of equations can remove the time-step constraint for stability, but there are additional issues for the iterative solver (e.g.~forming the exact or approximate Jacobian, performing multiple iterations per time step, and greater complexity of performing batches of runs) that can make it more expensive.

In the next two sections, we will give results for two cases. The AI tool Claude Code was used to run the forward simulation at different parameter values, organize results, and help generate figures. Section \ref{sec:Pchip} computes cases on a grid in a three-parameter space that describes $\Theta(t)$ using a cubic spline. Section \ref{sec:ChebOpt} instead uses the BFGS algorithm to optimize $\Theta(t)$ in larger parameter spaces defined by Chebyshev series. Different choices of $N$ and $\Delta t$ are used in each case. For the optimization, $N$ is somewhat smaller because for a certain level of accuracy, the optimal motions require a smaller $N$ than many members of the more general class of motions. 

In each section, $N$ and $\Delta t$ are chosen separately for each of the 30 ($R_3, c, A$) combinations we will study, i.e.~three $A$ (2.5$^\circ$, 5$^\circ$, and 7.5$^\circ$) for each of the two $R_3$ and five $c$ in figure \ref{fig:HysteresisFig}.
Some parameter choices require a larger $N$ for a given accuracy level. Larger $N$ requires smaller $\Delta t$ due to the explicit treatment of the elastic stretching term.

Appendices \ref{sec:pchipNdt} and  \ref{sec:ChebNdt} explain how $N$ and $\Delta t$ are chosen for the cubic-spline and Chebyshev-series cases in sections \ref{sec:Pchip} and \ref{sec:ChebOpt} respectively.

\section{Membrane dynamics in a three-parameter control space \label{sec:Pchip}}

We first present the membrane dynamics when the angle-of-attack control function $\Theta(t)$ lives in a three-parameter space. The function is described as a piecewise cubic polynomial (a piecewise monotone cubic Hermite spline \cite{fritsch1980monotone}).  $\Theta(0) = -A$ and $\dot{\Theta}(0) = 0$, corresponding to the membrane starting from rest in the initial equilibrium state. At $t = t_{tack}$, which is one of the three parameters, $\Theta(t) = A$ and $\dot{\Theta}(t) = 0$, which correspond to the desired final mirror-image equilibrium state. For $t \geq t_{tack}$, $\Theta(t) \equiv A$, so $t_{tack}$ gives the duration of the transition in the control from the initial to the final state. The other two control parameters are the values of $\Theta(t)$ at 
$t_{tack}/3$ and $2t_{tack}/3$, the knots of the spline. By varying these parameters over wide ranges of values, we can represent a wide variety of tacking function profiles with only three parameters.

\begin{figure}[h]
    \centering
\includegraphics[width=1\linewidth]{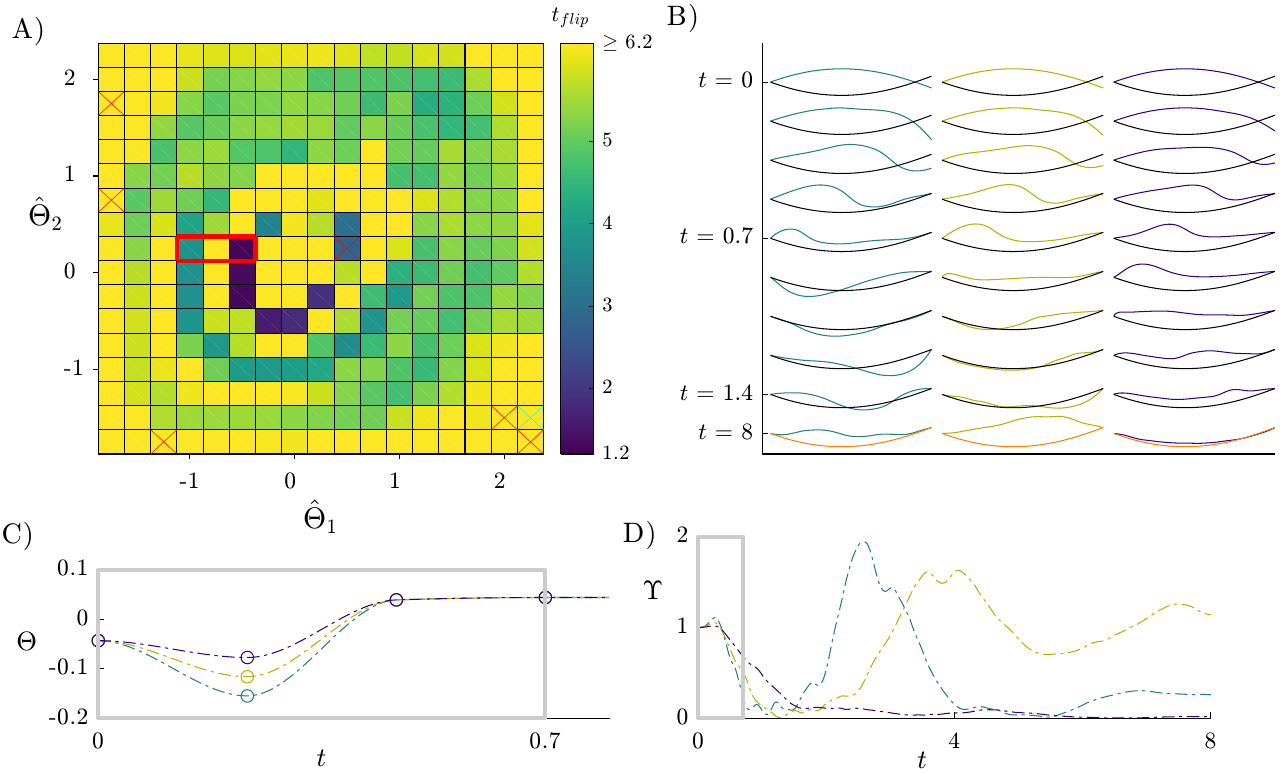}
    \caption{Values of flip time and examples of membrane motions for $R_3 = 100$, $A = 2.5^\circ$, and $c = 1.97$. One kinematic parameter, $t_{tack}$, is fixed at 0.7. The other two kinematic parameters ($\{\hat\Theta_1,\hat\Theta_2\}$, normalized values of $\Theta$ at the spline knots) are varied on a 17-by-17 grid in panel A and $t_{flip}$ is plotted. The red and cyan crosses denote cases that fell below an accuracy threshold described in the main text. Three cases are outlined in red. Panel B shows membrane snapshots for these cases, along with the target mirror-image state in black or orange. Panel C plots the tacking functions, and panel D plots the flip distances ($\Upsilon$).  
   }
\label{fig:HeunDataGuideFig}
\end{figure}

Three examples of tacking functions are shown in figure \ref{fig:HeunDataGuideFig}C---the blue, yellow, and teal dashed-dotted curves. Each curve has four circles, marking the knots of the splines, with zero slope at the first ($t = 0$) and last ($t = t_{tack}$ = 0.7 in this case). The $\Theta$ values at the two internal knots, at $t_{tack}/3$ and $2t_{tack}/3$, are chosen from a 17-by-17 grid of values according to the following formula: 
\begin{align}
    &\{\Theta(t_{tack}/3), \Theta(2t_{tack}/3)\} \equiv \{\Theta_1,\Theta_2\} = g(A)\{\hat\Theta_1,\hat\Theta_2\} \\
    &g(A) \equiv \max(A, A_{0,bistable,+}) \quad ; \quad
    \hat\Theta_1,\hat\Theta_2 \in \{-1.75, -1.5, \ldots, 2.25\}.
\end{align}
Here $g(A)$ is a reference scale for $\Theta$; it is the maximum of $A$, the final $\Theta$ value, and $A_{0,bistable,+}$, the upper limit of the bistable range of $A_0$ in figure \ref{fig:HysteresisFig}A and B. By allowing $\Theta_1$ and $\Theta_2$ to range up to 2.25 times $g(A)$, we include motions that are likely to escape from the metastable equilibrium (e.g.~state 3 in figure \ref{fig:HysteresisFig}). Including $A_{0,bistable,+}$ in the max function is necessary for $A$ that are well inside the bistable range of $A_0$. For example, in the extreme case of $A$ = 0, if we were to simply set $g(A) = A = 0$, then we would have $\Theta = 0$ at all four knots, and therefore everywhere, so the membrane would remain static and could not flip to the mirror-image shape. 
We range to a slightly smaller multiple of $g(A)$ in the negative direction, $-1.75$, because it is farther from the desired final state, but nonetheless gives a sufficiently wide range of motions. 

For the case with $R_3 = 100$, $A = 2.5^\circ$, and $c = 1.97$, figure \ref{fig:HeunDataGuideFig}A plots the objective function $t_{flip}$ (\ref{eq:flipTime}) in the space of $\hat\Theta_1$ and $\hat\Theta_2$, when they range over the aforementioned 17-by-17 grid, with $t_{tack}$ fixed at 0.7. The best, i.e.~smallest, $t_{flip}$ values $\approx$ 1.2 and occur on a roughly circular arc of $\{\hat\Theta_1,\hat\Theta_2\}$ values that surrounds (0,0). The upper limit of the $t_{flip}$ colorbar is set to the median rather than maximum value, to provide finer resolution of the cases that are close to optimal. A few cells near the outer boundary have crosses because they did not meet an accuracy threshold. As listed in table \ref{PchipNVals} of appendix \ref{sec:pchipNdt}, $N = 28$ for these results. The red and cyan crosses are cases where the flip time changes by 2--5\%, and by more than 5\%, respectively, when $N$ is increased by 4 (to 32 in this case). The red box in panel A identifies the three cases whose tacking function is shown in panel C; the colors in panel C correspond approximately to those in panel A. These cases show that $t_{flip}$ can be sensitive to small changes in 
$\{\hat\Theta_1,\hat\Theta_2\}$, as can the membrane dynamics more generally. These are shown in snapshots in panel B, that move downward as $t$ increases in uniform increments from 0 to 1.4, labeled at the left. In each case, the target mirror-image state is shown in black as a spatial reference. One more snapshot is shown at the final time, $t = t_f = 8$, with the reference state in orange. All three shapes move close to the target state as $t$ increases to 1.4, but only the teal and blue shapes are close to it at $t = 8$, while the yellow shape is approaching the metastable equilibrium. Further information about these dynamics is shown in panel D, which plots the flip distance $\Upsilon$
(\ref{eq:flipDist}) versus time. The gray box shows the tack time interval, also shown with a gray box in panel C. In this interval and beyond it, $\Upsilon$ declines steadily and reaches small values for all three shapes. Then $\Upsilon$ increases sharply for the teal membrane before returning to small values at later times. $\Upsilon$ also increases for the yellow membrane, and remains large at later times. Only for the blue membrane does $\Upsilon$ remain small after the initial decrease. Interestingly, the initial decrease was slowest for the blue membrane. In all three curves in panel C, $\Theta$ decreases initially, moving away from the final value  before moving towards it. This stores elastic energy in the membrane near the trailing edge (as seen in the first few snapshots of panel B), which gives the membrane a certain amount of momentum and results in large oscillations. With a smaller initial reversal (the two yellow boxes to the right of the red outline in panel A), the membrane gets stuck in the metastable equilibrium because the tacking motion is too gradual. The $R_3$ and $c$ here correspond to the outermost curve (blue) in figure \ref{fig:HysteresisFig}A, for which $A_{0,bistable,+}$, the upper limit of the bistable range of $A_0$ in figure \ref{fig:HysteresisFig}A, is about four times the value of $A$ in this case (2.5$^\circ$). One would therefore expect that a significant amount of forcing is needed to escape the basin of attraction of the metastable state.

The blue curve of figure \ref{fig:HeunDataGuideFig}D shows that a certain amount of forcing brings the membrane to the equilibrium almost monotonically. With a slightly larger forcing, the yellow curve moves towards it, then escapes to the metastable equilibrium. With a still larger forcing, the teal curve moves towards the target equilibrium, then towards the metastable state, then back to the target equilibrium. In general, the distance from   
$\{\hat\Theta_1,\hat\Theta_2\}$ to the origin corresponds roughly to the magnitude of forcing. The quasi-circular bands of the $t_{flip}$ values show roughly the number of times the membrane oscillates between the target state and the metastable state, and which state it ends up in depends on whether this value is odd or even.

\begin{figure}[h]
    \centering
\includegraphics[width=0.9\linewidth]{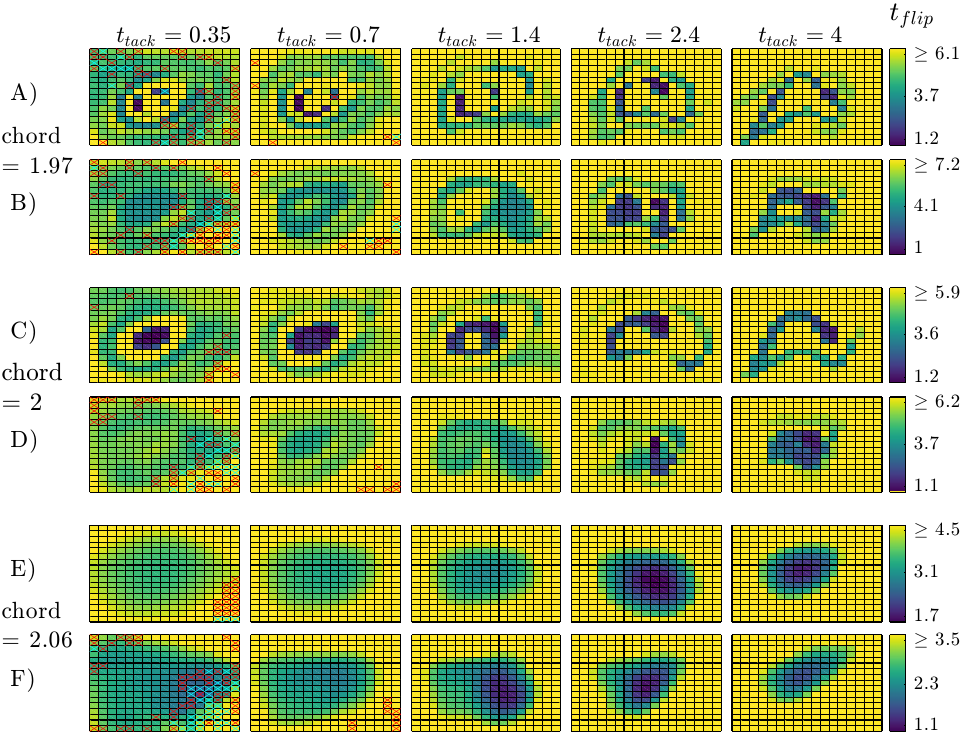}
    \caption{For $R_3 = 100$, values of flip time across selected subsets of the remaining parameters. The six rows are arranged in three pairs with chord values 1.97 (A-B), 2 (C-D), and 2.06 (E-F), respectively. Each pair of rows has two values of $A$: 2.5$^\circ$ (A,C,E) and 7.5$^\circ$ (B,D,F). One of the kinematic parameters, $t_{tack}$, is varied over five values, moving across the columns. The remaining two kinematic parameters $\{\hat\Theta_1,\hat\Theta_2\}$ are varied  within each subpanel, over the same ranges of values as in figure \ref{fig:HeunDataGuideFig}A. The red and cyan crosses denote cases in which the flip times change by 2--5\% and $> 5\%$, respectively, when $N$ is increased by 4.
   }
\label{fig:FlipTimeHeunData100}
\end{figure}

We now consider how the flip time plot of panel A varies as we vary the chord $c$ over three values $\{1.97, 2, 2.06\}$, $A$ over two values $\{2.5^\circ, 7.5^\circ\}$ and the tack time over five values $\{0.35, 0.7, 1.4, 2.4, 4\}$. We arrange the resulting thirty flip time plots in a grid of six rows and five columns in figure \ref{fig:FlipTimeHeunData100}, with the six combinations of $c$ and $A$ corresponding to the rows and the five $t_{tack}$ values corresponding to the columns. 

The case in figure \ref{fig:HeunDataGuideFig}A is in the top row of figure \ref{fig:FlipTimeHeunData100}, the second panel from the left. All the plots in this row have a similar pattern showing an inner dark blue ring at which the lowest flip times occur. When the tack time is reduced to 0.35, there are many cases with red and cyan crosses, because the membrane motion is very rapid and more difficult to resolve. Most of the crosses are near the outer boundary, where $\Theta(t)$ moves to the extreme values and the flip times are suboptimal. A few crosses lie on cases with small flip times, but the overall pattern is not significantly affected by omitting the cells with crosses. With $t_{tack}$ = 0.35 and 0.7, 
the outer regions have a darker shade of green than with larger tack times. In most of these cases, the membrane undergoes large oscillations around both equilibria, and here the oscillations are smaller with the smaller tack times. For larger tack times (2.4 and 4), the dark blue ring is farther from the origin. The larger tack time decreases the acceleration at the trailing edge and hence the forcing it applies. Making 
$\{\hat\Theta_1,\hat\Theta_2\}$ somewhat larger in magnitude can compensate for this and give a small flip time. 

The second row of figure \ref{fig:FlipTimeHeunData100} corresponds to increasing $A$ from 2.5$^\circ$ to 7.5$^\circ$. Here the equilibrium is much closer to the boundary of the bistability region. Now small flip times (dark blue squares) only occur for large tack times. Since $A$ is much larger, the acceleration imposed by the tacking motion is much larger, and too large with small tack times, leading to large oscillations. Only with $t_{tack} \geq 2.4$ can the membrane move directly to the target state, avoiding these oscillations.

In the third and fourth rows of figure \ref{fig:FlipTimeHeunData100}, the chord is increased to 2, which decreases the bistable range and the curvatures of the equilibrium shapes, as shown by the gray lines in figure \ref{fig:HysteresisFig}A.
The coloring in the third and fourth rows is similar to the first and second, but the minimum flip times occur close to the origin, i.e.~with more gradual motions. In other words, less forcing is needed to move the membrane directly to the target state.

In the fifth and sixth rows of figure \ref{fig:FlipTimeHeunData100}, the chord is increased to 2.06, which eliminates the bistability, corresponding to the orange line in figure \ref{fig:HysteresisFig}A. Now all of the kinematics lead to the target shape, and the flip times are reduced, as indicated by the reduced range used for the color bar (whose upper limit is the median flip time). Although there is no trapping by a metastable state, the flip times are still a significant fraction of those in the top four rows, because large accelerations still lead to large oscillations and longer flip times. The smallest flip times occur for the larger tack times and near the center of a single contiguous blue region that is shifted slightly away from the origin. Thus, relatively gradual motions are preferred in this regime. Because the membrane is now under positive pre-tension, elastic waves commonly occur (with speeds proportional to the square root of the pre-tension \cite{mavroyiakoumou2020large, mavroyiakoumou2021dynamics}). Comparing the flip time color scales in the fifth and sixth rows, these oscillations are damped out faster in the sixth row, i.e. at larger tacking amplitude. The damping is provided by vortex shedding, the only physical source of damping in this problem.

\begin{figure}[h]
    \centering
    \includegraphics[width=0.9\linewidth]{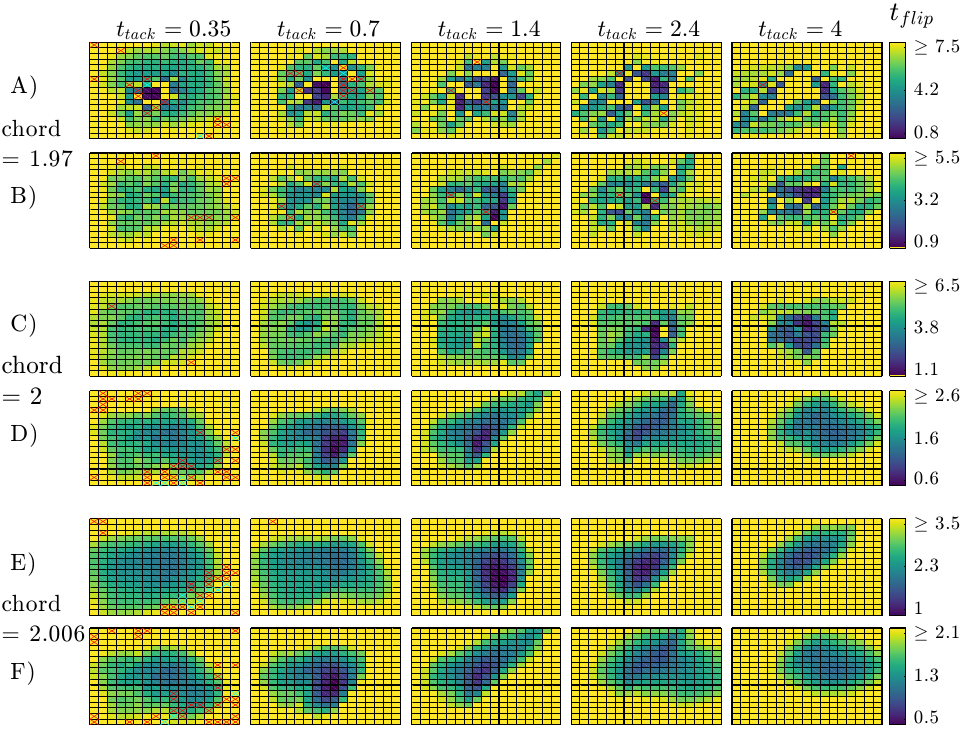}
    \caption{Plots of flip time at selected parameter values across parameter space. The parameter values are the same as in figure \ref{fig:FlipTimeHeunData100} but now $R_3 = 1000$. The red and cyan crosses denote cases in which the flip times change by 2--5\% and $> 5\%$, respectively, when $N$ is increased by 4.
   }
\label{fig:FlipTimeHeunData1000}
\end{figure}

The speed of the elastic waves is increased by increasing either $c$ or $R_3$. Figure \ref{fig:FlipTimeHeunData1000} presents the flip time data for $R_3 = 1000$, with the remaining parameters the same as in figure 
\ref{fig:FlipTimeHeunData100}. There are fewer crosses than at $R_3 = 100$, so fewer cases missed the accuracy threshold. They occur mainly in the first column and first two rows, i.e.~with tack time 0.35 as before, and also in the strongly bistable case ($c = 1.97$), in which certain motions are now more sensitive to $N$ at this larger $R_3$. The first two rows of figure \ref{fig:FlipTimeHeunData1000} have a pattern like that of the first two rows of figure \ref{fig:FlipTimeHeunData100}, but the pattern is more fragmented now, indicating an increased sensitivity to parameters at larger $R_3$. Since the tension is proportional to $R_3$, small changes in membrane shape lead to larger forces. In the first row ($A = 2.5^\circ$) at $t_{tack}$ = 0.35 and 0.7, the dark blue squares (i.e.~the smallest flip times) are clustered at the origin, while for larger $t_{tack}$ there are again ring-like patterns, but with sharper changes in $t_{flip}$. In the second row ($A = 7.5^\circ$), the ring-like pattern is mostly absent. Flip times near the minimum occur at all $t_{tack}$ values in row A and the three largest $t_{tack}$ values in row B, similarly to the previous figure, however. Increasing $R_3$ decreases the ranges of bistability, as seen by comparing figure \ref{fig:HysteresisFig}B with \ref{fig:HysteresisFig}A, particularly for $c = 2$ (the gray lines). Therefore, the third row and especially the fourth row of figure \ref{fig:FlipTimeHeunData1000} now resemble the monostable cases of the fifth and sixth rows, $c = 2.006$. The optimal flip times in the fourth through sixth rows are greatly reduced from the previous figure. As seen by comparing the shapes in figure \ref{fig:HysteresisFig}D with those in \ref{fig:HysteresisFig}C, the membrane is flatter now and its oscillations have a smaller amplitude and higher frequency. Vortex shedding may damp the oscillations more effectively in this case. 

\begin{figure}[h]
    \centering
\includegraphics[width=1\linewidth]{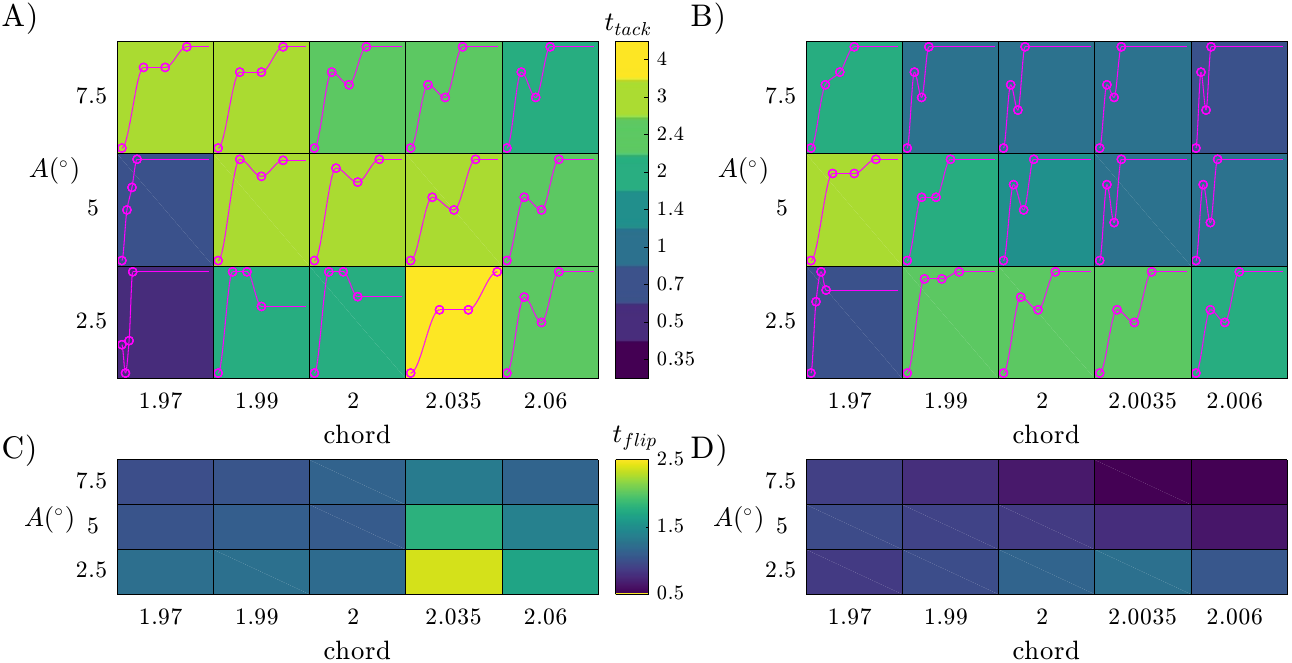}
    \caption{The optimal tacking kinematics  in the three-parameter kinematic space, across all thirty combinations of $R_3$, $A$, and chord. Panels A and B show the tacking kinematics (graphs of $\Theta(t)$ up to $t = 4$, magenta curves) and tack times (colored backgrounds) and C and D show the flip times, at $R_3$ = 100 (A, C) and 1000 (B, D).
   }
\label{fig:TopParamsPlot}
\end{figure}

Next, in figure \ref{fig:TopParamsPlot}, we show the spline tacking functions (in magenta) that give the minimum flip times, across more refined ranges of parameters: three $A$ instead of two, and all five chord values of figure \ref{fig:HysteresisFig} instead of three. We also consider nine different tack times from 0.35 to 4 (shown in the color bar of panel A), so the optimum is taken over a set of $9\times17\times17$ possibilities. At all 30 $(R_3,c,A)$ values, the flip times of these optima change by less than 0.5\% when $N$ is increased by 4 and $\Delta t$ is halved.  In panel A, we find large variability at smaller $A$ and chord. In the bottom left corner ($A$ = 2.5$^\circ$, chord = 1.97), the magenta line has an initial dip: the optimal tacking function initially decreases, moving away from the final $\Theta$ value of $A$ before moving towards it, and the tack time is very short. Moving to chord = 1.99, the optimal profile is very different: the tack time is much longer and now the magenta curve instead overshoots the final value significantly. In fact, as shown in row A of figure \ref{fig:FlipTimeHeunData100}, close-to-optimal flip times can occur at all tack times and in various directions from the origin, corresponding both to initial motions away from the final shape and to overshoot. A similar optimum occurs at ($A = 2.5^\circ$, chord = 2), and then a very long tack time optimum occurs at ($A = 2.5^\circ$, chord = 2.035). In panel C we see that the corresponding optimal flip time is unusually large compared to the other cases, ($t_{flip} \approx 2.5$). Here, the chord of 2.035 gives a pre-tension that is very close to the static stability boundary. In other words, the stabilizing tension balances the destabilizing fluid pressure, so the membrane is ``ambivalent" about whether to remain flat or to buckle into a curved shape. Therefore, the restoring forces at the equilibrium are weak, which apparently causes a slow relaxation to the target shape for any of these kinematics. 

At $A = 5^\circ$ and $7.5^\circ$, the optimal kinematics are more consistent. Except for ($A = 5^\circ$, chord = 1.97), the top two rows all have long tack times and $\Theta(t)$ that are flat or slightly decreasing between the two interior knots before increasing to the final knot. The purpose of this slight nonmonotonicity may be to provide the membrane with an extra impulse to deliver it to the target state rapidly.
At these larger $A$, the $\Theta(t)$ graphs change gradually moving from one colored box to the next. The corresponding flip times, in panel C, are generally close to 1 on the left side of the panel, and larger, 1.3--2.5, on the right side. Thus, at this $R_3$, the bistable membranes have lower optimal flip times.

The shapes of the optimal spline kinematics for $R_3 = 1000$, shown in panel B, are generally similar to the larger-$A$ kinematics at $R_3 = 100$ that we have just discussed. The slight decrease in $\Theta(t)$ between the two interior knots is remarkably consistent. However, the tack times are uniformly smaller, except for $A = 2.5^\circ$ and chord $\leq$ 2. The corresponding optimal flip times, shown in panel D, are uniformly lower than those in panel C, with the largest flip time again at the almost neutrally stable membrane (chord = 2.0035) with $A = 2.5^\circ$.

\begin{figure}[h]
    \centering
\includegraphics[width=0.9\linewidth]{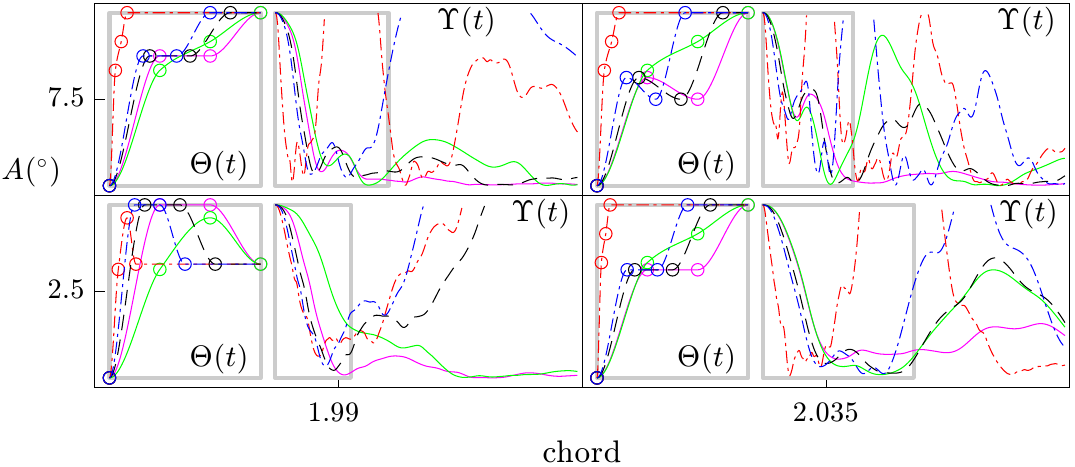}
    \caption{Comparisons of optimal $\Theta(t)$ and the resulting flip distance (magenta) with four alternative $\Theta(t)$. Here $R_3 = 100$ and a 2-by-2 grid of chord and $A$ values is used, a subset of the larger 5-by-3 grid in the previous figure.
   }
\label{fig:CompareFlipDistPlotR3100}
\end{figure}

In order to gain further insights into these optimal tacking kinematics, we now compare them with four alternatives, and in each case we show the resulting flip distance as a function of time. In figure \ref{fig:CompareFlipDistPlotR3100}, we show a 2-by-2 grid of chord and $A$ values that is a subset of the 5-by-3 grid in figure \ref{fig:TopParamsPlot}A. In each panel of the 2-by-2 grid, the gray box at the left shows the magenta line from the corresponding panels in figure \ref{fig:TopParamsPlot}A, i.e.~the optimal $\Theta(t)$, but only over $0 \leq t \leq t_{tack}$ now, for greater resolution. To the right, the flip distance $\Upsilon(t)$ is plotted from $t = 0$ to 8.  The horizontal extent of the gray box on the right marks $0 \leq t \leq t_{tack}$, while the vertical extent marks $0 \leq \Upsilon \leq 1$.  Returning to the left side, four other $\Theta(t)$ lines are shown along with the magenta one. The green line has the same tack time, but sets $\Theta(t)$ at the two interior knots to $g(A)/3$ and $2g(A)/3$. The resulting $\Theta(t)$ is generally smoother and more monotone than the magenta one. The red line is the same as the green one, but with the minimum tack time of 0.35. The black and blue lines are the same as the magenta one but with tack times that are one and two entries lower, respectively, than the magenta one in the nine-element array of choices (listed in the color bar of figure \ref{fig:TopParamsPlot}A). The motivation is to check the effects of both smoother kinematics and shorter tack times, and how the resulting membrane dynamics take longer to reach the target state. On the right side of each panel, the green, red, black, and blue lines show the flip distances $\Upsilon(t)$ for the corresponding $\Theta(t)$ lines on the left.

In all four panels, the areas under the magenta $\Upsilon(t)$ curves (on the right side of each panel) are visibly smaller than the others by a significant margin. The black or green curves are the closest to the magenta curves, in terms of both $\Theta(t)$ and $\Upsilon(t)$. In the top row, near the end of the tacking period (i.e.~at the right boundaries of the gray boxes on the right sides), the black and green $\Upsilon(t)$ curves rise upward while the magenta curve is essentially flat. In the bottom row, only the green curve approximates the magenta curve on the left side, while the black and green curves are very close to each other on the right side. This bottom right case is the one for which the optimal flip time was largest in figure \ref{fig:TopParamsPlot}C, and where the flat state is approximately neutrally stable. Here the magenta curve rises at late times, perhaps because the target shape is a weak attractor. In all the cases, the blue and red $\Theta(t)$ curves have the shortest tack times and the corresponding $\Upsilon(t)$ curves exhibit large oscillations away from zero flip distance. 

\begin{figure}[h]
    \centering
\includegraphics[width=0.9\linewidth]{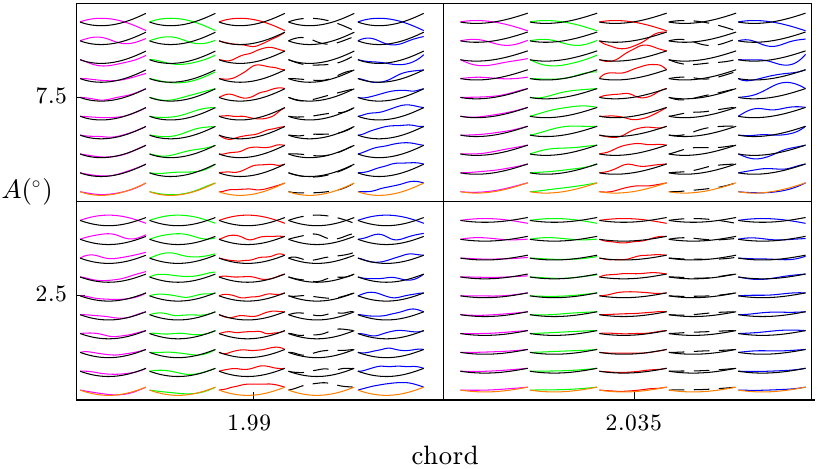}
    \caption{Sequences of membrane snapshots corresponding to the $\Theta(t)$ shown in figure \ref{fig:CompareFlipDistPlotR3100}. The snapshots move downward as $t$ increases, with the first nine in uniform increments from $t$ = 0 to 2$t_{tack, opt}$, where $t_{tack, opt}$ is the tack time of the optimal (magenta) case, shown by the colored squares in figure \ref{fig:TopParamsPlot}A. For the first nine snapshots, the target mirror-image state is shown in black as a spatial reference. One more snapshot is shown at the final time, $t = t_f = 8$, with the reference state in orange.
   }
\label{fig:FullCompareMembraneSnapshotsPlotR3100}
\end{figure}

Sequences of membrane snapshots for these curves are shown in figure \ref{fig:FullCompareMembraneSnapshotsPlotR3100}. The snapshots move downward as $t$ increases, with the first nine in uniform increments from $t$ = 0 to 2$t_{tack, opt}$, where $t_{tack, opt}$ is the tack time of the magenta case. For the first nine snapshots, the target mirror-image state is shown in black as a spatial reference. The tenth (and last) snapshot is shown at the final time, $t = t_f = 8$, with the target state in orange. 

The target shape is more curved on the left side, where there is bistability, and flatter on the right, where there is monostability (but the flat state is almost neutrally stable).
All of the membranes have large deviations from the target shapes during the first 2--3 snapshots. Then the magenta membranes relax relatively quickly to the target shapes, while the green and black membranes exhibit more noticeable oscillations that decay more slowly. The red and blue membranes show large oscillations in the left panels, and large deviations from the target shape even at the final time (and in the lower left corner, so do the black membranes). On the right side, all the membranes tend to the target shapes, but often with long-lasting deviations. In the definition of the flip distance (\ref{eq:flipDist}), the denominator is the initial deviation from the target state (in $L^2$-norm squared). This is smallest in the lower right corner (chord = 2.035, $A$ = 2.5$^\circ$). Here the deviations at the final time, while small, are still noticeable, and larger relative to the initial deviation than on the left side, at least for the cases that converged to the target state (e.g.~the magenta ones). In addition to the neutral stability of the flat state, the smallness of the initial deviation is another reason why the flip time is large at chord = 2.035 and $A$ = 2.5$^\circ$ in figure \ref{fig:TopParamsPlot}C.  

\begin{figure}[h]
    \centering
\includegraphics[width=1\linewidth]{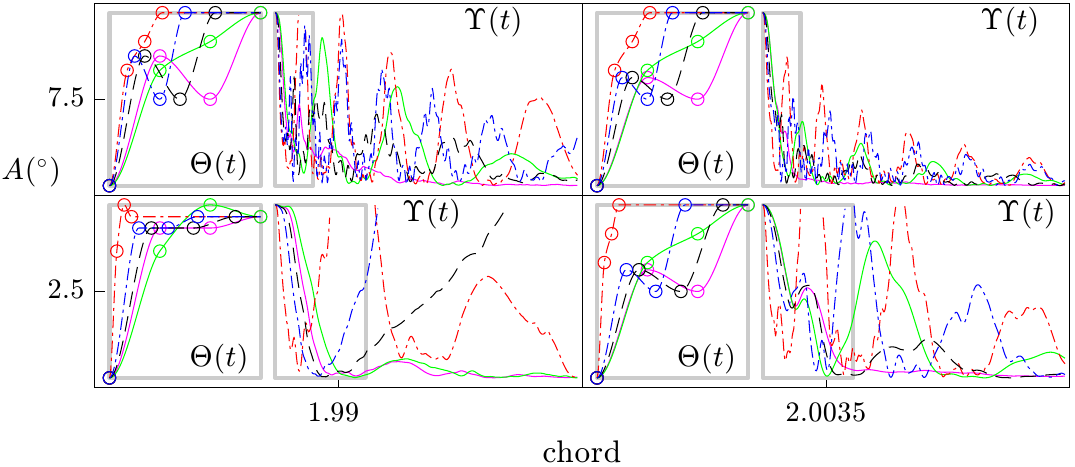}
    \caption{Comparisons of optimal $\Theta(t)$ and the resulting flip distance $\Upsilon(t)$ (magenta) with four alternative choices (green, red, black, and blue). The format is the same as that of
    figure \ref{fig:CompareFlipDistPlotR3100} but now $R_3 = 1000$. In each panel, $\Theta(t)$ and $\Upsilon(t)$ are plotted on the left and right, respectively.
   }
\label{fig:CompareFlipDistPlotR31000}
\end{figure}

Next, we consider the flip distance and membrane snapshots when $R_3$ is increased to 1000, for the optimal $\Theta(t)$ kinematics and the four types of nearby kinematics defined previously for $R_3 = 100$. We begin with the flip distance comparison, in figure \ref{fig:CompareFlipDistPlotR31000}. The $\Upsilon(t)$ plots have a clearer oscillatory behavior now, because the oscillation frequency is larger and a regular series of decaying oscillations is typical, in all the panels except the lower left one. In the three panels with regular oscillations, the frequencies vary somewhat among the curves, perhaps because the system has the different modes that are excited in varying proportions by the different $\Theta(t)$. The oscillations decay most rapidly for the magenta curves, and then for the other curves roughly in order of proximity of their $\Theta(t)$ to the magenta one.

The magenta $\Theta(t)$ has a plateau between the interior knots in the lower left panel and a decrease in the other three panels. The smoother kinematics of the green $\Theta(t)$ in these panels do not result in a smoother decay of the flip distance but instead in stronger oscillations. The decreasing tack times of the black, blue, and red $\Theta(t)$ generally correspond to increasing oscillation amplitudes.

\begin{figure}[h]
    \centering
\includegraphics[width=1\linewidth]{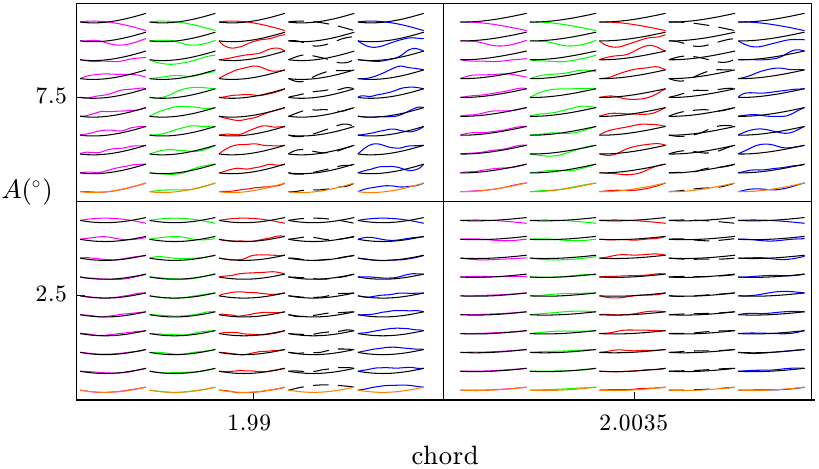}
    \caption{Sequences of membrane snapshots corresponding to the $\Theta(t)$ shown in figure \ref{fig:CompareFlipDistPlotR31000}. 
     The format is the same as
    figure \ref{fig:FullCompareMembraneSnapshotsPlotR3100} but now $R_3 = 1000$.
   }
\label{fig:FullCompareMembraneSnapshotsPlotR31000}
\end{figure}

Figure \ref{fig:FullCompareMembraneSnapshotsPlotR31000}
shows the membrane snapshots corresponding to the previous figure. Corresponding to the oscillations in flip distance, 
we see oscillations in the membrane shapes above and below the target shape. The membranes are flatter than at $R_3 = 100$, but otherwise the motions are qualitatively similar, with one or two local extrema in deflection along the membranes.   

In this section we have studied a three-dimensional space of $\Theta(t)$. In the next section, we study the properties of higher-performing $\Theta(t)$ that are defined by more shape parameters. As the number of parameters increases above three, the exponential growth of the parameter spaces makes it infeasible to compute solutions across a fine $n$-D grid that covers parameter space. Therefore, we will switch to a gradient-based local optimization approach. By starting from many initial parameters, we can find high-performing optima across parameter space.

\section{Optimal membrane dynamics in higher-dimensional control spaces \label{sec:ChebOpt}}

To perform gradient-based optimization of the flip time, we change our parametric form of $\Theta(t)$. The piecewise monotone piecewise cubic Hermite interpolants we have used so far are simple and preferable to other splines because they prevent overshoots---large values of $\Theta(t)$ that can lead to large oscillations in the membrane dynamics. A downside, however, is that $\ddot{\Theta}$ is discontinuous at the knots. For a fixed temporal grid, this leads to jumps in $\ddot{\Theta}$ near the knots as $t_{tack}$ is varied. Consequently, the gradient of $\ddot{\Theta}$, and therefore $t_{flip}$, with respect to $t_{tack}$ is not defined at certain values of $t_{tack}$. 

Therefore, we now define an alternative form of $\Theta(t)$ that is more amenable to smooth optimization. It is defined piecewise on $[0, t_f]$ and with multiple components to give the desired smoothness properties:
\begin{align}
\Theta(t) &= \begin{cases}
    \Theta_0(t) + \Theta_{\mathrm{Cheb}}(t) &\; , \; 0 \leq t \leq t_{tack} \\
    A &\; , \; t_{tack} \leq t \leq t_f.
\end{cases}  
\\
\Theta_0(t) &\equiv -A + 2A\beta(s(t))
\; ; \;
s(t) \equiv t/t_{tack}
\; ; \;
\beta(s) \equiv 
140\int_0^sb^3(1-b)^3 db.\label{eq:beta}\\
\Theta_{\mathrm{raw}}(t) &= w(s(t))\sum_{k=0}^{N_c-1} c_kT_k(2s(t)-1) \; ; \;
w(s) \equiv 
s^3(1-s)^3.\\
\Theta_{\mathrm{Cheb}}(t) &= \mathrm{Amp}_{\mathrm{max}}\frac{1+\sin(\phi_{\mathrm{Amp}})}{2}\frac{\Theta_{\mathrm{raw}}(t)}{\|\Theta_{\mathrm{raw}}(t)\|_2}.
\end{align}
The first component of $\Theta(t)$ is $\Theta_0(t)$, a polynomial that increases smoothly from $-A$ to $A$ as $t$ increases from 0 to $t_{tack}$. Its first three derivatives are zero at 0 and $t_{tack}$. The second component is $\Theta_{\mathrm{Cheb}}(t)$, which allows for a general smooth behavior over the tacking interval. It is a normalization constant times $\Theta_{\mathrm{raw}}(t)$. $\Theta_{\mathrm{raw}}(t)$ is a product of the polynomial $w$ with a Chebyshev series, another polynomial. $w$ makes the first two derivatives of $\Theta_{\mathrm{raw}}$ (and $\Theta_{\mathrm{Cheb}}$) zero at 0 and $t_{tack}$. Hence the composite function $\Theta(t) \in C^2$ over the entire time domain, matching smoothly to the behavior before and after the tacking interval. With a sufficiently large number $N_c$ of Chebyshev coefficients $\{c_k\}$, we can approximate essentially any tacking function with the desired smoothness and endpoint behaviors. It is useful to bound 
$\Theta_{\mathrm{Cheb}}(t)$ to stay within the small-deflection approximation of the aerodynamic model, as well as to avoid possibly numerical inaccuracies that could arise for very large values. We do this by dividing $\Theta_{\mathrm{raw}}$ by its $L^2$-norm on the tacking interval, and then multiplying it by $\mathrm{Amp}_{\mathrm{max}}\frac{1+\sin(\phi_{\mathrm{Amp}})}{2}$, where $\mathrm{Amp}_{\mathrm{max}} = 2g(A)$, a rough upper bound for $\Theta(t)$ that was used for the cubic splines, and $\phi_{\mathrm{Amp}}$ is an arbitrary real number, one of the optimization parameters, that allows the $L^2$-norm of $\Theta_{\mathrm{Cheb}}(t)$ to range from 0 to 
$\mathrm{Amp}_{\mathrm{max}}$. We use an $L^2$ bound instead of an $L^\infty$ bound for smoothness. Nonetheless, for the optimal motions we will present, $|\Theta_{Cheb}(t)| \leq 0.164$.

For the cubic spline $\Theta(t)$, when $t_{tack}$ was set to the smallest value of 0.35, it became difficult to resolve the motions, even with the largest $N$ and smallest $\Delta t$ (32 and 2$\times 10^{-6}$, respectively; see appendix \ref{sec:pchipNdt}). This was shown by the numerous red and cyan crosses in the first columns of figures \ref{fig:FlipTimeHeunData100} and \ref{fig:FlipTimeHeunData1000}.

For the optimization, there is a similar need to bound  $t_{tack}$ to maintain accuracy for a given computational cost, i.e. $N$ and $\Delta t$. Since each optimization run requires line searches and thus many forward simulations, we now use a smaller maximum $N$ of 24 with a corresponding $\Delta t$ = 3.125$\times 10^{-5}$ (see appendix \ref{sec:ChebNdt}). For the optimization, we write
\begin{align}
    t_{tack} &= t_{tack,min} + (t_{tack,max}-t_{tack,min})\frac{1+\sin(\phi_{tack})}{2}
\end{align}
where $t_{tack,min} = 0.3$, slightly smaller than the cubic spline minimum of 0.35, and $t_{tack,max} = 4$, the same as for the cubic splines. $\phi_{tack}$ is another parameter that we optimize over, giving $N_c + 2$ in total: $\{c_0, \ldots, c_{N_c-1}, \phi_{\mathrm{Amp}}, \phi_{tack}\}$. 

For the given maximum $N$ and minimum $\Delta t$, we need to bound $N_c$ for the same reason as $t_{tack}$: the motions need to be smooth on the time scale of $\Delta t$, so that the derivatives of $\Theta$ are resolved on the mesh. 
We use two choices of $N_c$, 4 and 6. With smaller $N_c$, more simulations meet our accuracy threshold, and the optimization search is easier: the
parameter space is smaller and has fewer suboptimal local minima.
With larger $N_c$, we can consider a large space of motions and presumably better ones.

We use the BFGS algorithm \cite{martins2021engineering} to minimize $t_{flip}$. For each $N_c$, we use 20--80 random initial guesses of $\{c_0, \ldots, c_{N_c-1}, \phi_{\mathrm{Amp}}, \phi_{tack}\}$, with each component chosen from a standard Gaussian distribution with unit variance. With a unit variance, the initial motions vary widely. In appendix \ref{sec:ChebNdt} we list the values of $N$ that were used at each $(R_3,c,A)$ and the methods for choosing them, the number of optimization runs, and how we selected the top two runs that met an accuracy threshold.

In the optimization algorithm, we use a strong-Wolfe line search with a bracketing phase and a bisection zoom \cite{nocedal2006numerical}. If the search direction is not a descent direction, steepest descent is used. If the line search fails, the approximate Hessian is reset to the identity. At each iteration, the gradient is computed using the adjoint method, requiring one time-stepping simulation in backward time over the time grid \cite{martins2021engineering}, with a cost similar to that of one forward simulation. The AI tool Claude Code was used to write the BFGS optimization code and generate results and figures. The accuracy of the gradients was checked using the authors' own forward time-stepping simulation.

The median number of BFGS iterations in all optimization runs was 63, and 90\% took 290 or fewer iterations. The iteration was stopped if the gradient norm decreased below $10^{-6}$ (62\% of the cases), if the step size decreased below $10^{-10}$ (13\% of the cases), if the limit of 500 iterations was reached (8\% of the cases), or if the line search failed to find a decrease, even after one reset of the inverse Hessian to the identity (17\% of the cases).

\begin{figure}[h]
    \centering
\includegraphics[width=1\linewidth]{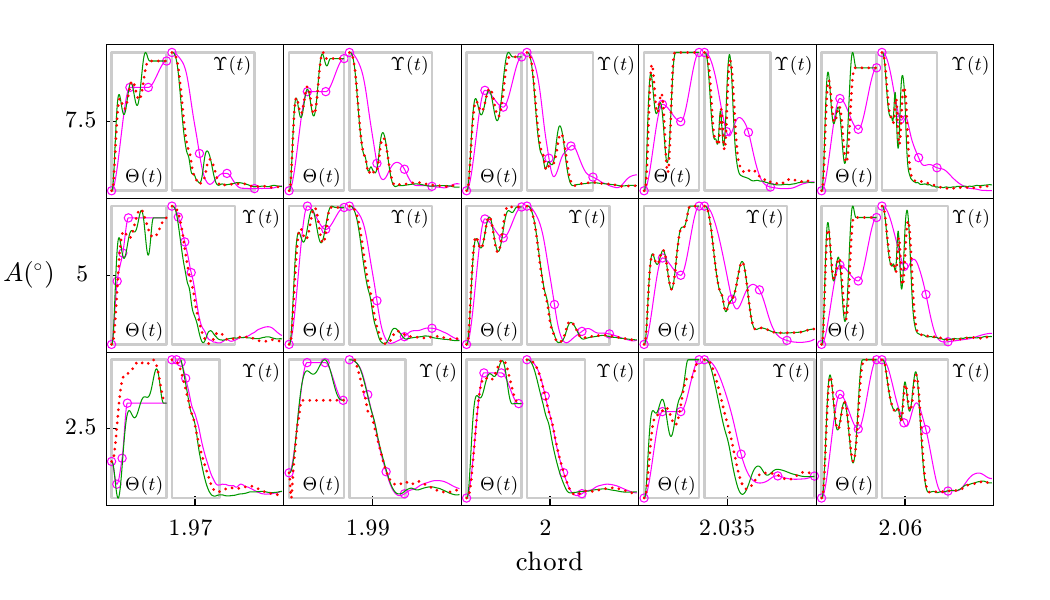}
    \caption{Comparisons of $\Theta(t)$ and the flip distance $\Upsilon(t)$ for the optimal three-parameter cubic splines (magenta) and the best (green) and second-best (red dotted line) ($N_c+2$)-parameter Chebyshev-polynomial functions for $\Theta(t)$. The gray rectangles at the left of each panel show $\Theta(t)$ up to the largest tack time of the three curves. Those on the right show the same time intervals for the $\Upsilon(t)$ plots. Here $R_3 = 100$.
   }
\label{fig:CompareFlipDistPchipSmoothR3100}
\end{figure}

In figure \ref{fig:CompareFlipDistPchipSmoothR3100} we compare the best cubic spline (magenta) with the top two Chebyshev-series tacking functions (solid green and dotted red lines, respectively), considering both $N_c$ = 4 and 6, for the full 5-by-3 grid of chord and $A$ values, at $R_3 = 100$. As before, each panel shows $\Theta(t)$ in the gray box on the left side, and the corresponding $\Upsilon(t)$ on the right side. 

More oscillations are possible with the Chebyshev polynomials than with the three-parameter cubic splines.
In most cases, the green and red $\Theta(t)$ curves overlap approximately, meaning that the best $\Theta_{\mathrm{Cheb}}$ was found twice, approximately. In just two cases, \{(1.97, 2.5$^\circ$), (1.99, 2.5$^\circ$)\}, they differ strongly. Although these Chebyshev $\Theta(t)$ can have complicated oscillatory features, the flip time landscape is smooth enough that the optimization can find a similar result starting from at least two random initializations. The Chebyshev $\Theta(t)$
live in 6 and 8 dimensional spaces (for $N_c$ = 4 and 6 respectively), which is too large to compute on a fine grid across the full parameter space, but small enough that the number of local optima may be limited.
When we consider the top ten optima in each panel instead of the top two, we find that they can be grouped into a small number of clusters. One way to do this is to consider two values for each of the 45 pairs of the top ten: the relative difference in flip times, and relative $L^1$-distance between the $\Theta(t)$ over the longer tack time of the two in the pair (relative to the average of the L$^1$ norms of the two $\Theta(t)$). For more than half the panels, we can put the top ten optima into just two groups such that both values are less than 20\% within each group, or four groups such that both values are less than 10\% within each group. For example, for the green and red lines in figure \ref{fig:CompareFlipDistPchipSmoothR3100}, the relative difference in the flip time is 13.7\% at $\{2.035, 7.5^\circ\}$ and the relative difference in the 
$L^1$-norm of $\Theta(t)$ is 
12.7\% at $\{2, 2.5^\circ\}$. These examples give a sense of how close two motions are when these two relative differences are in the 10--20\% range.

We can partition the 3-by-5 grid into five subregions in which the $\Theta(t)$ have common features. In the bottom left corner, \{(1.97, 2.5$^\circ$), (1.99, 2.5$^\circ$)\}, the red and green lines have either an initial dip with a short tack time or an initial overshoot with a longer tack time, similar to the magenta cubic spline that we considered earlier, which approximates a different optimum in each panel. In the 2-by-3 subgrid above these panels, $c = 1.97$--2 and $A$ = 5$^\circ$--7.5$^\circ$, the $\Theta(t)$ rise sharply initially, then oscillate slightly with about three peaks and two troughs before reaching the final $A$ plateau. The case (2, 2.5$^\circ$) is similar but overshoots the final value, similar to the cases to its left that we started with. Moving to the right, the pair with $c = 2.035$ and $A$ = 2.5$^\circ$--5$^\circ$ are like those on the left but the oscillations happen farther below the final plateau. The final group of 
four is (2.035, 7.5$^\circ$) and all three cases at $c$ = 2.06, for which the oscillations bring  $\Theta(t)$ almost back to its initial value in two sharp drops, before a final rise to nearly the plateau value. In most of the panels, the magenta curve is a fairly good approximation to the green and red ones, considering that it has only two interior knots. Its tack time is usually the longest of the three, \{(1.97, 2.5$^\circ$), (1.97, 5$^\circ$)\} being exceptions. Here, with more degrees of freedom, the red and green curves can approximate the rapid early transitions of the magenta curve, but also have oscillations at later times, giving a longer tack time. 

Comparing the flip distance curves (right side of each panel), in some cases the green and red curves have rapid oscillations corresponding to those of $\Theta(t)$, particularly at the top and right of the grid. After these oscillations, the flip distance typically drops to almost zero, at a time significantly earlier than the main drop of the magenta curve. With many more parameters, it is not surprising that the green and red curves can significantly improve on the magenta curve. However, there are a few cases on the right side in which all three curves remain noticeably above zero (given by the bottom line of the gray rectangles):
\{(2.035, 5$^\circ$),(2.035, 2.5$^\circ$),(2.06, 2.5$^\circ$)\}. In these cases it is apparently more difficult to bring the membrane to the target shape rapidly.

\begin{figure}[h]
    \centering
\includegraphics[width=1\linewidth]{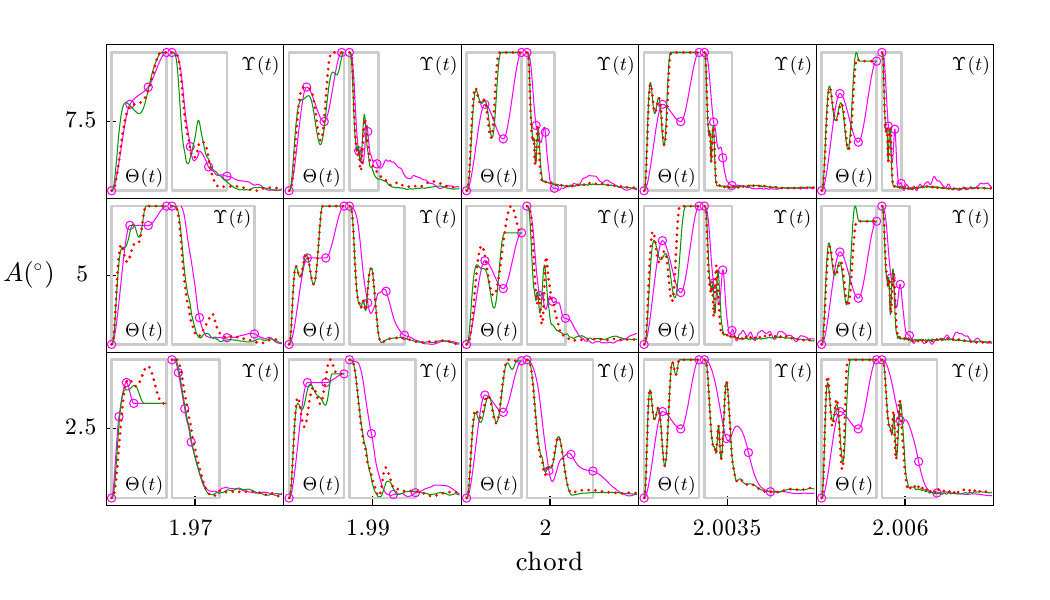}
    \caption{The same comparison as in figure \ref{fig:CompareFlipDistPchipSmoothR3100} but with $R_3 = 1000$.
   }
\label{fig:CompareFlipDistPchipSmoothR31000}
\end{figure}

Figure \ref{fig:CompareFlipDistPchipSmoothR31000} makes the same comparison at $R_3 = 1000$. There are many similarities to $R_3 = 100$. Again, the green and red $\Theta(t)$ curves agree well, with  the lower left corner having more noticeable differences. The oscillations are again smaller on the left, where the magenta $\Theta(t)$ agree with the green and red curves somewhat more, and larger on right side, where the magenta $\Theta(t)$ agree somewhat less, partly due to their longer tack time.
Table \ref{ChebNTable} in appendix \ref{sec:ChebNdt} shows that generally, larger $N$ and smaller $\Delta t$ were needed at $R_3 = 1000$ than 100, presumably due to faster oscillations. Larger $N$ and smaller $\Delta t$ were needed more often on the left side of figure \ref{fig:CompareFlipDistPchipSmoothR31000} compared to the right, 
even though the tack times are shorter, and the $\Theta(t)$ oscillations are larger, on the right.  

\begin{figure}[h]
    \centering
\includegraphics[width=1\linewidth]{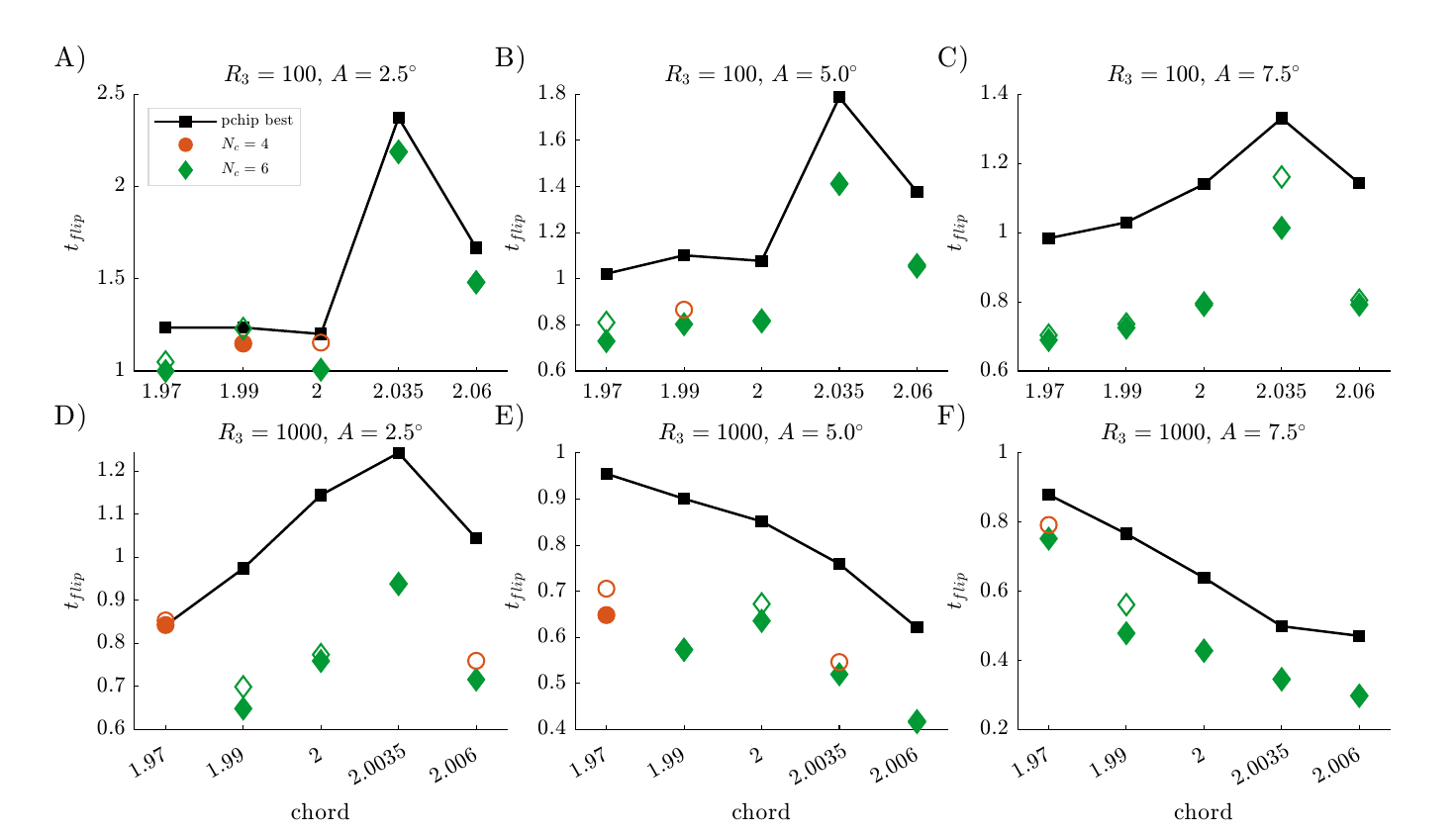}
    \caption{A comparison of the flip times of the optimal cubic spline $\Theta(t)$ and the best and second-best Chebyshev-series $\Theta(t)$ shown in the previous two figures. The black lines show the flip times of the best cubic splines, and the solid and hollow symbols show the flip times of the best and second-best Chebyshev-series functions respectively. The different symbols correspond to different degrees of the Chebyshev polynomials, shown in the legend.  
   }
\label{fig:CompareFlipTimes}
\end{figure}

We have observed that the flip distances generally converge to zero faster for the red and green curves than the magenta ones. This is quantified in figure \ref{fig:CompareFlipTimes}, where we plot the flip times for all three curves. The black lines correspond to the magenta curves, while the solid symbols correspond to the green curves (best Chebyshev-series $\Theta(t)$) and the open symbols correspond to the red curves (second best). The Chebyshev optima were taken over ensembles with all $N_c = 4$ and 6 cases together. The symbols are red and green when that optimum had $N_c = 4$ and 6, respectively.

The top row of panels correspond to $R_3 = 100$, figure \ref{fig:CompareFlipDistPchipSmoothR3100}. Moving from left to right, 
the flip times of the Chebyshev-series $\Theta(t)$ increasingly outperform those with the cubic splines as $A$ increases from 2.5$^\circ$ to 7.5$^\circ$. In all three panels, there is a pronounced peak at $c = 2.035$, the case near neutral stability. Three of the symbols have $N_c = 4$ (red circles), two of which occur at $A$ = 2.5$^\circ$. Given the small gap between the cubic-spline and Chebyshev optima here, it seems reasonable that additional degrees of freedom are less advantageous here. 
Previously, we noted that in figure \ref{fig:CompareFlipDistPchipSmoothR3100}, the magenta $\Theta(t)$ seem to approximate the green and red ones better on the left sides, i.e.~with smaller chord. However, figure \ref{fig:CompareFlipTimes} shows that in terms of flip time, the approximation is best in the bottom row, i.e. with smaller $A$. With smaller $c$, the bistability range is larger, while with smaller $A$, the beginning and ending states are closer to the interior of the bistable range.

In the bottom row, the flip time comparison is surprisingly different from the top row, considering that the differences in $\Theta(t)$ were not obvious moving from $R_3 = 100$ to 1000, in the previous two figures. 
Generally, the Chebyshev-series advantage decreases moving from left to right. An exception is $c = 1.97$, $A$ = 2.5$^\circ$, for which few of the Chebyshev optima met the accuracy threshold, so both optima have $N_c = 4$, and their flip distances are almost the same as the cubic spline. Only at $A$ = 2.5$^\circ$ does the flip time curve have a shape that is similar to those in the top row, with a peak at the fourth $c$ value. At the larger $A$, the flip times decrease monotonically as $c$ increases, for both the cubic-spline and Chebyshev cases, except for $A$ = 5$^\circ$ and $c < 2$. Here at $c = 1.97$, the optima again have 
$N_c = 4$, since the top two $N_c = 6$ cases barely missed the accuracy criterion. Those cases had flip times of 0.53 and 0.57, so if they were included the curve would rise monotonically up to $c = 2$ and decrease monotonically thereafter. A possible explanation for the change of shape of the flip time curves from $R_3 = 100$ to 1000 is that it decreases the bistability regions (see figure \ref{fig:HysteresisFig}A and B), so for larger $A$, more of the equilibria are outside the bistability regions.

\begin{figure}[h]
    \centering
\includegraphics[width=1\linewidth]{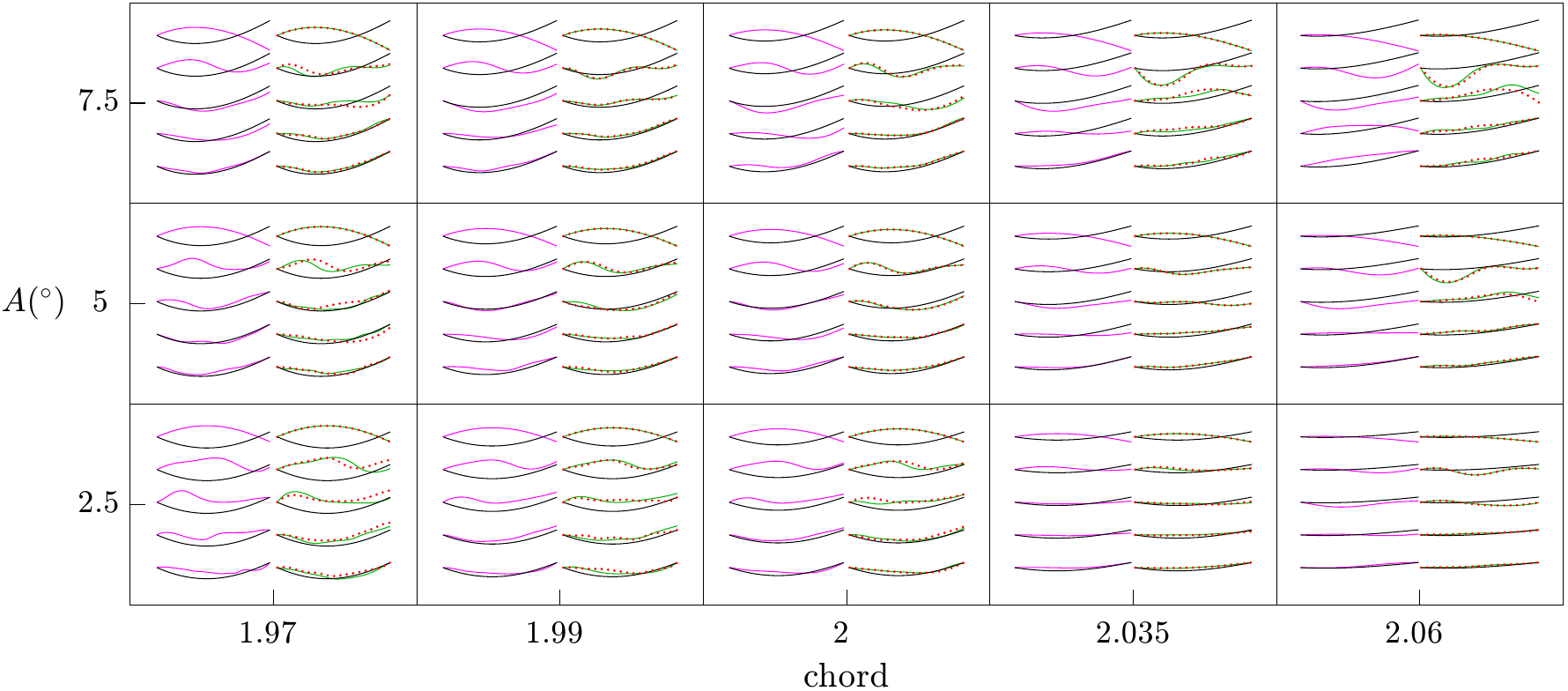}
    \caption{Snapshots of the membranes for the optimal cubic-spline $\Theta(t)$ (magenta, left sides), and the best and second-best Chebyshev-series $\Theta(t)$ (solid green and dotted red lines, superimposed on the right sides). The target shapes are shown in black for reference. Here $R_3 = 100$.
   }
\label{fig:CompareMembraneSnapshotsPchipSmoothR3100}
\end{figure}

Next, we compare the membrane snapshots for the optimal Chebyshev-series and cubic-spline $\Theta(t)$. Figure~\ref{fig:CompareMembraneSnapshotsPchipSmoothR3100}
shows sequences of membrane snapshots at $R_3 = 100$, corresponding to the $\Theta(t)$ and $\Upsilon(t)$ plots in figure~\ref{fig:CompareFlipDistPchipSmoothR3100}. In each panel of figure~\ref{fig:CompareMembraneSnapshotsPchipSmoothR3100}, the membranes for the cubic-spline $\Theta(t)$ are shown in magenta on the left, and those for the Chebyshev-series $\Theta(t)$ are shown in green and red on the right. Snapshots are shown at five times, equally spaced from 0 to the largest tack time of the three $\Theta(t)$, usually that of the cubic spline. The time intervals are the same as those marked by the gray boxes in figure \ref{fig:CompareFlipDistPchipSmoothR3100}. In general, the green and red membranes converge to the target shape faster than the magenta ones, as expected. However, the differences are not as obvious as one might expect. The differences are less obvious than in figures \ref{fig:CompareFlipDistPlotR3100} and \ref{fig:FullCompareMembraneSnapshotsPlotR3100}, where some of the membranes did not even converge to the correct state, so the flip times were much larger. The flip times for the magenta curves are small enough that the differences in figure \ref{fig:CompareFlipDistPchipSmoothR3100}, though noticeable, are small.
Although $\Theta(t)$ is highly oscillatory for the red and green snapshots, their spatial features are not much more complicated than those of the magenta snapshots. But in some cases, e.g.~the top left corner, the second and third snapshots of the red and green membranes have more local extrema than the corresponding magenta membranes. 

\begin{figure}[h]
    \centering
\includegraphics[width=1\linewidth]{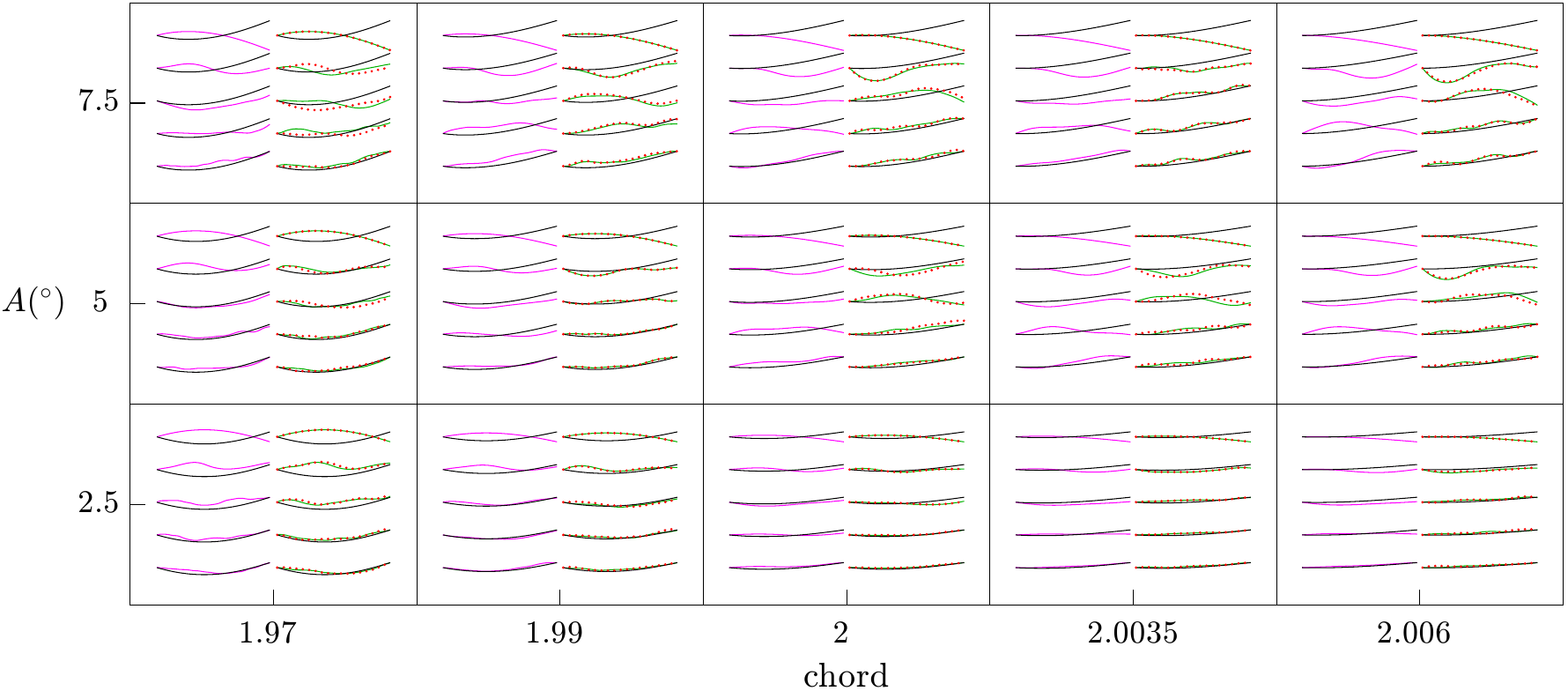}
    \caption{Snapshots of the membranes for the optimal spline and Chebyshev-series $\Theta(t)$ for $R_3 = 1000.$ The format is the same as figure \ref{fig:CompareMembraneSnapshotsPchipSmoothR3100}.
   }
\label{fig:CompareMembraneSnapshotsPchipSmoothR31000}
\end{figure}

In figure \ref{fig:CompareMembraneSnapshotsPchipSmoothR31000}, we show the same comparison at $R_3 = 1000$. The $\Theta(t)$ and $\Upsilon(t)$ were similar at chord = 1.97, and thus the membranes are similarly far from the target state in these snapshot sequences. The differences are somewhat more noticeable on the right side of the figure, at least at the larger $A$, where the target shapes are less flat. As in the previous figure, the red and green shapes have more local extrema than the magenta ones, but not as many as one might expect given the much more oscillatory $\Theta(t)$. The fluid flow may damp out sharp spatial features that would otherwise occur in a vacuum, where there are eigenmodes with arbitrarily large wave numbers for an elastic string.

\section{Conclusion}
In this paper, we have extended the study of a tacking maneuver of a sail in \cite{mavroyiakoumou2025sail} in several directions. First, we explained more explicitly and quantitatively how our system approximates an actual tacking maneuver, in a translating and rotating frame in which the leading edge of the membrane is fixed and the apparent wind is horizontal. Next, we described the steady equilibria of the flow-membrane system for five different chord values, giving two states with negative pre-tension (i.e.~pre-compression), one state with zero pre-tension, and two states with positive pre-tension. As we vary the angle of attack, we have bistability and hysteresis loops in three of the cases, and monostability in two. We then defined a flip time, roughly the time to move the membrane from one equilibrium to its mirror image. Our goal was to minimize the flip time over angle-of-attack functions lying in certain parameter spaces. 

To make the computations faster, we developed a small-amplitude approximation of the aerodynamic model using a flat-wake approximation and the Wagner function. By expanding the membrane deformation in a basis of spatial modes, the equations were reduced to a system of $N-1$ nonlinear integrodifferential equations. These equations were solved with a second-order Runge-Kutta time-stepping method and a two-step recursion for the wake integrals.
The computational cost was therefore reduced by more than two orders of magnitude from the previous implicit approaches for the fully nonlinear model. 

We first used the model to study the performance of tacking functions described by cubic splines with three parameters: the values at two knots, and the tacking time. We found two types of behaviors depending on the chord $c$ and angle of attack $A$. For $c \leq 2$ or small $A$, the dynamics were sensitive to small changes in cubic spline parameters. The shortest flip times were achieved in ring-like regions near the origin in the 2D plane of spline values at the knots. Along the rings, the membranes moved almost directly to the target state with minimal oscillations. Adjacent to the rings were regions of much larger flip times in which the membrane oscillated around the initial and target states, sometimes multiple times, before converging to one or the other. 

For larger $A$, the initial and target states lay outside the bistable range of $A$, and for larger $c$, the bistable range became smaller or ceased to exist. In these cases, the flip time varied more smoothly in parameter space, with a single minimum that was slightly offset from the origin. Even with a single stable state, there were large oscillations in the membranes' motions in most cases. Increasing the membrane stiffness $R_3$ from 100 to 1000 increased the frequency of these oscillations. The flip time landscape became more fragmented, showing increased sensitivity to tacking function parameters. 

In ($c$, $A$) space, the optimal cubic spline tacking function $\Theta(t)$ had an initial rise of more than halfway to the final value, followed by a small-to-moderate decline, and then a second increase to reach the final value. At small $c$ or $A$, optimal $\Theta(t)$ instead had plateaus, initial decreases, or overshoots. The largest optimal flip times occurred at the chord values that were closest to neutral stability (2.035 for $R_3$ = 100 and 2.0035 for $R_3$ = 1000). Here, even for the optimal $\Theta(t)$, the membranes' oscillations decayed slowly as they approached the target states. 

We compared the optimal $\Theta(t)$ to four other cases, with the same profile and shorter tack times, or a smoother profile. These alternatives generally oscillated much more than the optimum before reaching the target state or getting stuck in the metastable equilibrium. 

We then considered tacking functions with more degrees of freedom, 6 or 8. Computing over a grid of values that covered the parameter space was now infeasible, so we instead performed optimization searches started from random initializations. We used the BFGS optimization algorithm, with the gradients computed using an adjoint solver. 
To have well-defined gradients, we needed to change to a smoother form of the tacking function involving Chebyshev polynomials. 

We used 40--160 random initializations, more in cases that needed larger $N$ for accuracy or that had more local optima. There were many nearly-degenerate local optima with flip times that were close but not identical. We focused on the top two Chebyshev optima, which generally agreed well. They agreed with the general form of the cubic splines' $\Theta(t)$, particularly at smaller chord values. At large chord values, they had shorter tack times and more oscillations. Their minimum flip times were 0--38\% smaller than those of the cubic-spline optima, with a median decrease of 29\%. The variations of the flip times with $c$ were similar for the cubic splines and Chebyshev polynomials. The Chebyshev polynomials had the largest improvements over the cubic splines at the largest $A$ for $R_3 = 100$, and at the smallest $A$ for $R_3 = 1000$. The shapes of the Chebyshev optima had somewhat more spatial complexity.

In summary, this work sheds light on the oscillatory dynamics and control of elastic membranes in fluid streams, in both monostable and bistable settings. More generally, we have provided a framework for the rapid solution of optimal control problems involving elastic bodies at small angles of attack, undergoing complicated deformations and dynamics.

In the spaces of motions considered here, the membranes often undergo high-frequency oscillations that are sensitive to small changes in parameters. Therefore, we had to limit the numbers of Chebyshev modes and the minimum tack time so that the motions could be resolved. Future work may consider the changes in dynamics as these constraints are relaxed, and the extent to which these dynamics agree with viscous flows past membranes, as was done for rigid plates in \cite{loo2026comparison}.  

\section*{Acknowledgements}
\vspace{-.25cm}
\noindent We acknowledge support from the NSF-DMS Applied Mathematics program, award number DMS-2204900.

\appendix
\section{Error in assuming $W_{app,boat}$ has a constant magnitude equal to $U$ \label{app:UError}}

We find the approximation of $W_{true} + |V|e^{i\phi}$ by $Ue^{i\lambda(\phi)}$ on the interval  $|\phi|\leq Q$ that minimizes the maximum relative error. The AI tool UM-GPT was used to perform the calculations in this section.
We let $V_0 \equiv |V|$, $W_t \equiv W_{true}$, and approximate
\begin{align}
z(\phi)
&= V_0+W_t e^{i\phi}
 = R(\phi)e^{i \lambda(\phi)}, 
\end{align} 
where
\begin{align}
R(\phi)
&= \left|V_0+W_t e^{i\phi}\right|
 = \sqrt{V_0^2+W_t^2+2V_0W_t\cos\phi}, \\
\lambda(\phi)
&= \arg\left(V_0+W_t e^{i\phi}\right) = \operatorname{atan2}\left(W_t\sin\phi,V_0+W_t\cos\phi\right).
\end{align}

We approximate $z(\phi)$ by $Ue^{i \lambda(\phi)}$.
Because $\lambda(\phi)$ is the exact phase, the pointwise relative error is
\begin{align}
\epsilon(\phi)
&=
\frac{
\left|z(\phi)-Ue^{i \lambda(\phi)}\right|
}{
|z(\phi)|
} =
\frac{|R(\phi)-U|}{R(\phi)}.
\end{align}

For $|\phi|\leq Q$, the maximum and minimum magnitudes are
\begin{align}
R_{\max}
&= R(0)=V_0+W_t, \\
R_{\min}
&= R(Q)
 = \sqrt{V_0^2+W_t^2+2V_0W_t\cos Q}.
\end{align}

For $U\in[R_{\min},R_{\max}]$, the maximum relative error occurs at one of the two endpoint magnitudes:
\begin{align}\epsilon_{\max}(U;Q) =
\max\left\{1-\frac{U}{R_{\max}},\frac{U}{R_{\min}}-1\right\}.\end{align}The first term decreases with $U$ and the second increases, so the minimax choice makes them equal. Solving this equality we obtain the constant $U$
that minimizes the maximum relative error. It is the harmonic
mean of $R_{\min}$ and $R_{\max}$:
\begin{align}
U(Q)
&=
\frac{2R_{\max}R_{\min}}{R_{\max}+R_{\min}}.
\end{align}

The resulting maximum relative error is
\begin{align}
\epsilon_{\max}(Q)
&=
\frac{R_{\max}-R_{\min}}{R_{\max}+R_{\min}}.
\end{align}

For $|\phi|\leq \pi/4$, the minimum magnitude is
\begin{align}
R_{\min}
&=
\sqrt{V_0^2+W_t^2+\sqrt{2}\,V_0W_t}.
\end{align}

Therefore,
\begin{align}
U\left(\frac{\pi}{4}\right)
&=
\frac{
2(V_0+W_t)\sqrt{V_0^2+W_t^2+\sqrt{2}\,V_0W_t}
}{
V_0+W_t+\sqrt{V_0^2+W_t^2+\sqrt{2}\,V_0W_t}
},
\end{align}
and
\begin{align}
\epsilon_{\max}\left(\frac{\pi}{4}\right)
&=
\frac{
V_0+W_t-\sqrt{V_0^2+W_t^2+\sqrt{2}\,V_0W_t}
}{
V_0+W_t+\sqrt{V_0^2+W_t^2+\sqrt{2}\,V_0W_t}
}.
\end{align}

For $1/2\leq V_0/W_t\leq 1$, the worst case occurs at $V_0=W_t$, giving
\begin{align}
\epsilon_{\mathrm{worst}}\left(\frac{\pi}{4}\right)
&=
\frac{1-\cos(\pi/8)}{1+\cos(\pi/8)} =
\tan^2\left(\frac{\pi}{16}\right)\approx 0.0396.
\end{align}

Thus, the worst-case relative error on $[-\pi/4,\pi/4]$ is
approximately $3.96\%$.

For $|\phi|\leq \pi/3$, the minimum magnitude is
\begin{align}
R_{\min}
&=
\sqrt{V_0^2+W_t^2+V_0W_t}.
\end{align}

Therefore,
\begin{align}
U\left(\frac{\pi}{3}\right)
&=
\frac{
2(V_0+W_t)\sqrt{V_0^2+W_t^2+V_0W_t}
}{
V_0+W_t+\sqrt{V_0^2+W_t^2+V_0W_t}
},
\end{align}
and
\begin{align}
\epsilon_{\max}\left(\frac{\pi}{3}\right)
&=
\frac{
V_0+W_t-\sqrt{V_0^2+W_t^2+V_0W_t}
}{
V_0+W_t+\sqrt{V_0^2+W_t^2+V_0W_t}
}.
\end{align}

For $1/2\leq V_0/W_t\leq 1$, the worst case again occurs at $V_0=W_t$, giving
\begin{align}
\epsilon_{\mathrm{worst}}\left(\frac{\pi}{3}\right)
&=
\frac{1-\sqrt{3}/2}{1+\sqrt{3}/2}=
7-4\sqrt{3} \approx 0.0718.
\end{align}

Thus, the worst-case relative error on $[-\pi/3,\pi/3]$ is
approximately $7.18\%$.

\section{Pressure jump in the absolute and moving frames}\label{app:pFrames}
Here we show that the pressure jump formula has the same form in the absolute and moving frames, by adapting the derivation in~\cite[app.\ A]{mavroyiakoumou2020large}.
We use vector notation instead of complex notation.
Following \cite{LSB2002}, the Euler momentum equation in a moving frame can be written 
\begin{equation}\label{euler}
\partial_t \boldsymbol{u}(\boldsymbol{x},t)+ \boldsymbol{u}(\boldsymbol{x},t)\cdot\nabla\boldsymbol{u}(\boldsymbol{x},t)=-\nabla p(\boldsymbol{x},t) + \mathbf{G}(\boldsymbol{u},\boldsymbol{x},t)
\end{equation}
where 
\begin{align}
\mathbf{G}(\boldsymbol{u},\boldsymbol{x},t) = 2\dot{q}\mathbf{I}_0\boldsymbol{u} + \dot{q}^2\boldsymbol{x} + \ddot{q}\mathbf{I}_0\boldsymbol{x}-\mathbf{A}^T\ddot{\mathbf{d}} \label{G}
\end{align}
is the sum of the Coriolis, centrifugal, Euler, and translational forces respectively. Here $\mathbf{d}$ is the location of the origin of the moving frame in the absolute frame, and $-q$ is the angle that the $x$ axis in the moving frame makes with the $x'$ axis in the absolute frame. $\mathbf{A}$ and $\mathbf{I}_0$ are matrices that rotate by $-q$ and $\pi/2$ radians respectively, 
\begin{align}
\mathbf{A} = \begin{pmatrix}
\cos q & \sin q \\
-\sin q & \cos q
\end{pmatrix} \quad ; \quad\mathbf{I}_0 = \begin{pmatrix}
   0 & -1 \\
   1 &  0
\end{pmatrix}.
\end{align}

Following~\cite[app.\ A]{mavroyiakoumou2020large}, the rate of change of fluid velocity at a point in the fluid that is adjacent to and follows a material point $\boldsymbol{X}(\alpha,t)$ on the membrane is 
\begin{equation}\label{material}
\frac{d}{dt}\boldsymbol{u}(\boldsymbol{X}(\alpha,t),t)=\partial_t\boldsymbol{u}(\boldsymbol{x},t)|_{\boldsymbol{x}=\boldsymbol{X}(\alpha,t)}+\left(\partial_t\boldsymbol{X}(\alpha,t)\cdot\nabla\right)\boldsymbol{u}(\boldsymbol{x},t)|_{\boldsymbol{x}=\boldsymbol{X}(\alpha,t)}.
\end{equation}
We replace the first term in (\ref{euler})
using the same term in (\ref{material}) (the first term on the right hand side), and do this separately for points that tend toward $\boldsymbol{X}(\alpha,t)$ from each side of the
membrane. We obtain
\begin{align}\label{bothSidespm}
&\frac{d}{dt}\boldsymbol{u}(\boldsymbol{X}(\alpha,t),t)^{\pm}+\left((\boldsymbol{u}(\boldsymbol{x},t)-\partial_t\boldsymbol{X})\cdot\nabla\boldsymbol{u}(\boldsymbol{x},t)\bigg|_{\boldsymbol{x}=\boldsymbol{X}(\alpha,t)}\right)^{\pm}\\
&=-(\nabla p(\boldsymbol{x},t)|_{\boldsymbol{x}=\boldsymbol{X}(\alpha,t)})^{\pm} + (\mathbf{G}(\boldsymbol{u},\boldsymbol{x},t)|_{\boldsymbol{x}=\boldsymbol{X}(\alpha,t)})^{\pm}\nonumber,
\end{align}
using $+$ for the side toward which the membrane normal $\boldsymbol{\hat{\mathbf{n}}}$ is directed and $-$ for the other side.

Next, we decompose the fluid velocity into components tangential and normal to the membrane. The normal component matches that of the membrane, $\nu$.
The tangential component of the fluid velocity may be written in terms of its jump across the membrane,  the same as the vortex sheet strength $\gamma$~\cite{saffman1992vortex},
\begin{equation}
\left(\boldsymbol{u}^+-\boldsymbol{u}^-\right)\cdot \hat{\mathbf{s}}=-\gamma,
\end{equation}
and the average of the tangential components of the fluid velocity on the two sides of the membrane, denoted $\mu$.
Combining the tangential and normal components we have
\begin{equation}\label{fluidvel}
\boldsymbol{u}^{\pm}=\left(\mu\mp\frac{\gamma}{2}\right)\boldsymbol{\hat{\mathbf{s}}}+\nu\boldsymbol{\hat{\mathbf{n}}}.
\end{equation} 



We take the difference of (\ref{bothSidespm}) on the $+$ and $-$ sides:
\begin{align}\label{diff}
\frac{d}{dt}&\left(\boldsymbol{u}^+(\boldsymbol{X}(\alpha,t),t)-\boldsymbol{u}^-(\boldsymbol{X}(\alpha,t),t)\right)
+\left((\boldsymbol{u}^+(\boldsymbol{x},t)-\partial_t\boldsymbol{X})\cdot\nabla\boldsymbol{u}^+(\boldsymbol{x},t)\bigg|_{\boldsymbol{x}=\boldsymbol{X}(\alpha,t)}\right)\nonumber\\&-  
\left((\boldsymbol{u}^-(\boldsymbol{x},t)-\partial_t\boldsymbol{X})\cdot\nabla\boldsymbol{u}^-(\boldsymbol{x},t)\bigg|_{\boldsymbol{x}=\boldsymbol{X}(\alpha,t)}\right)
=-(\nabla p(\boldsymbol{x},t)^+-\nabla p(\boldsymbol{x},t)^-) |_{\boldsymbol{x}=\boldsymbol{X}(\alpha,t)}+[\mathbf{G}]^+_-(\boldsymbol{u},\boldsymbol{x},t)|_{\boldsymbol{x}=\boldsymbol{X}(\alpha,t)}.
\end{align}
The last three terms of $\mathbf{G}$ in (\ref{G}) involve constants and position coordinates, which are continuous across the body, and thus do not contribute to $[\mathbf{G}]^+_-$. Only the first term contributes:
\begin{align}
    [\mathbf{G}]^+_- = 2\dot{q}\mathbf{I}_0[\boldsymbol{u}]^+_- = -2\dot{q}\gamma\mathbf{I}_0\hat{\mathbf{s}} = -2\dot{q}\gamma\hat{\mathbf{n}}.
\end{align}
We then take the tangential component of (\ref{diff}),
term by term. Since $\hat{\mathbf{s}}\cdot[\mathbf{G}]^+_- = 0$, the rest of the derivation and the final formula for $[p]_-^+$ have the same form as in the case with no moving frame, but with all quantities defined in the moving frame coordinates. We give it here for completeness.

Using (\ref{fluidvel}),
\begin{align}\label{dtdiff}
\hat{\mathbf{s}}\cdot\frac{d}{dt}(\boldsymbol{u}^+(\boldsymbol{X}(\alpha,t),t)-\boldsymbol{u}^-(\boldsymbol{X}(\alpha,t),t)) = \hat{\mathbf{s}}\cdot \partial_t(-\gamma(\alpha,t) \hat{\mathbf{s}}(\alpha,t)) =
-\partial_t\gamma(\alpha,t).
\end{align}
Using
\begin{equation}\label{membranevel}
\partial_t\boldsymbol{X}=\tau\boldsymbol{\hat{\mathbf{s}}}+\nu\boldsymbol{\hat{\mathbf{n}}}
\end{equation}
and (\ref{fluidvel}), 
\begin{align}\label{advpm}
   \hat{\mathbf{s}}\cdot \left[(\boldsymbol{u}^\pm(\boldsymbol{x},t)-\partial_t\boldsymbol{X})\cdot\nabla\boldsymbol{u}^\pm(\boldsymbol{x},t)\right]\bigg|_{\boldsymbol{x}=\boldsymbol{X}(\alpha,t)} = \left(\mu \mp \frac{\gamma}{2} -\tau\right)\left[\partial_s\left(\mu\mp\frac{\gamma}{2}\right) -\nu\kappa\right].
\end{align}
The difference of the $+$ and $-$ terms on the right hand side of (\ref{advpm}) is
\begin{align}\label{advdiff}
-(\mu - \tau)\partial_s\gamma -\gamma(\partial_s\mu-\nu \kappa).
\end{align}
The tangential component of the right hand side
of (\ref{diff}) is
\begin{align}\label{pdiff}
-\partial_s[p]_-^+(\boldsymbol{x},t)|_{\boldsymbol{x}=\boldsymbol{X}(\alpha,t)}.
\end{align}
Combining (\ref{dtdiff}), (\ref{advdiff}), and
(\ref{pdiff}),
the tangential component of (\ref{diff}) is
\begin{equation}
\partial_t\gamma+(\mu - \tau)\partial_s\gamma +\gamma(\partial_s\mu-\nu \kappa)=\partial_s[p]_-^+,
\end{equation}
or using $\alpha$-derivatives,
\begin{equation}
\partial_\alpha s\partial_t\gamma+(\mu - \tau)\partial_\alpha\gamma +\gamma(\partial_\alpha\mu-\partial_\alpha s\nu \kappa)=\partial_\alpha[p]_-^+.
\end{equation}

\section{Computation of the circulatory pressure moments}\label{app:pC}

We use the indicial response method in aeroelasticity \cite{dowell1989modern,eldredge2019mathematical} to find the circulatory part of $[p]$, i.e.~$[p]_c$. 

First, we repeat some equations from the main text for ease of reference:
\begin{align}
    \partial_t y(\phi, t) +\partial_x y(\phi, t) = \frac{1}{2\pi}\Xint-_{0}^{\pi} \frac{\sigma(\phi',t)d\phi'}{\cos(\phi')-\cos(\phi)} + v_{wake}(x(\phi),t), \tag{\ref{kinphi}}
\end{align}
\begin{align}
    \partial_t y(\phi, t) +\partial_x y(\phi, t) = \frac{1}{2\pi}\Xint-_{0}^{\pi} \frac{\sigma_{nc}(\phi',t)d\phi'}{\cos(\phi')-\cos(\phi)} \; ; \; \int_0^c \gamma_{nc} dx = \frac{c}{2}\int_0^{\pi} \sigma_{nc} d\phi = 0, \tag{\ref{kinNC}}
\end{align}
\begin{align}
    0 = \frac{1}{2\pi}\Xint-_{0}^{\pi} \frac{\sigma_{c}(\phi',t)\,d\phi'}{\cos(\phi')-\cos(\phi)} + v_{wake}(x(\phi),t)\; ; \; \sigma_c(c,t) = -\sigma_{nc}(c,t) \; ; \; \int_0^c \gamma_c \,dx = \frac{c}{2}\int_0^{\pi} \sigma_c \,d\phi = -\int_c^{c+t} \gamma \,dx, \tag{\ref{kinC}}
\end{align}
\begin{align}
p_{c,k} &= \int_0^c [p]_{c} q_k(X) dX = \frac{c}{2}\int_0^\pi \left(\frac{c}{2}\sin(\phi)\int_0^\phi \partial_t \sigma_{c} d\phi' + \sigma_{c}(\phi)\right) q_k(\phi)d\phi. \tag{\ref{Pck}}
\end{align}

We will write $[p]_c$ as the pressure jump induced by a superposition of body motions that are step functions in time. First, we
write the left-hand side of (\ref{kinphi}) as a superposition of step functions:
\begin{align}
    \partial_ty = \sum_{k = 1}^N \dot{Y}_k(t) q_k(X) &=  \sum_{k = 1}^N q_k(X) \left(\dot{Y}_k(-\infty)H(t-(-\infty))+\int_{-\infty}^{t} \ddot{Y}_k(t_0) H(t-t_0)dt_0 \right), \label{dty}
    \\ 
        \partial_xy = \sum_{k = 1}^N Y_k(t) q'_k(X) &= \sum_{k = 1}^N q'_k(X) \left(Y_k(-\infty)H(t-(-\infty))+\int_{-\infty}^{t} \dot{Y}_k(t_0) H(t-t_0)dt_0 \right).\label{dxy} 
\end{align}
The terms in (\ref{dty})--(\ref{dxy}) are sums or integrals of products of the Heaviside function $H$ with a given spatial mode and a given amplitude (either finite, e.g.~$Y_k(-\infty)$, or infinitesimal, e.g.~$\dot{Y}_k(t_0)dt_0$). Although the tacking motion occurs on the time interval $[0, t_f]$, it is helpful to extend the fluid problem to the time interval $(-\infty, t_f]$. On $(-\infty, 0)$, we assume the body is held in its initial position. By the time $t$ reaches 0, the fluid flow reaches the steady flow corresponding to the initial position and all the corresponding shed circulation is at infinite distance downstream. Extending the time interval to $(-\infty, t_f]$ allows this circulation to be 
included properly in the pressure moments below. $H(t-(-\infty)) = 1$ for any finite $t$, but we do not simplify it, to make the correspondence with the resulting pressure moments clearer below.  


Second, we use this superposition to solve the coupled system (\ref{kinNC})--(\ref{kinC}) for $\sigma_c$ (the system is coupled because $\sigma_{nc}(c,t)$ appears in (\ref{kinC})). On the left-hand side of (\ref{kinNC}), $\partial_ty+\partial_xy$ is a superposition of terms, each of which is a product of $q_k(X)$ or $q'_k(X)$ with $\mathbf{Y}$, 
$\dot{\mathbf{Y}}$, or $\ddot{\mathbf{Y}}$ at a fixed time, and a Heaviside function that jumps to one at that time. For each of these terms, the solution $\sigma_{nc}$ to (\ref{kinNC}) is another function of $X$ multiplied by the same fixed $\mathbf{Y}$, 
$\dot{\mathbf{Y}}$, or $\ddot{\mathbf{Y}}$ term, and the same Heaviside function. Thus 
$-\sigma_{nc}(c,t)$ in (\ref{kinC}) is a scalar multiplied by the same fixed $\mathbf{Y}$, 
$\dot{\mathbf{Y}}$, or $\ddot{\mathbf{Y}}$ term and Heaviside function. Since $-\sigma_{nc}(c,t)$ in (\ref{kinC}) is a step function, the solution $\sigma_{c}$ has a simple time dependence, for all the terms in $\partial_ty+\partial_xy$. The same is true of the $p_{c,k}$ in (\ref{Pck}), because it is a linear combination of $\sigma_{c}$ and $\partial_t\sigma_{c}$ involving spatial terms but no time-dependent coefficients. The time dependence of $\sigma_c$ and $p_{c,k}$ in response to a step function $H(t)$ in $\partial_ty+\partial_xy$ can be written in terms of the Wagner function $\Phi(t)$, used originally by Wagner to study the pressure loading when $\partial_ty+\partial_xy$ corresponds to an inclined flat plate moved impulsively at $t = 0$ from rest to unit speed   \cite{wagner1925entstehung, eldredge2019mathematical}. The pressure loading is proportional to $\Phi(t)$, which equals 1/2 at $t = 0$ and rises from 1/2 to 1 as $t \to \infty$.
A well-known approximation is $\Phi(t) \approx 1-0.165 e^{-(2/c)0.0455 t}-0.335e^{-(2/c)0.3 t}$, with about 1\% accuracy over $0 \leq t \leq 40$ \cite{eldredge2019mathematical,dimitriadis2023unsteady}.  By time-translation invariance, the response to 
$H(t-t_0)$ is the response to $H(t)$ but with $t$ changed to $t-t_0$, so to compute the pressure moments in response to each term in (\ref{dty})--(\ref{dxy}), it is enough to consider the response to a step function that jumps at $t = 0$. 

While the zeroth moment (i.e. lift) for an impulsively-started inclined flat plate is proportional to Wagner's function, the first moment is a linear combination of 1 and Wagner's function \cite{eldredge2019mathematical,dimitriadis2023unsteady}. We use a time-stepping algorithm to compute the moments $p_{c,k}$ for each term in (\ref{dty})--(\ref{dxy}), and find that each $p_{c,k}$ is also a linear combination of 1 and Wagner's function, with coefficients that are specific to each $q_k(X)$ or $q'_k(X)$. Our time-stepping algorithm solves the coupled system (\ref{kinNC})--(\ref{kinC}) for each 
$q_k(X)$ or $q'_k(X)$ appearing in 
$\partial_ty+\partial_xy$. The approach is similar to our previous implicit simulations \cite{alben2008optimal,alben2009simulating,mavroyiakoumou2025sail}, but simplified by the small-amplitude limit. With each time step $\Delta t$, the wake length grows at unit speed, and thus by an increment $\Delta t$. The vortex sheet strength is assumed constant on each increment. We write a linear system in which the unknowns are $\sigma_c$ on $m+1$ Chebyshev-Lobatto nodes and $\gamma$ on the free-sheet segment closest to the trailing edge. These $m+2$ unknowns are computed by solving a linear system given by a discretized version of (\ref{kinC}). The first equation, the kinematic condition, is expressed at $m$ Chebyshev points between the nodes using the collocation method. 
The third equation is discretized with the trapezoidal rule. The second equation requires $\sigma_{nc}(c,t)$, which is found by solving (\ref{kinNC}) for the $m+1$ $\sigma_{nc}(\phi,t)$ values on the same Chebyshev-Lobatto mesh with the same collocation and trapezoidal rule approaches. Given $\sigma_c$, the $p_{c,k}$ in (\ref{Pck}) are computed using the trapezoidal rule and finite differences for the time derivative of $\sigma_c$. As we increase $m$ and decrease $\Delta t$, the coefficients of 1 and Wagner's function in $p_{c,k}$ converge to products of $\pi$ with powers of $c$ and simple rational numbers. For the special case of a heaving and pitching flat plate, the values agree with those in \cite{eldredge2019mathematical,dimitriadis2023unsteady}. For more general motions, the values agree with a linearized version of our general time-stepping algorithm \cite{alben2008optimal,alben2009simulating}.

In summary, we solve the system (\ref{kinNC})--(\ref{kinC}) with each of the terms in (\ref{dty})--(\ref{dxy}) on the left-hand side of (\ref{kinNC}), and compute the $p_{c,k}$ in (\ref{Pck}) for each such product, which is a linear combination of 1 and Wagner's function. We superpose these 
$p_{c,k}$ terms in accordance with the superposition in (\ref{dty})--(\ref{dxy}) to obtain the total $p_{c,k}$, involving sums and integrals. These total $p_{c,k}$ are assembled into a column vector $\mathbf{p}_c$. We can write it as a sum of a steady part and an unsteady transient part, involving Wagner's function, that decays to zero. For example, the part of $\mathbf{p}_c$ that is generated by $\dot{Y}_k(-\infty)q_k(X)H(t-(-\infty))$ is of the form 
\begin{align}
\mathbf{p}_c\left(\,\dot{Y}_k(-\infty)q_k(X)H(t-(-\infty))\,\right) &= \dot{Y}_k(-\infty)\left(\,\mathbf{M}_{cts, col\, k} + \mathbf{M}_{ctu, col\, k}(2-2\Phi(t-(-\infty)))\,\right). \label{pcexample}
\end{align}
Here $\mathbf{M}_{cts, col\, k}$ is a constant vector that is written as the $k$th column of a matrix $\mathbf{M}_{cts}$, so that we can write the sum in the first term in (\ref{dty}) as a matrix-vector product shortly. In the subscript $cts$, $c$ stands for circulatory part, $t$ stands for the $\partial_t y$-term (\ref{dty}) that produces this pressure term, and $s$ stands for the steady part of the pressure. $\mathbf{M}_{ctu, col\, k}$ is another constant vector that is the unsteady part. It multiplies a function of time 
$(2-2\Phi(t-(-\infty)))$ with the same argument as the input step function in (\ref{pcexample}). Since $\Phi(t)$ rises from 1/2 to 1 as $t \to \infty$, $2 - 2\Phi(t)$ decays from 1 to 0 (like $t^{-1}$ for large times based on the asymptotics of $\Phi$ \cite{eldredge2019mathematical,dimitriadis2023unsteady}). For any finite $t$, $(2-2\Phi(t-(-\infty))) = 0$, but we keep the unsteady term to make the structure of the solution more transparent. 
An analogous formula can be applied to the integral in (\ref{dty}):
\begin{align}
\mathbf{p}_c\left(q_k(X) \int_{-\infty}^{t} \ddot{Y}_k(t_0) H(t-t_0)dt_0\,\right) = \mathbf{M}_{cts, col\, k}\int_{-\infty}^t\ddot{Y}_k(t_0)dt_0+\mathbf{M}_{ctu, col\, k}\int_{-\infty}^t\ddot{Y}_k(t_0)(2-2\Phi(t-t_0))dt_0. \label{pcintegral}
\end{align}
The formulas corresponding to (\ref{dxy}) are almost the same since we again have linear combinations of step functions. Since the function of $X$ is changed to $q_k'(X)$, the constant vectors change, so we write $\mathbf{M}_{cxs, col\, k}$ and $\mathbf{M}_{cxu, col\, k}$ in place of
$\mathbf{M}_{cts, col\, k}$ and $\mathbf{M}_{ctu, col\, k}$, respectively.
The total $\mathbf{p}_c$ is $\mathbf{p}_c(\partial_t y + \partial_x y)$, which by linearity is a sum over $k$ of the preceding  $\mathbf{p}_c$ expressions and those for $\partial_x y$. This can be written as a product of the matrices we have defined with the vector $\mathbf{Y}$ and its time derivatives:
\begin{align}
\mathbf{p}_c=& ~\mathbf{M}_{cts}\dot{\mathbf{Y}}(-\infty) + \mathbf{M}_{ctu}\dot{\mathbf{Y}}(-\infty)(2-2\Phi(t-(-\infty)))+\mathbf{M}_{cts}\int_{-\infty}^t\ddot{\mathbf{Y}}(t_0)dt_0\nonumber\\&+\mathbf{M}_{ctu}\int_{-\infty}^t\ddot{\mathbf{Y}}(t_0)(2-2\Phi(t-t_0))dt_0 \label{Mct1}\\
&+\mathbf{M}_{cxs}{\mathbf{Y}}(-\infty) + \mathbf{M}_{cxu}{\mathbf{Y}}(-\infty)(2-2\Phi(t-(-\infty)))+\mathbf{M}_{cxs}\int_{-\infty}^t\dot{\mathbf{Y}}(t_0)dt_0\nonumber\\&+\mathbf{M}_{cxu}\int_{-\infty}^t\dot{\mathbf{Y}}(t_0)(2-2\Phi(t-t_0))dt_0 \label{Mcx1}\\
=&  ~\mathbf{M}_{cts}\dot{\mathbf{Y}}(t)+\mathbf{M}_{ctu}\int_0^t\ddot{\mathbf{Y}}(t_0)(2-2\Phi(t-t_0))dt_0+\mathbf{M}_{cxs}{\mathbf{Y}}(t)+\mathbf{M}_{cxu}\int_0^t\dot{\mathbf{Y}}(t_0)(2-2\Phi(t-t_0))dt_0.\label{Mctx2}
\end{align}
We obtained (\ref{Mctx2}) by combining the first and third terms in (\ref{Mct1}) and (\ref{Mcx1}) respectively; using $\Phi(t-(-\infty)) \equiv 1$; and changing the lower limits of the remaining integrals from $-\infty$ to 0 since the body does not move during $(-\infty, 0)$.

When we calculate the entries of $\mathbf{M}_{cts}$, $\mathbf{M}_{ctu}$, $\mathbf{M}_{cxs}$, and $\mathbf{M}_{cxu}$, some significant simplifications occur.
They are easiest to see if we expand the left-hand side of (\ref{kinNC}) in the standard Chebyshev basis, i.e.~$\{\cos{k\phi}\}$, rather than the $\{q_k\}$. Using standard Chebyshev polynomial identities for the finite Hilbert transform, we find that the resulting $\sigma_{nc}(c,t)\neq 0$ only for $k = 0$ and 1. Since $\sigma_{c}$ in (\ref{kinC}) is proportional to $\sigma_{nc}(c,t)$, only the $k = 0$ and 1 terms contribute to $\sigma_c$ and $[p]_c$, when the left-hand side of (\ref{kinNC}) is written in the Chebyshev basis $\{\cos{k\phi}\}$. 

The second simplification is that the inner products of the pressure jump distributions with $\cos{j\phi}$ are zero for $j > 1$, to within numerical error. Therefore, only the inner products corresponding to the zeroth and first moments of the pressure jump distributions are nonzero, which are the lift and torque, i.e.~the moments typically studied in classical airfoil theory for a heaving and pitching flat plate \cite{Theodorsen1935,eldredge2019mathematical}.   
However, most of the matrix entries are nonzero, because by (\ref{modes}), 
\begin{align}
 Y_{d} = \sum_{k = 2}^N {Y}_k(t) q_k({X}),\;\;    q_k = \begin{cases} 
    \cos{k\phi} - 1, & k\; \mbox{even} \\
\cos{k\phi} - \cos{\phi}, & k\; \mbox{odd} \\
\end{cases}\; ;\; X = \frac{c}{2}(1-\cos{\phi}), 
\tag{\ref{modes}}
\end{align}
all of the $q_k$ and $q_k'$ in (\ref{dty})--(\ref{dxy}) involve the 1 and $\cos{\phi}$ modes. For $\mathbf{M}_{cxs}$ and $\mathbf{M}_{cxu}$, the matrix entries increase as we move rightward because the 1 and $\cos{\phi}$ modes for $q_k'$ have coefficients that increase with $k$:

\begin{align}
\mathbf{M}_{cts} &\equiv 
 \frac{\pi c}{2}\mathbf{C} 
\left[\begin{array}{cccccc}
    3 & -2 & 1 & -2 & 1 & \cdots \\
      -3 & 2 & -1 & 2 & -1 & \cdots\\
     0 & 0 & 0 & 0 & 0 & \cdots\\
     -3 & 2 & -1 & 2 & -1 & \cdots\\
     0 & 0 & 0 & 0 & 0 & \cdots\\
      \vdots & \vdots & \vdots & \vdots &\vdots & \ddots
\end{array}\right]
\mathbf{C} \; ; \; 
\mathbf{M}_{ctu} \equiv \frac{\pi c}{2}\mathbf{C} 
\left[\begin{array}{cccccc}
    -3/4 & 1/2 & -1/4 & 1/2 & -1/4 & \cdots \\
      3/2 & -1 & 1/2 & -1 & 1/2 & \cdots\\
     3/4 & -1/2 & 1/4 & -1/2 & 1/4 & \cdots \\
      3/2 & -1 & 1/2 & -1 & 1/2 & \cdots\\
     3/4 & -1/2 & 1/4 & -1/2 & 1/4 & \cdots \\
      \vdots & \vdots & \vdots & \vdots &\vdots & \ddots
\end{array}\right]
\mathbf{C}; \\
\mathbf{M}_{cxs}&\equiv\pi\mathbf{C} 
\left[\begin{array}{cccccc}
    2 & 4 & -4 & 8 & -8 & \cdots \\
      -2 & -4 & 4 & -8 & 8 & \cdots\\
     0 & 0 & 0 & 0 & 0 & \cdots\\
      -2 & -4 & 4 & -8 & 8 & \cdots\\
     0 & 0 & 0 & 0 & 0 & \cdots\\
      \vdots & \vdots & \vdots & \vdots &\vdots & \ddots
\end{array}\right]
\mathbf{C} \; ; \;
\mathbf{M}_{cxu}\equiv\pi\mathbf{C} 
\left[\begin{array}{cccccc}
    -1/2 & -1 & 1 & -2 & 2 & \cdots \\
      1 & 2 & -2 & 4 & -4 & \cdots\\
     1/2 & 1 & -1 & 2 & -2 & \cdots \\
       1 & 2 & -2 & 4 & -4 & \cdots\\
     1/2 & 1 & -1 & 2 & -2 & \cdots \\
      \vdots & \vdots & \vdots & \vdots &\vdots & \ddots
\end{array}\right]
\mathbf{C}
\; ; \; \mathbf{C} \equiv \mathrm{diag}(c/2,1,1, \ldots).
\end{align}

The rows and columns in $\mathbf{M}_{cts}$ and
$\mathbf{M}_{ctu}$ beyond the fifth ones continue with the alternating sequences shown by the second through fifth rows and columns, respectively. The same holds for the rows of $\mathbf{M}_{cxs}$ and
$\mathbf{M}_{cxu}$, while the columns increase arithmetically (so $\pm8$ in the fourth and fifth columns of $\mathbf{M}_{cxs}$ is followed by $\pm 12$ respectively in the sixth and seventh, $\pm 16$ in the eighth and ninth, etc., while $\pm2$ and $\pm4$ in the fourth and fifth rows of $\mathbf{M}_{cxu}$ are followed by $\pm 3$ and $\pm 6$ respectively in the sixth and seventh, etc.).


\section{Time-stepping method \label{sec:TimeStepping}}

\subsection{Reduction to a first-order system}
Write $\mathbf{Y}=(Y_1,\mathbf{Y}_d)$, where $Y_1$ is the given $\Theta(t)$ tacking function and
$\mathbf{Y}_d=(Y_2,\ldots,Y_N)^T$ are the unknowns. Let $E$ be the $(N-1)$-by-$N$ matrix with the first column all zeros and the $(N-1)$-by-$(N-1)$ identity in columns 2 through $N$, that selects rows $k=2,\ldots,N$ by left multiplication. Write
$\tilde{\mathbf{M}}_{nc2}$ for the block of $\mathbf{M}_{nc2}$ acting on $\mathbf{Y}_d$, i.e.~$\tilde{\mathbf{M}}_{nc2} = E\,\mathbf{M}_{nc2}\,E^{T}$. Define the tension $T(\mathbf{Y}_d)=R_3\big(\tfrac12\int_0^c\sqrt{1+\partial_XY_d^2}\,dX-1\big)$ and the curvature vector
$\mathbf{c}(\mathbf{Y}_d)_{k-1}=\int_0^c \partial_{XX}Y_d\,(1+\partial_XY_d^2)^{-3/2}q_k\,dX$, $k=2,\ldots,N$,
where $Y_d(X,t)=\sum_{k=2}^{N}Y_k(t)\,q_k(X)$. Define the wake kernel
\begin{equation}
  K(\tau)=2-2\Phi(\tau)=\alpha_1e^{-r_1\tau}+\alpha_2e^{-r_2\tau},
  \qquad \alpha_1=0.33,\;\; \alpha_2=0.67,\;\; r_1=\frac{2}{c}(0.0455),\;\; r_2=\frac{2}{c}(0.3),
  \label{eq:kernel}
\end{equation}
which follows from the two-exponential approximation of the Wagner function,
$\Phi(\tau)=1-0.165\,e^{-r_1\tau}-0.335\,e^{-r_2\tau}$ (so $\alpha_j = $ twice the
$\Phi$ coefficients) \cite{eldredge2019mathematical,dimitriadis2023unsteady}. The decay rates $r_j$ contain the factor $2/c$ because the exponents in $\Phi$ are in
semi-chord time $2\tau/c$. With $\mathbf{V}=\dot{\mathbf{Y}}_d$,
Eq.~\eqref{ykEqns} with \eqref{Pnck}--\eqref{Mctx2} becomes
\begin{align}
  \dot{\mathbf{Y}}_d &= \mathbf{V}, \\
\tilde{\mathbf{M}}_{nc2}\,\dot{\mathbf{V}} &= \mathbf{f}(\mathbf{Y}_d,\mathbf{V},t) - \mathbf{w}(t),
  \label{eq:first_order}
\end{align}
with the instantaneous force and wake terms
\begin{align}
  \mathbf{f}(\mathbf{Y}_d,\mathbf{V},t) &= T(\mathbf{Y}_d)\,\mathbf{c}(\mathbf{Y}_d)
     - E\big[\mathbf{m}_{nc2}\ddot Y_1 + (\mathbf{M}_{nc1}+\mathbf{M}_{cts})\dot{\mathbf{Y}}
     + (\mathbf{M}_{nc0}+\mathbf{M}_{cxs})\mathbf{Y}\big], \\
  \mathbf{w}(t) &= E\big[\mathbf{M}_{ctu}\,\mathbf{I}_2(t)+\mathbf{M}_{cxu}\,\mathbf{I}_1(t)\big], \\
  \mathbf{I}_2(t) &= \int_0^t K(t-t_0)\,\ddot{\mathbf{Y}}(t_0)\,dt_0, \qquad
  \mathbf{I}_1(t) = \int_0^t K(t-t_0)\,\dot{\mathbf{Y}}(t_0)\,dt_0,
\end{align}
where $\mathbf{m}_{nc2}$ is the first column of $\mathbf{M}_{nc2}$ and $Y_1,\dot Y_1,\ddot Y_1$ are known.
Write $\mathbf{a}(\mathbf{Y}_d,\mathbf{V},t,\mathbf{w})=\tilde{\mathbf{M}}_{nc2}^{-1}[\mathbf{f}-\mathbf{w}]$.

\subsection{Heun's method}
With time step $\Delta t$ and $t_n=n\Delta t$, one step is
\begin{align}
  \text{predictor:}\quad & \mathbf{Y}_d^{*}=\mathbf{Y}_d^n+\Delta t\,\mathbf{V}^n, \qquad
     \mathbf{V}^{*}=\mathbf{V}^n+\Delta t\,\mathbf{a}^n, \qquad
     \mathbf{a}^n=\mathbf{a}\big(\mathbf{Y}_d^n,\mathbf{V}^n,t_n,\mathbf{w}^n_{p}\big), \\
  \text{corrector:}\quad & \mathbf{Y}_d^{n+1}=\mathbf{Y}_d^n+\tfrac{\Delta t}{2}\big(\mathbf{V}^n+\mathbf{V}^{*}\big), \qquad
     \mathbf{V}^{n+1}=\mathbf{V}^n+\tfrac{\Delta t}{2}\big(\mathbf{a}^n+\mathbf{a}^{*}\big), \\
  & \mathbf{a}^{*}=\mathbf{a}\big(\mathbf{Y}_d^{*},\mathbf{V}^{*},t_{n+1},\mathbf{w}^{n+1}_{c}\big).
\end{align}
The scheme is second order in $\Delta t$.

\subsection{Wake integrals as a two-term recursion}
Since $K$ is a sum of two exponentials, each integral reduces to two memory variables. For
$\mathbf{I}_2$, whose integrand $\ddot{\mathbf{Y}}\,dt_0$ is an increment of $\dot{\mathbf{Y}}$, define
\begin{equation}
  \mathbf{G}^{(2)}_j(t)=\int_0^t e^{-r_j(t-t_0)}\ddot{\mathbf{Y}}(t_0)\,dt_0
  \qquad\Rightarrow\qquad \mathbf{I}_2=\sum_{j=1}^2\alpha_j\mathbf{G}^{(2)}_j,
\end{equation}
and likewise $\mathbf{G}^{(1)}_j$ for $\mathbf{I}_1$, with $\dot{\mathbf{Y}}$ instead of $\ddot{\mathbf{Y}}$. Splitting the integral at $t_n$ gives
\begin{equation}
  \mathbf{G}^{(2)}_j(t_{n+1}) = e^{-r_j\Delta t}\,\mathbf{G}^{(2)}_j(t_n)
     + \int_{t_n}^{t_{n+1}} e^{-r_j(t_{n+1}-t_0)}\ddot{\mathbf{Y}}\,dt_0
  \;\approx\; e_j\,\mathbf{G}^{(2)}_j(t_n)+h_j\big(\dot{\mathbf{Y}}^{n+1}-\dot{\mathbf{Y}}^{n}\big),
\end{equation}
with $e_j=e^{-r_j\Delta t}$ and $h_j=e^{-r_j\Delta t/2}$, where the kernel in the newest step is taken at its
midpoint. The same update holds for $\mathbf{G}^{(1)}_j$ with $\mathbf{Y}^{n+1}-\mathbf{Y}^n$. The
mode-1 components use the prescribed $Y_1$ and $\dot Y_1$.

\subsection{Wake term in the two stages}
The predictor does not yet know the increment of the current step, so it uses the history alone; the
corrector adds the newest step with the predicted increment:
\begin{align}
  \mathbf{w}^n_p &= E\Big[\mathbf{M}_{ctu}\sum_{j=1}^2\alpha_j\mathbf{G}^{(2)}_j(t_n)
     + \mathbf{M}_{cxu}\sum_{j=1}^2\alpha_j\mathbf{G}^{(1)}_j(t_n)\Big], \\
  \mathbf{w}^{n+1}_c &= E\Big[\mathbf{M}_{ctu}\Big(\sum_{j=1}^2\alpha_je_j\mathbf{G}^{(2)}_j(t_n)
     + \bar h\,\Delta^{*}\dot{\mathbf{Y}}\Big)
     + \mathbf{M}_{cxu}\Big(\sum_{j=1}^2\alpha_je_j\mathbf{G}^{(1)}_j(t_n)
     + \bar h\,\Delta^{*}\mathbf{Y}\Big)\Big],
\end{align}
with $\bar h=\sum_{j=1}^2\alpha_jh_j$ and the predicted increments $\Delta^{*}\dot{\mathbf{Y}}=\dot{\mathbf{Y}}^{*}-\dot{\mathbf{Y}}^n$,
$\Delta^{*}\mathbf{Y}=\mathbf{Y}^{*}-\mathbf{Y}^n$ (taking $Y_1^{n+1},\dot Y_1^{n+1}$ from the prescribed motion).
After the corrector, $\mathbf{G}^{(1)}_j,\mathbf{G}^{(2)}_j$ are advanced with the corrected increments
$\mathbf{Y}^{n+1}-\mathbf{Y}^n$ and $\dot{\mathbf{Y}}^{n+1}-\dot{\mathbf{Y}}^n$.

\section{Choices of $N$ and $\Delta t$ in the cubic-spline simulations \label{sec:pchipNdt}}

The cubic spline simulations are run with the number of spatial modes $N$ varying on a subset of $\{8, 12, \ldots, 36\}$. The results are deemed acceptable when $N$ is sufficiently large that the results do not change much with further increases in $N$. As $N$ increases, the time step $\Delta t$ is decreased to maintain stability of the explicit time-stepping scheme, with values listed in table \ref{pchip time step}.

\begin{table}
\begin{center}
\begin{tabular}{rcr}
\hline
$N$ & $\Delta t$ & steps to $t=8$ \\
\hline
8  & $5\times10^{-4}$       & 16\,000 \\
12 & $1.25\times10^{-4}$    & 64\,000 \\
16 & $6.25\times10^{-5}$    & 128\,000 \\
20 & $3.125\times10^{-5}$   & 256\,000 \\
24 & $1.5625\times10^{-5}$  & 512\,000 \\
28 & $7.8125\times10^{-6}$  & 1\,024\,000 \\
32 & $3.90625\times10^{-6}$ & 2\,048\,000 \\
36 & $1.953125\times10^{-6}$ & $4\,096\,000$ \\
\hline
\end{tabular}
\caption{Time step versus $N$ for the cubic-spline simulations.}\label{pchip time step}
\end{center}
\end{table}
A different value of $N$ is used for each of the $2\times5\times3$ values of $(R_3,c,A)$, as the dynamics are more difficult to resolve in some cases than in others. The values are given in table \ref{PchipNVals}. To obtain these values, we first ran all 78,030 cases ($2\times5\times3$ physical parameters and $9\times17\times17$ kinematic parameters) at $N = 8$ and selected the 48 best at each of the 30 physical parameter combinations, along with 48 random choices. We then increased $N$ until the flip distance and flip time change was less than 1\% for 90--95\% of the motions. We give a more precise statement of the accuracy of the computed cases in the main text with the cubic-spline results.

\begin{table}
\begin{center}
\begin{tabular}{rrccc}
\hline
$R_3$ & chord & $A=2.5^\circ$ & $A=5^\circ$ & $A=7.5^\circ$ \\
\hline
100  & 1.97   & 28 & 28 & 28 \\
100  & 1.99   & 24 & 20 & 24 \\
100  & 2      & 24 & 20 & 20 \\
100  & 2.035  & 12 & 12 & 16 \\
100  & 2.06   & 12 & 12 & 16 \\
\hline
1000 & 1.97   & 32 & 32 & 32 \\
1000 & 1.99   & 28 & 28 & 24 \\
1000 & 2      & 12 & 12 & 12 \\
1000 & 2.0035 & 12 & 12 & 12 \\
1000 & 2.006  & 8  & 12 & 12 \\
\hline
\end{tabular}
\end{center}
\caption{$N$ for the cubic-spline $\Theta(t)$ in each of the 30 cells.}\label{PchipNVals}
\end{table}

\section{Choices of $N$ and $\Delta t$ in the Chebyshev-series simulations \label{sec:ChebNdt}}

The process of selecting $N$ for the optimization runs was as follows. At each of the 30 ($R_3, c, A$) values and at $N_c$ = 4 and 6, we start with 20 initial guesses at $N = 16$. 
If fewer than 3 cases had a flip time within 2\% of the best case, i.e.~the optimum was not reproduced more than once, 20 more runs were performed at $N = 16$, and in about half the cells these extra 20 runs did give 3 or more cases with a flip time within 2\% of the best case. Then, at each ($R_3, c, A$), the flip time of the optimal case was recomputed with $N = 24$. If the flip time changed by more than 0.5\%, 20 runs were performed at $N = 20$ with random initializations. Then the flip time of the optimal case with $N = 20$ was recomputed with $N = 24$, and if the flip time changed by more than 0.5\%, 20 further runs were performed at $N = 24$ with random initializations. Then, at each ($R_3, c, A$), we pooled all the runs with $N_c = 4$ and 6. The counts of these runs at each $N$ are listed in table \ref{ChebNTable}, and the time steps corresponding to each $N$ are listed in table \ref{Cheb time step}. The motions were ranked by flip time, and then recomputed with $N = 32$ and $N = 24$ (if not already done). Starting with the smallest flip time and moving down the list, if the relative $L^1$ difference of the flip distance between $N = 24$ and 32 was more than 1\%, it was rejected.
If the candidate’s $N = 32$ flip distance was within 0.2\% in $L^1$ of an already accepted motion, it was skipped as a repeat. Otherwise, it was accepted. The evaluation proceeded until two motions were obtained at each of the 30 ($R_3, c, A$) cells. The final results in figures \ref{fig:CompareFlipDistPchipSmoothR3100}--\ref{fig:CompareMembraneSnapshotsPchipSmoothR31000} used $N = 32$.

\begin{table}
\begin{center}
\begin{tabular}{rrrrcc}
\hline
Cell & $R_3$ & chord & $A$ & $N_c=4$ & $N_c=6$ \\
\hline
1  & 100  & 1.97   & 2.5$^\circ$ & 20/20/0  & 20/20/0 \\
2  & 100  & 1.97   & 5$^\circ$   & 40/0/20  & 40/0/0 \\
3  & 100  & 1.97   & 7.5$^\circ$ & 20/0/0   & 20/0/0 \\
4  & 100  & 1.99   & 2.5$^\circ$ & 40/0/0   & 20/20/20 \\
5  & 100  & 1.99   & 5$^\circ$   & 40/20/0  & 40/0/0 \\
6  & 100  & 1.99   & 7.5$^\circ$ & 20/0/0   & 20/0/0 \\
7  & 100  & 2      & 2.5$^\circ$ & 40/0/0   & 20/20/20 \\
8  & 100  & 2      & 5$^\circ$   & 20/0/0   & 20/0/0 \\
9  & 100  & 2      & 7.5$^\circ$ & 20/0/0   & 40/0/0 \\
10 & 100  & 2.035  & 2.5$^\circ$ & 20/0/0   & 20/0/0 \\
11 & 100  & 2.035  & 5$^\circ$   & 20/0/0   & 20/0/0 \\
12 & 100  & 2.035  & 7.5$^\circ$ & 20/0/0   & 20/0/0 \\
13 & 100  & 2.06   & 2.5$^\circ$ & 20/0/0   & 20/0/0 \\
14 & 100  & 2.06   & 5$^\circ$   & 40/20/0  & 20/0/0 \\
15 & 100  & 2.06   & 7.5$^\circ$ & 40/0/0   & 20/0/0 \\
\hline
16 & 1000 & 1.97   & 2.5$^\circ$ & 40/20/20 & 20/20/20 \\
17 & 1000 & 1.97   & 5$^\circ$   & 40/20/20 & 40/20/20 \\
18 & 1000 & 1.97   & 7.5$^\circ$ & 40/0/0   & 40/20/0 \\
19 & 1000 & 1.99   & 2.5$^\circ$ & 40/20/0  & 40/20/20 \\
20 & 1000 & 1.99   & 5$^\circ$   & 40/0/0   & 40/20/0 \\
21 & 1000 & 1.99   & 7.5$^\circ$ & 20/20/20 & 40/20/20 \\
22 & 1000 & 2      & 2.5$^\circ$ & 20/0/0   & 20/0/0 \\
23 & 1000 & 2      & 5$^\circ$   & 40/0/0   & 20/0/0 \\
24 & 1000 & 2      & 7.5$^\circ$ & 40/20/20 & 20/20/0 \\
25 & 1000 & 2.0035 & 2.5$^\circ$ & 20/0/0   & 40/0/0 \\
26 & 1000 & 2.0035 & 5$^\circ$   & 40/20/0  & 20/0/0 \\
27 & 1000 & 2.0035 & 7.5$^\circ$ & 20/20/0  & 20/20/0 \\
28 & 1000 & 2.006  & 2.5$^\circ$ & 20/0/0   & 20/0/0 \\
29 & 1000 & 2.006  & 5$^\circ$   & 20/0/0   & 40/0/0 \\
30 & 1000 & 2.006  & 7.5$^\circ$ & 20/20/0  & 20/20/20 \\
\hline
\end{tabular}
\end{center}
\caption{Counts of optimization runs (seeds) at $N=16\,/\,20\,/\,24$. \label{ChebNTable}}
\end{table}

\begin{table}
\begin{center}
\begin{tabular}{rc}
\hline
$N$ & $\Delta t$ \\
\hline
16 & $1.25\times10^{-4}$ \\
20 & $6.25\times10^{-5}$ \\
24 & $3.125\times10^{-5}$ \\
\hline
\end{tabular}
\end{center}
\caption{Time step versus $N$ for the Chebyshev-series simulations.}\label{Cheb time step}
\end{table}

In the final accuracy check at $N=24$ and $N=32$, $\Delta t$ was set to smaller values: $1.5625\times10^{-5}$ at $N=24$ and $3.90625\times10^{-6}$ at $N=32$.

\bibliographystyle{unsrt}
\bibliography{biblio}

\end{document}